\documentclass{egpubl}

\newcommand{\iconwidth}{1.2em}
\newcommand{\icon}[1]{\raisebox{-0.3em}{\includegraphics[width=\iconwidth,keepaspectratio]{#1}}}

\newcommand{\inputroomtype}{\icon{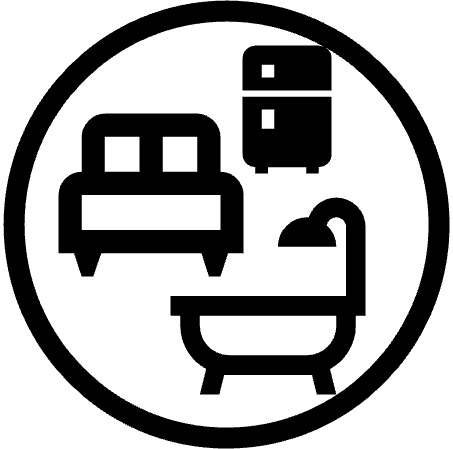}}
\newcommand{\inputfloorshape}{\icon{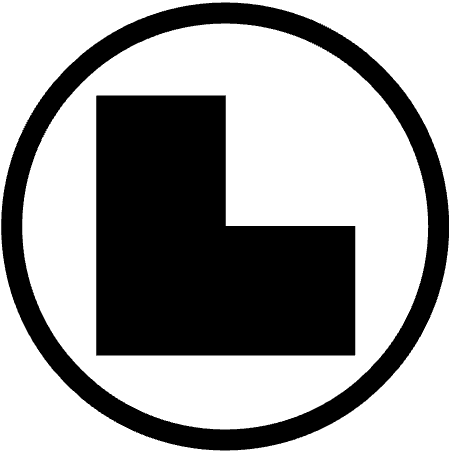}}
\newcommand{\inputwindowsdoors}{\icon{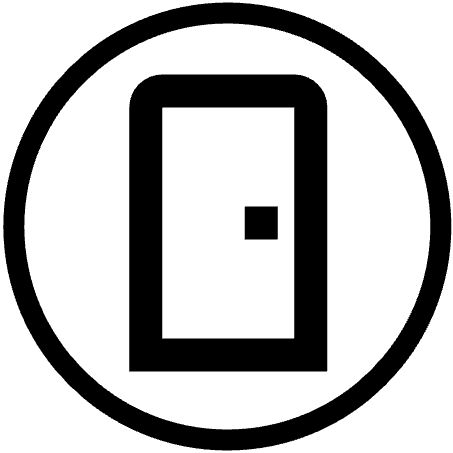}}
\newcommand{\inputtextfree}{\icon{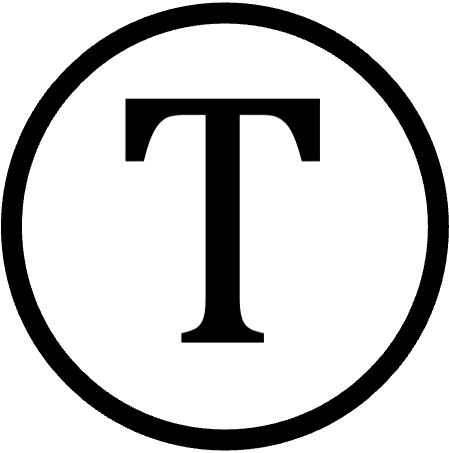}}
\newcommand{\inputtextfixed}{\icon{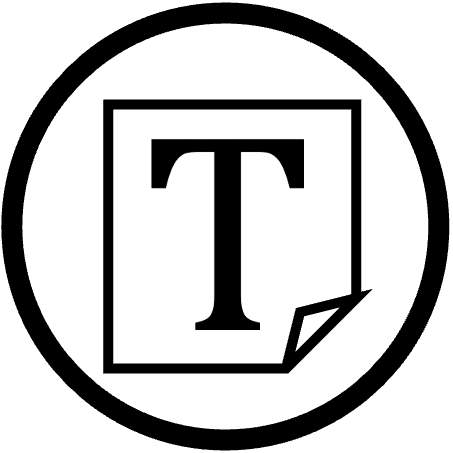}}
\newcommand{\inputscenegraph}{\icon{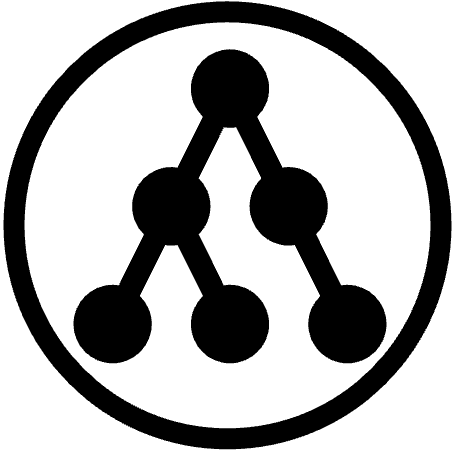}}
\newcommand{\inputimage}{\icon{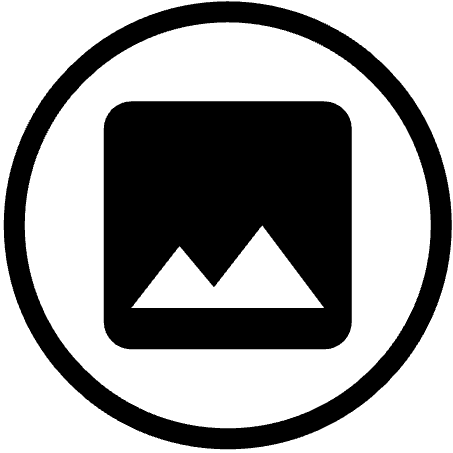}}
\newcommand{\inputsketch}{\icon{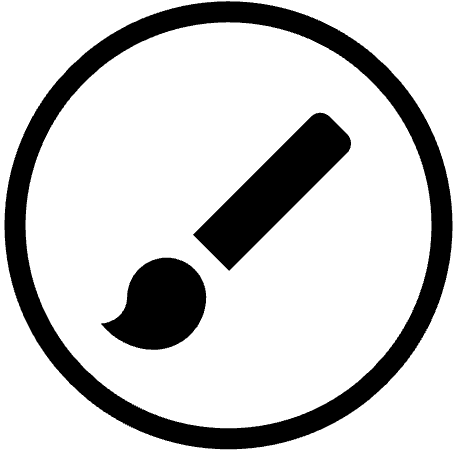}}
\newcommand{\inputvideo}{\icon{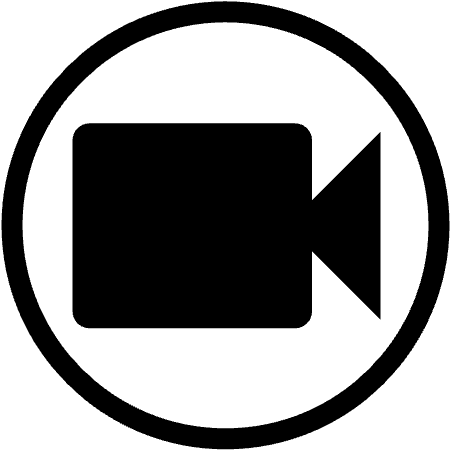}}
\newcommand{\inputscan}{\icon{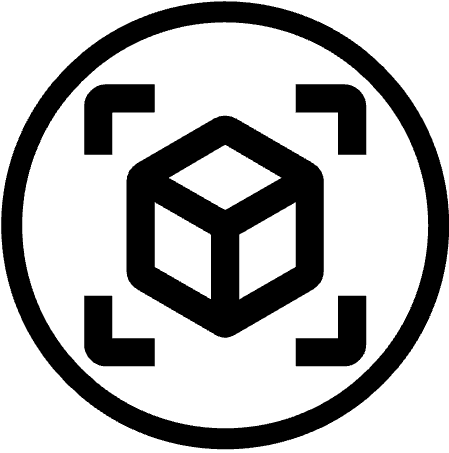}}
\newcommand{\inputpartialscene}{\icon{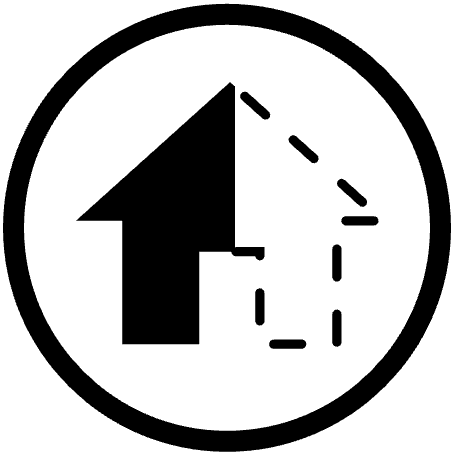}}
\newcommand{\inputcompletescene}{\icon{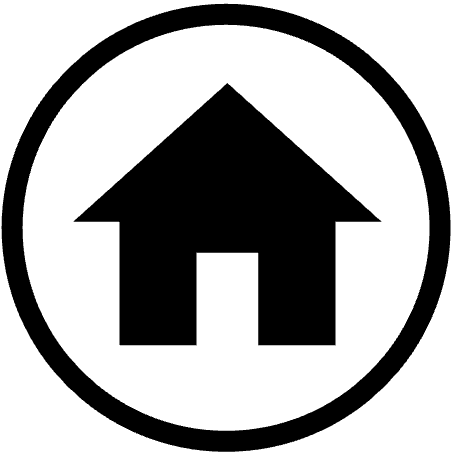}}
\newcommand{\inputseparatemodel}{\icon{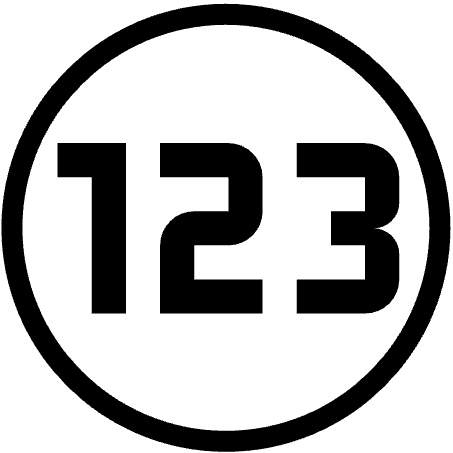}}
\newcommand{\inputhumanmotion}{\icon{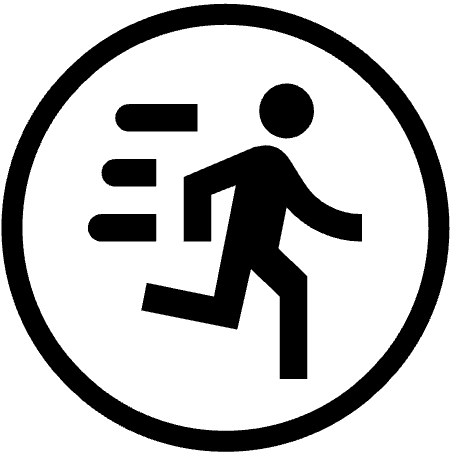}}
\newcommand{\inputconstraints}{\icon{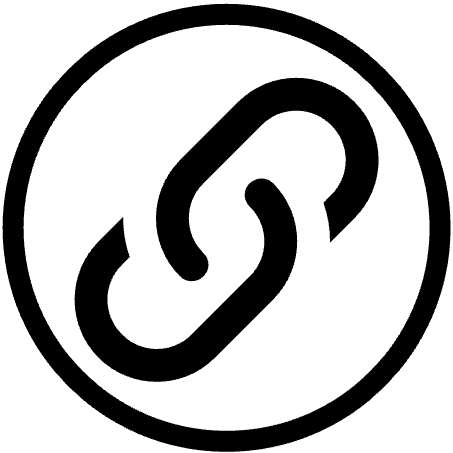}}
\newcommand{\inputfunctionalzones}{\icon{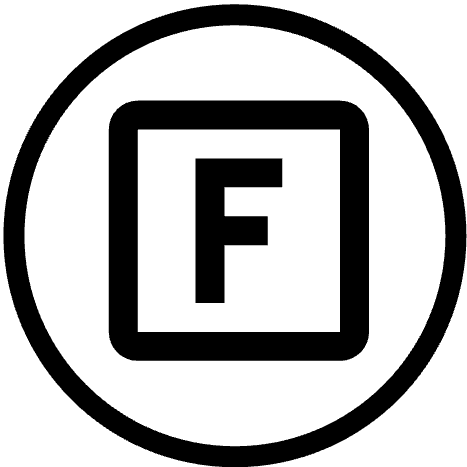}}
\newcommand{\inputuserinteraction}{\icon{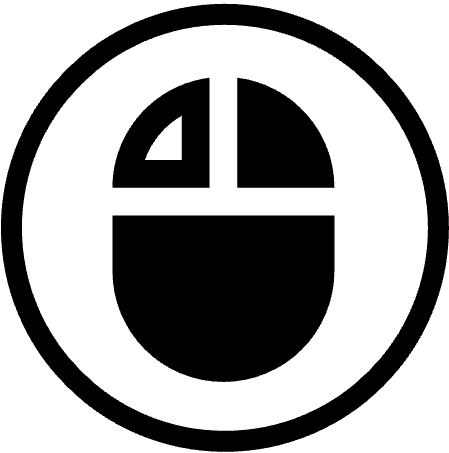}}
\newcommand{\inputobjectinfo}{\icon{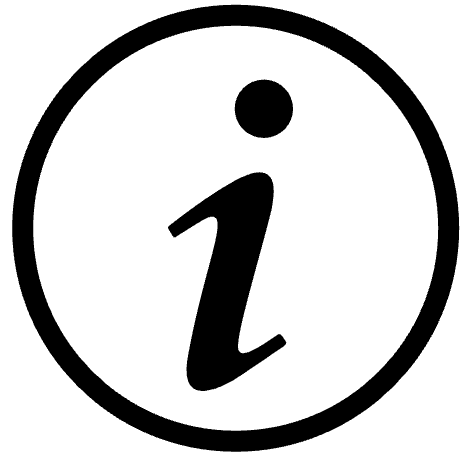}}
\newcommand{\representationsequence}{\icon{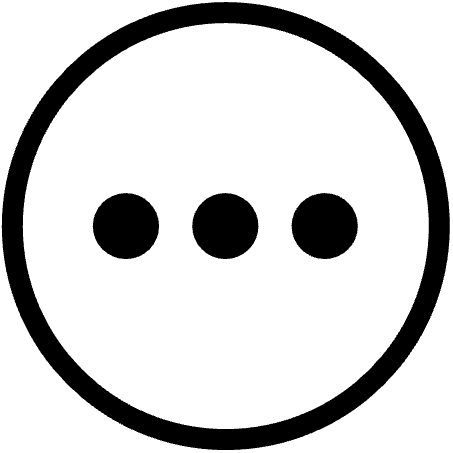}}
\newcommand{\representationscenegraph}{\icon{fig/icons/_common_scenegraph.png}}
\newcommand{\representationstructuredlang}{\icon{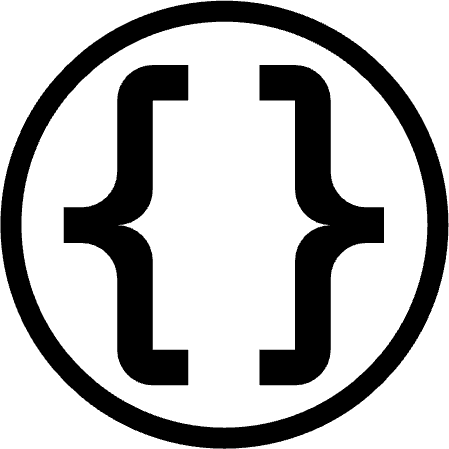}}
\newcommand{\representationimage}{\icon{fig/icons/_common_image.png}}
\newcommand{\representationthreedscene}{\icon{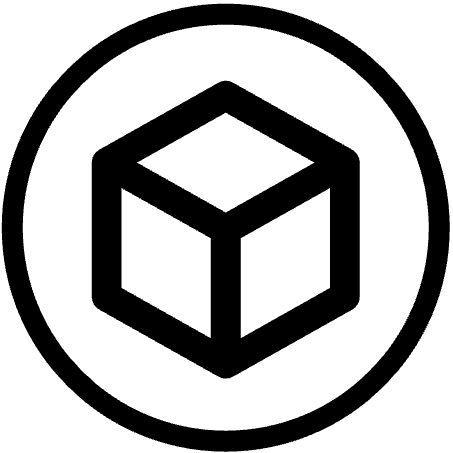}}
\newcommand{\representationpointcloud}{\icon{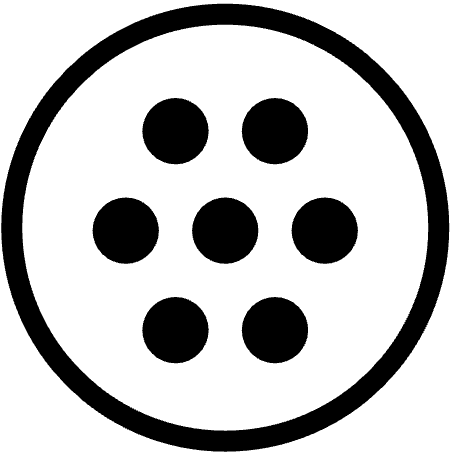}}
\newcommand{\representationvideo}{\icon{fig/icons/_common_video.png}}
\newcommand{\knowledgehuman}{\icon{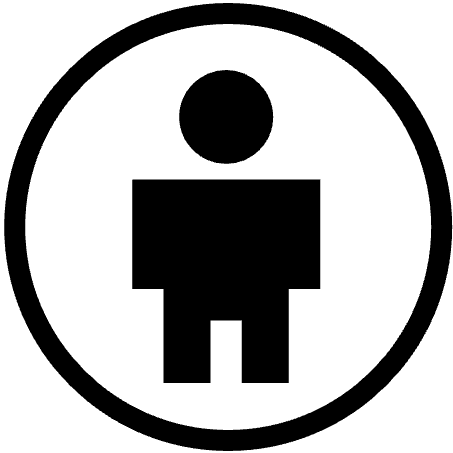}}
\newcommand{\knowledgethreedscenes}{\icon{fig/icons/_common_3dscene.png}}
\newcommand{\knowledgeimages}{\icon{fig/icons/_common_image.png}}
\newcommand{\knowledgellm}{\icon{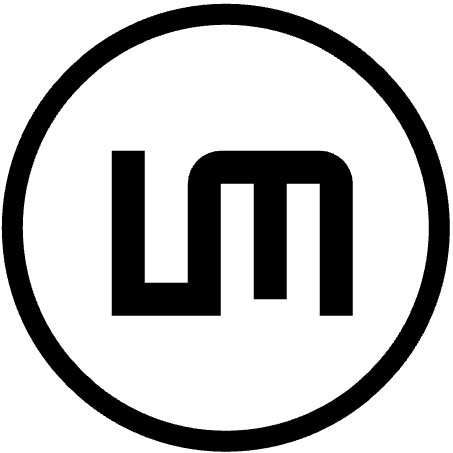}}
\newcommand{\knowledgeimagegen}{\icon{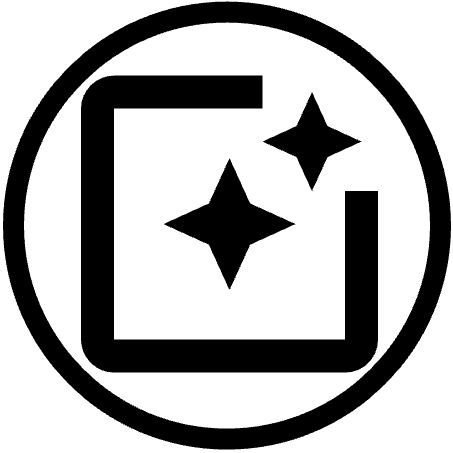}}
\newcommand{\knowledgevideogen}{\icon{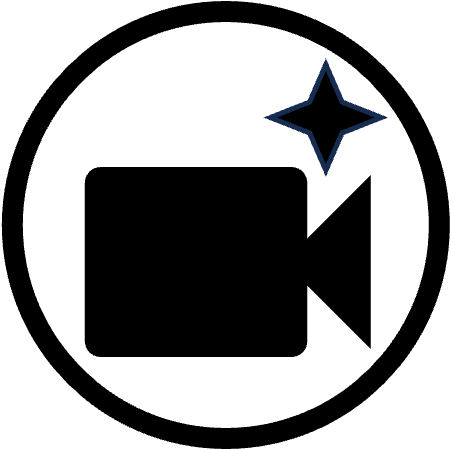}}
\newcommand{\knowledgevlm}{\icon{fig/icons/_common_llm.png}}
\newcommand{\knowledgethreedobject}{\icon{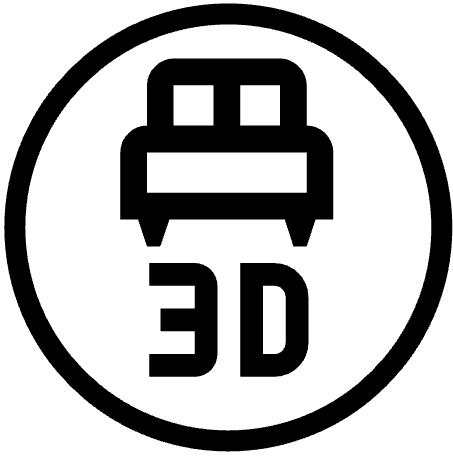}}
\newcommand{\knowledgevideo}{\icon{fig/icons/_common_video.png}}
\newcommand{\generationrules}{\icon{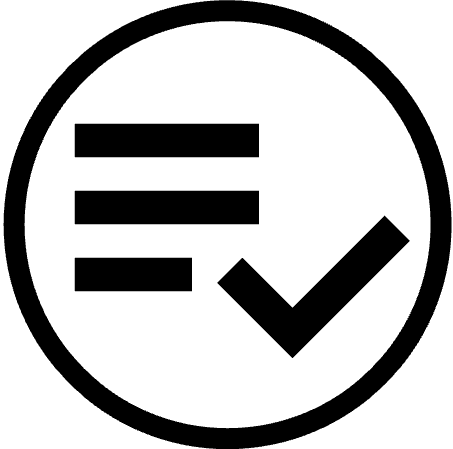}}
\newcommand{\generationconstraints}{\icon{fig/icons/_common_constraint.png}}
\newcommand{\generationstatistics}{\icon{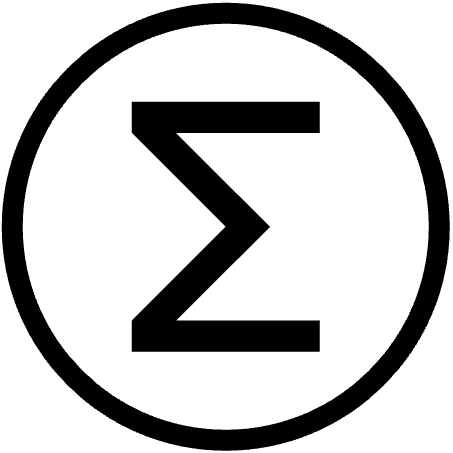}}
\newcommand{\generationlearned}{\icon{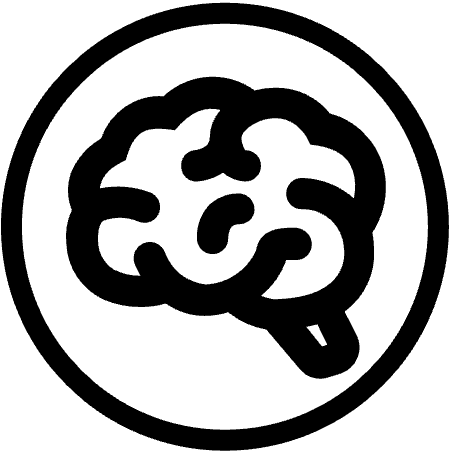}}
\newcommand{\generationllm}{\icon{fig/icons/_common_llm.png}}
\newcommand{\generationhuman}{\icon{fig/icons/_common_human.png}}
\newcommand{\generationreconstruction}{\icon{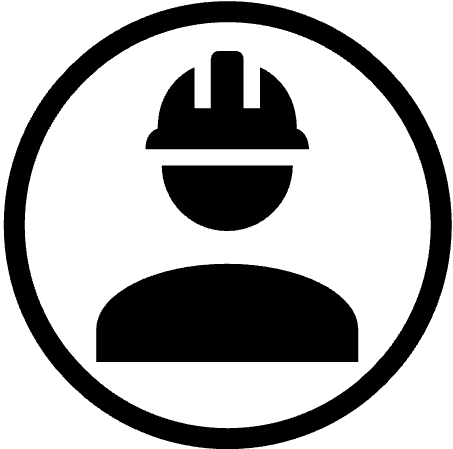}}
\newcommand{\generationimagegen}{\icon{fig/icons/_common_imagegen.png}}
\newcommand{\generationvlm}{\icon{fig/icons/_common_llm.png}}
\newcommand{\genextravae}{VAE} %
\newcommand{\genextragan}{GAN} %
\newcommand{\genextraautoregressive}{AR} %
\newcommand{\genextradiffusion}{DF} %
\newcommand{\genextrabayesian}{BN} %
\newcommand{\genextragaussmixture}{GMM} %
\newcommand{\genextragibbs}{GB} %
\newcommand{\genextrakerneldensity}{KDE} %
\newcommand{\genextradpmm}{DPMM} %
\newcommand{\genextramarkovchain}{MC} %
\newcommand{\genextrahistogram}{HG} %
\newcommand{\genextrakmean}{KM} %
\newcommand{\genextragaussian}{GS} %
\newcommand{\genextravonmises}{VM} %
\newcommand{\genextrarl}{RL} %
\newcommand{\genextraheuristicsearch}{HS} %
\newcommand{\genextrasampling}{SP} %
\newcommand{\genextragradientoptimization}{GO} %
\newcommand{\genextrarejectionsampling}{RJS} %
\newcommand{\genextrabeamsearch}{BS} %
\newcommand{\genextranmcmc}{MCMC} %
\newcommand{\genextrasimulatedannealing}{SA} %
\newcommand{\genextragreedy}{GD} %
\newcommand{\genextrahillclimbing}{HC} %
\newcommand{\genextrabacktracking}{BT} %
\newcommand{\genextramcts}{MCTS} %
\newcommand{\placementcollision}{\icon{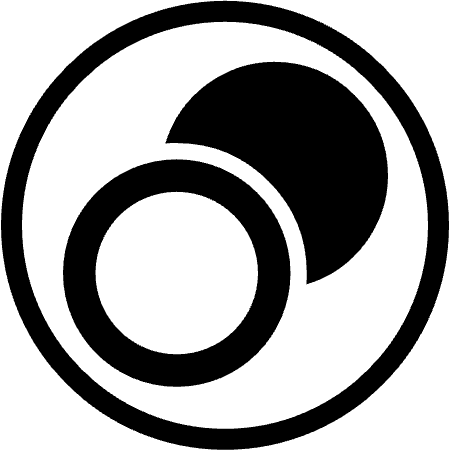}}
\newcommand{\placementsds}{\icon{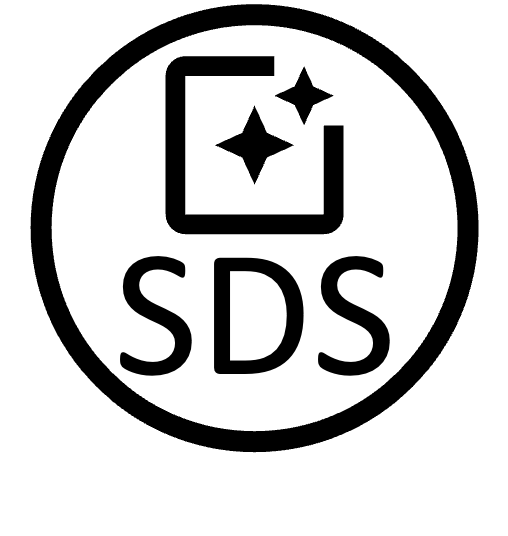}}
\newcommand{\placementphysics}{\icon{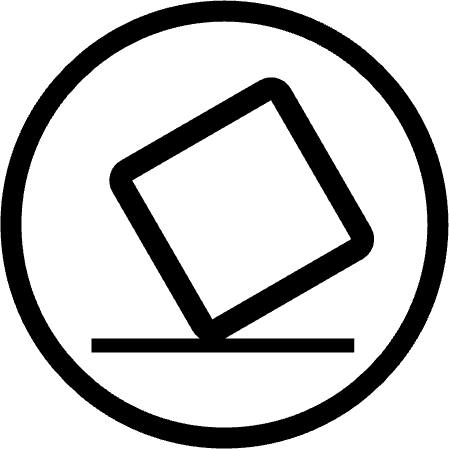}}
\newcommand{\placementraycast}{\icon{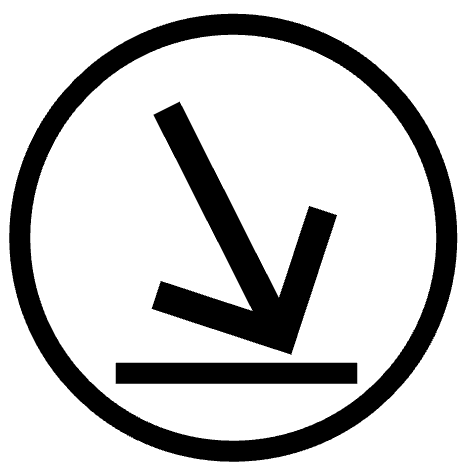}}
\newcommand{\placementsupport}{\icon{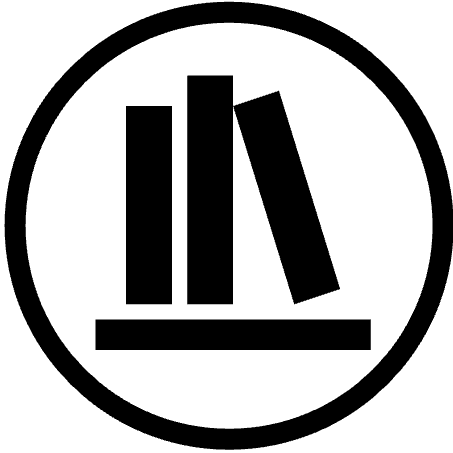}}
\newcommand{\placementimagecorrespondence}{\icon{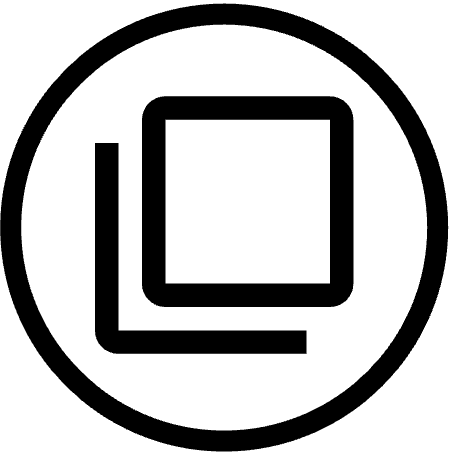}}
\newcommand{\placementprojection}{\icon{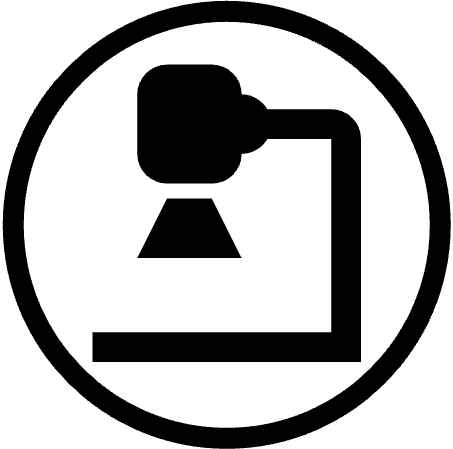}}
\newcommand{\objectretrieval}{\icon{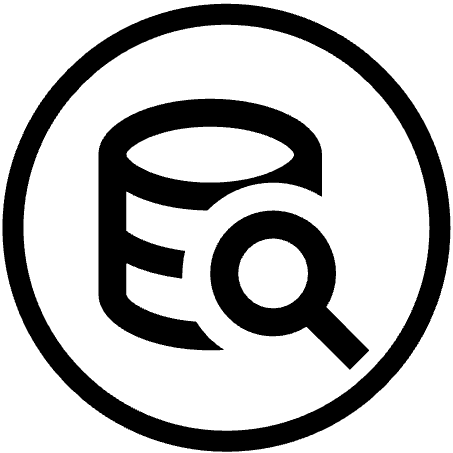}}
\newcommand{\objectgeneration}{\icon{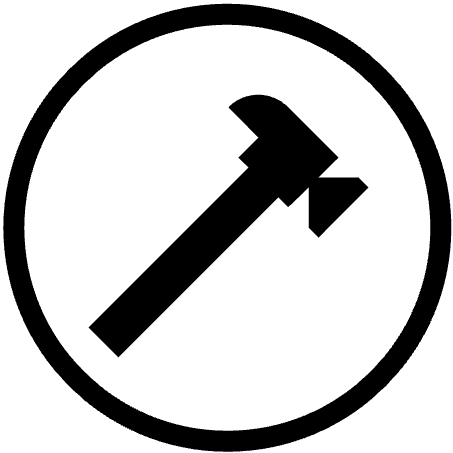}}
\newcommand{\retriextracategory}{CT} %
\newcommand{\retriextradimensions}{DM} %
\newcommand{\retriextrashapecode}{SC} %
\newcommand{\retriextrarandomsample}{RS} %
\newcommand{\retriextradescription}{DC} %
\newcommand{\retriextrageometry}{GT} %
\newcommand{\retriextraembeddings}{EB} %
\newcommand{\retriextrasketch}{SK} %
\newcommand{\retriextravlm}{VLM} %

\JournalPaper         %

\CGFccby

\usepackage[T1]{fontenc}
\usepackage{dfadobe}  

\biberVersion
\BibtexOrBiblatex
\usepackage[backend=biber,bibstyle=EG,citestyle=alphabetic,backref=true,mincitenames=1,maxcitenames=2,natbib=true]{biblatex}
\renewcommand*{\mkbibnamefamily}[1]{#1}
\renewcommand*{\mkbibnamegiven}[1]{#1}
\electronicVersion
\PrintedOrElectronic
\ifpdf \usepackage[pdftex]{graphicx} \pdfcompresslevel=9
\else \usepackage[dvips]{graphicx} \fi

\usepackage{egweblnk} 

\usepackage{url}
\usepackage{amsmath,amsfonts,amssymb}
\usepackage{xspace}
\usepackage{hyperref}
\usepackage{nicefrac}

\usepackage{cleveref}
\usepackage[table,dvipsnames]{xcolor}
\usepackage{booktabs}
\usepackage{makecell}
\usepackage{tabularx}
\usepackage{multirow}
\usepackage{colortbl}
\usepackage{titlesec}
\usepackage{enumitem}

\usepackage{dblfloatfix}

\usepackage{algorithm}
\usepackage{algpseudocode}

\crefname{section}{Sec.}{Secs.}
\crefname{table}{Tab.}{Tabs.}
\crefname{figure}{Fig.}{Figs.}
\crefname{equation}{Eq.}{Eqs.}

\definecolor{verylightgray}{gray}{0.95}

\definecolor{inputcolumn}{RGB}{224,241,255}
\definecolor{representationcolumn}{RGB}{255,240,224}
\definecolor{knowledgecolumn}{RGB}{224,255,245}
\definecolor{layoutcolumn}{RGB}{224,255,224}
\definecolor{placementcolumn}{RGB}{255,224,240} 
\definecolor{objectshapecolumn}{RGB}{246,224,255}

\definecolor{inputcolumndark}{RGB}{36,115,179}
\definecolor{representationcolumndark}{RGB}{179,109,36}
\definecolor{knowledgecolumndark}{RGB}{36,176,179}
\definecolor{layoutcolumndark}{RGB}{31,102,31}
\definecolor{placementcolumndark}{RGB}{179,36,109}
\definecolor{objectshapecolumndark}{RGB}{138,36,179}

\definecolor{evaluationfirsttwocolumns}{RGB}{255,255,255}

\newcolumntype{I}{>{\columncolor{inputcolumn}}l}
\newcolumntype{R}{>{\columncolor{representationcolumn}}c}
\newcolumntype{K}{>{\columncolor{knowledgecolumn}}c}
\newcolumntype{L}{>{\columncolor{layoutcolumn}}c}
\newcolumntype{M}{>{\columncolor{layoutcolumn}}l}
\newcolumntype{P}{>{\columncolor{placementcolumn}}c}
\newcolumntype{O}{>{\columncolor{objectshapecolumn}}l}
\newcolumntype{Q}{>{\columncolor{objectshapecolumn}}l}

\newcolumntype{E}{>{\columncolor{evaluationfirsttwocolumns}}c}
\newcolumntype{F}{>{\columncolor{evaluationfirsttwocolumns}}l}

\newcommand{\mypara}[1]{\vspace{2pt}\noindent\textbf{#1}}

\title{Survey on Compositional 3D Indoor Scene Generation\vspace{-10pt}}

\author[H. I. I. Tam et al.]{
H. I. I. Tam$^{1}$\quad
H. I. D. Pun$^{1}$\quad
A. T. Wang$^{1}$\quad
X. Sun$^{1}$\quad
Q. Wu$^{1}$\quad
H. Lee$^{1}$\quad
A. X. Chang$^{1,2}$\quad
M. Savva$^{1}$ 
\vspace{-8pt} \\
$^1$Simon Fraser University \quad $^2$Alberta Machine Intelligence Institute (Amii)
\vspace{5pt} \\
\texttt{\small \{hit, hip4, atw7, xiaohao\_sun, qiruiw, han-hung\_lee, angelx, msavva\}@sfu.ca}
\vspace{5pt}\\
\href{https://3dlg-hcvc.github.io/Comp3DSceneGen/}{3dlg-hcvc.github.io/Comp3DSceneGen}
\vspace{-3em}
}

\volume{0}
\issue{0}
\makeatletter
\def\j@year{2026}
\makeatother
\pdfSubject{Computer Graphics Forum (2026), e70591; DOI: 10.1111/cgf.70591}

\begin{document}

\teaser{
\includegraphics[width=\linewidth]{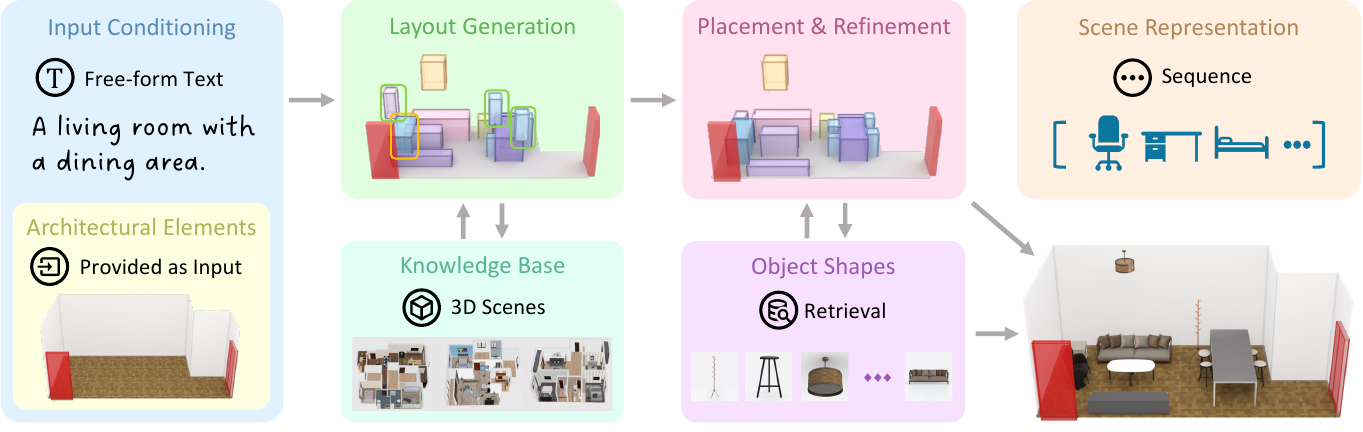}
\caption{
\color{black}
Overview of the key components of a 3D scene generation method.
Given an input condition (\cref{sec:scene-conditioning}), and prior knowledge about how objects are arranged (\cref{sec:scene-knowledge}), compositional systems typically first generate a coarse layout of the scene (\cref{sec:layout-generation}), determine and refine object placements (\cref{sec:placement-refinement}), obtain corresponding objects (\cref{sec:object-shapes}), and combine them with architectural elements (\cref{sec:scene-architecture}) to produce the output 3D scene.
As part of this process, an important design choice is the scene representation (\cref{sec:scene-representation}).
}
\label{fig:blueprint-overall}
}

\maketitle

\begin{abstract}
Compositional 3D indoor scene generation is a long-standing problem and a rapidly evolving area of research spanning computer graphics, 3D computer vision, and machine learning.
The goal is to model the complex relationships among objects and their spatial and functional arrangements within a scene, enabling the creation of rich, diverse, and useful 3D environments for a wide range of applications.
This survey offers a comprehensive overview of the state of the art, formulating a unifying framework for analyzing scene generation systems and systematically categorizing existing methods according to their approaches to key components.
We review recent progress, analyze the strengths and limitations of different paradigms, and highlight both major advances and open challenges.
Our survey aims to serve as a resource for researchers and practitioners, offering insights into the current landscape and inspiring new ideas for future work in this area.
\end{abstract}

\section{Introduction}
\label{sec:intro}

3D scenes play a central role in various domains such as video games, virtual and augmented reality, robotic simulation, and digital content creation.
Among them, compositional 3D scenes---where each object is represented as individual geometry that can be positioned, oriented, and manipulated---enable rich interactions with objects, forming the basis for dynamic environments across a wide range of applications.
Manual creation of such scenes is labor-intensive, time-consuming, and requires specialized expertise in 3D modeling.
Generation of compositional 3D scenes therefore represents an important research direction for enabling efficient, accessible, and interactive scene construction.

However, compositional 3D scene generation remains highly challenging.
A generation method must satisfy several often competing requirements.
First, generated scenes must be physically plausible, with object placements that are consistent with basic physical laws.
Second, the scenes should be functional and coherent, with objects arranged to support intended uses and reflect common real-world patterns.
Third, generation methods need to capture user intent, expressed through text, sketches, images, or other modalities.
Finally, the scenes should be diverse and varied, encompassing a wide range of configurations within the requirements.
In practice, the main difficulty lies in the 2D planar positioning of 3D objects, since their vertical placement is largely determined by the surfaces on which they rest.

This survey provides a comprehensive overview of compositional 3D scene generation.
We introduce a general blueprint for scene generation methods, outlining the core components and their interactions.
Following this framework, we systematically review existing approaches from rule-based and supervised learning methods to those leveraging large language models (LLMs) and vision-language models (VLMs), analyzing their strengths and limitations.
We highlight key challenges, and point to promising directions for future work.
Our goal is to provide researchers and practitioners with a clear map of the current landscape and to inspire new advances in compositional 3D scene generation.

\mypara{Scope.}
Our survey focuses on generation of \emph{compositional 3D indoor scenes}.
We thus largely exclude from consideration methods for non-indoor scene generation, as they involve fundamentally different semantics and design principles compared to indoor scenes, and non-compositional (i.e., ``monolithic'') 3D scene generation.
We additionally do not focus on general 3D object generation methods except where integral to the overall scene generation method.

\mypara{Related surveys.}
The surveys by \citet{patil2024advances,ma2024llms} cover 3D tasks other than scene generation, including scene understanding and reconstruction.
\citet{patil2024advances} only include works up to 2023, notably excluding the recent use of LLMs in scene generation, while \citet{ma2024llms} focuses on the use of LLMs for 3D and includes just a few works applying LLMs to scene-scale generation.
\citet{fime2025automatic} surveys primarily generation methods but focuses especially on 2D image generation and covers only older works in 3D generation. 
The recent surveys by \citet{liu2025computer,wen20253d} tackle 3D scene generation more directly. However, \citet{liu2025computer} focuses predominantly on floorplan and layout generation, and \citet{wen20253d} is more focused on 3D representation choices and does not specifically cover methods for compositional 3D scene generation which is our goal.
In contrast, we survey compositional 3D scene generation and provide a framework for understanding the key components of recent methods.

\mypara{Survey organization.}
We begin by defining compositional 3D scenes and representation choices (\cref{sec:definition}).
Next, we introduce a system blueprint that decomposes scene generation into conditioning, representation, prior knowledge, layout generation, placement and refinement, asset selection, and architecture modeling (\cref{sec:system}).
We then review fundamental modeling and inference techniques that underpin many methods (\cref{sec:techniques}).
With this groundwork, we survey methods grouped by their core strategy: rule-based, supervised learning, LLM/VLM-guided, and vision-based (\cref{sec:methods}).
We summarize evaluation practices and metrics (\cref{sec:evaluation}), and conclude with open challenges and future directions (\cref{sec:discussion}).

\section{Definition of Compositional 3D Scenes}
\label{sec:definition}

Given this survey's focus on \emph{compositional} 3D scene generation, a definition of what constitutes ``composition'' is critical.
A compositional scene provides a structured representation describing distinct objects across spatial scales.
For example, furniture items such as coffee tables and couches are placed in living rooms, utensils and plates are placed on dining tables, and living rooms and kitchens are connected in ways that facilitate common human activities such as preparing and having dinner.
These examples illustrate composition at three different spatial scales: furniture in a room, tabletop items on a furniture piece, and rooms in a house.

We refer to a scene $S = \{ O, L, A \}$ as the set of objects $O$ in the scene, the layout $L$ describing how all the objects are positioned, and the architectural elements $A$ delineating the architecture of all rooms.
There are several choices in picking a representation for each of the elements $O$, $L$, and $A$, each with computational tradeoffs.
Some common choices for representing each object in $O$ are polygonal meshes, occupancy grids, signed distance functions, and neural radiance fields.
Common choices for the layout $L$ are a flat list of transformations applied to each of the objects, or scene graphs defining a transformation hierarchy with objects at the nodes.
The architectural elements in $A$ are similar in terms of composition to the objects in $O$ but are usually separated due to the conceptual differences between placement of objects and construction of architecture.
Often, these elements are represented by planar primitives defining each wall, floor, and ceiling surface, with additional parameters specifying openings such as doors and windows.

The above compositional scene definition has three desirable properties.
First, the discrete nature of objects in $O$, corresponding placement parameters in $L$, and architectural elements in $A$ allows for direct and localized control of each aspect of the scene.
Second, localized control enables easier human-driven editing operations that change specific objects, their placements, and other properties of the scene.
Third, this structured scene representation allows for easy definition and compact storage of animation sequences that modify object state or properties, making it easier to model animated or interactive 3D scenes.
These three fundamental advantages explain the increasing popularity for generation methods that produce 3D scenes compositionally.

Despite many advantages, compositional representation of 3D scenes also brings challenges.
First, each of the components ($O$, $L$, and $A$) admits several options for representation, making the overall representation space much more complex relative to monolithic representations.
Second, the heterogeneity of the components and unordered set nature of elements make it more challenging to apply neural architectures.
Third, there is a limited amount of data available to the research community in such structured formats.
The last challenge stems from the difficulty of parsing real-world scene data (i.e., 3D reconstruction into structured representations) as well as the wide spectrum of detail levels and conventions in human-authored 3D scenes, making it hard to combine datasets.

\begin{figure*}
\includegraphics[width=\linewidth]{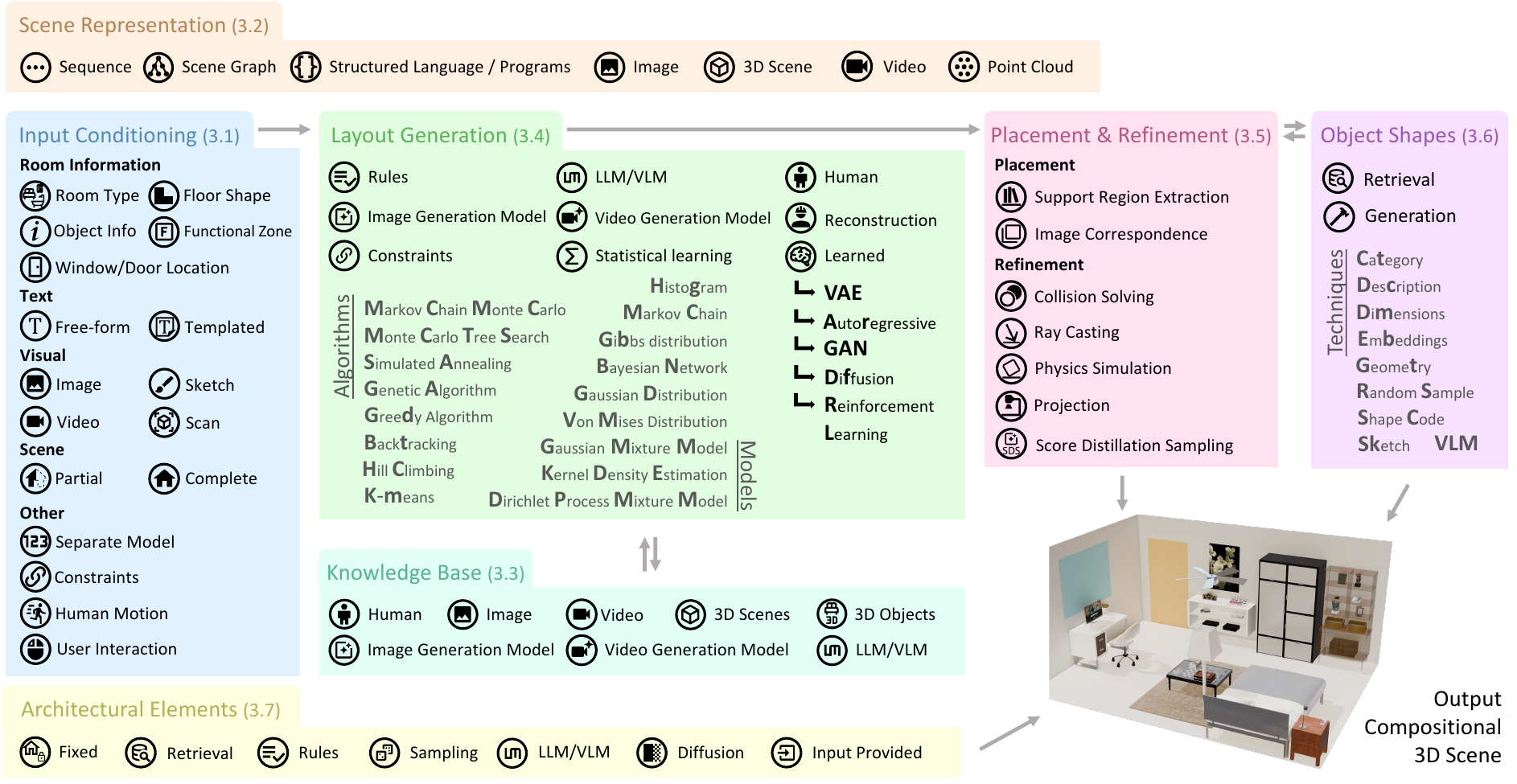}
\caption{
\color{black}
Blueprint illustrating components of compositional 3D scene generation systems, and implementation choices made by prior work for each component.
Parentheses show which section discusses design choices for each component.
}
\label{fig:blueprint-choices}
\end{figure*}

\section{A System Blueprint for Scene Generation}
\label{sec:system}

In this section, we outline a common set of components that are present in most systems for compositional 3D scene generation.
This blueprint serves as a framework for positioning and understanding the design choices made by different scene generation methods, which we will discuss in \Cref{sec:methods}.

\Cref{fig:blueprint-overall} depicts our proposed blueprint for a compositional 3D scene generation system.
The entire process can be conditioned on different user input, such as text, images, or scene graphs (\cref{sec:scene-conditioning}).
Given the input specifications, a scene generation system models the scene using an internal representation, such as structured language or images (\cref{sec:scene-representation}), leveraging prior knowledge about valid object arrangements (\cref{sec:scene-knowledge}) to sample a layout for the scene as captured in the representation (\cref{sec:layout-generation}).
This layout can be refined to improve physical plausibility, functionality, or other factors (\cref{sec:placement-refinement}).
Finally, 3D object assets are retrieved or generated based on the predicted parameters, such as the object class and size, (\cref{sec:object-shapes}) and rendered in the layout to populate the scene.

\Cref{fig:blueprint-choices} summarizes the different design choices for each component of the blueprint.
We use icons throughout \cref{sec:methods} to indicate specific choices made by different methods within the overall blueprint.
In the following sections, we describe each component in more detail, discussing the various options and trade-offs involved in their design and implementation.

\begin{figure}[t]
  \centering
  \includegraphics[width=\linewidth]{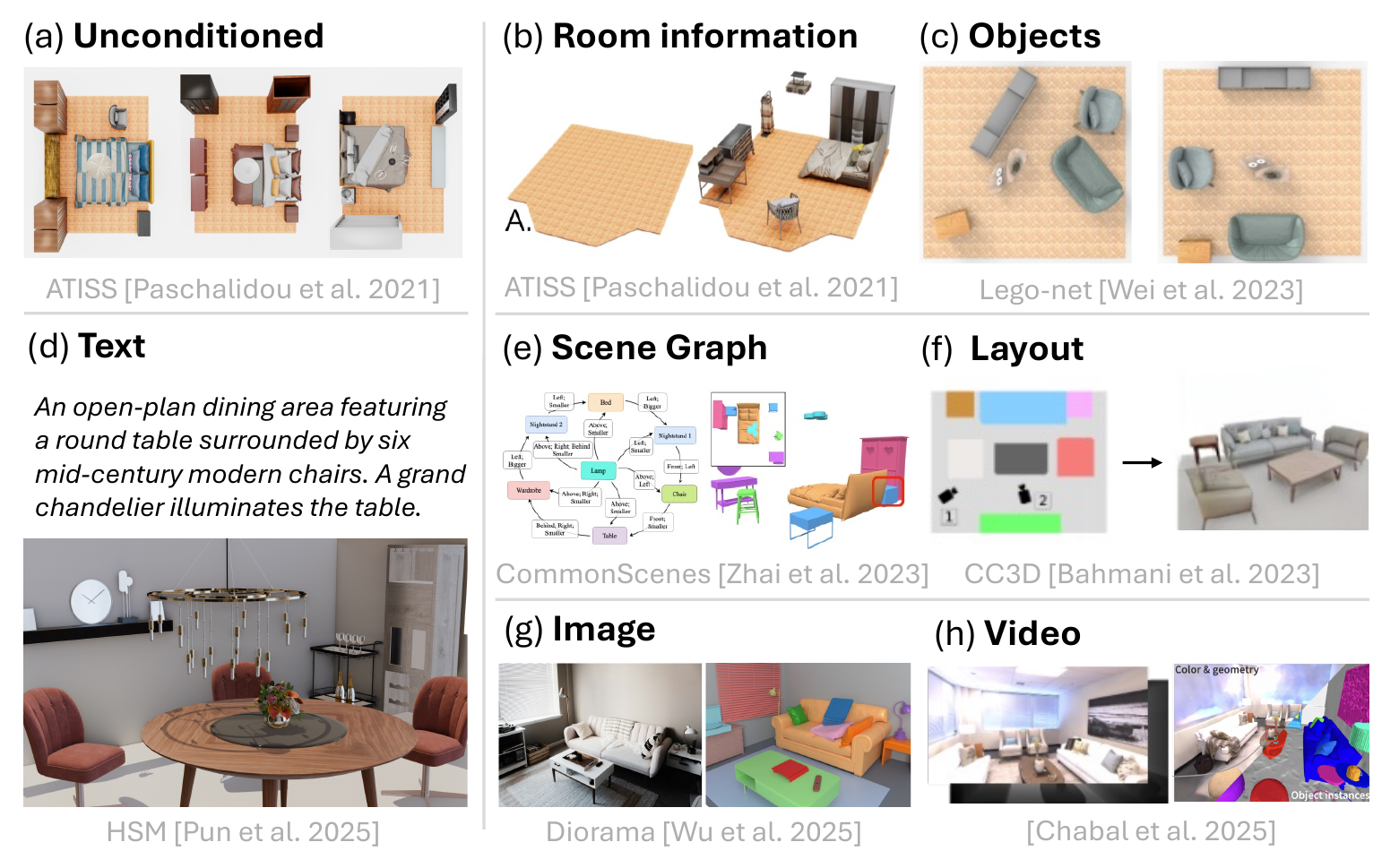}
  \vspace{-4pt}
  \caption{
  \color{black}
  Examples of different input conditions (\cref{sec:scene-conditioning}) and corresponding generated scenes.
  }
  \label{fig:input-conditions}
\end{figure}

\subsection{Conditioning}
\label{sec:scene-conditioning}

While scenes can be generated without any conditioning, it is often useful to provide guidance so that the output matches specific requirements.
Conditioning can take many forms (see \cref{fig:input-conditions}), ranging from minimal signals (e.g., room type) to highly detailed inputs (e.g., partial layouts or images of scenes).
An effective generation system should respect the conditioning faithfully, while completing the remaining aspects of the scene in a plausible manner.

\mypara{Room information.}
The simplest conditioning is specifying the desired room type, such as ``bedroom'' or ``kitchen.''
This constrains the set of relevant objects and their typical arrangements.
It can also enable the use of models specialized for different room categories~\cite{wang2019planit,tang2024diffuscene}.
More detailed room-level inputs include floorplans~\cite{paschalidou2021atiss,hu2024mixed,ccelen2025design}, which define the spatial boundaries for placing objects.
A floorplan can be represented as a 2D mask or a polygonal outline.
Additional architectural elements, such as door and window locations~\cite{wang2021sceneformer,sun2025semlayoutdiff}, provide further constraints: they must remain unobstructed and often influence functional placements (e.g., an umbrella stand near the door or a sofa facing a window).

\mypara{Partial scene.}
Another common form of conditioning is a partially specified scene in which some objects are already placed~\cite{sanchez2003constraint,fu2017adaptive,ma2018language,bucher2025respace}.
This provides context for the generation process, which can then add missing objects, refine layouts, or complete the scene.
Partial inputs can range from a rough arrangement of a few key items to a nearly finished scene that requires modification.
Such conditioning is especially useful for scene completion, editing, and interactive design scenarios.

\mypara{Text.}
Natural language conditioning offers a flexible and intuitive way to describe the desired scene~\cite{coyne2001wordseye,chang2015text}.
Prompts can range from short phrases (e.g., ``a modern office'')~\cite{zhang2024style} to detailed descriptions specifying room type, required objects, spatial relationships, and stylistic attributes~\cite{yang2024holodeck,pun2025hsm}.
Text can also express negative constraints by excluding objects or features.
However, language is inherently ambiguous, and phrases like ``a cozy living room'' may be interpreted differently depending on context and cultural bias, posing challenges for generation.

\mypara{Image.}
Images can serve as visual cues for guiding scene generation.
A single RGB perspective image is the most common form, providing a direct reference for objects and layout that the generated scene should reproduce~\cite{zhou2025roomcraft,huang2025video}.
However, a single view captures only part of the scene, making it difficult to fully constrain 3D structure.
Panoramic images mitigate this limitation by covering a 360$^\circ$ view, offering more complete information on the layout and visible objects~\cite{zhang2021deeppanocontext,dong2024panocontext}.

\mypara{Video or multi-view images.}
Video sequences or multi-view images provide richer conditioning signals than a single image~\cite{chabal2025online,maninis2022vid2cad}.
They help resolve scale-depth ambiguities and place objects into a global 3D coordinate frame.
At the same time, the multi-view setting introduces challenges such as occlusion, objects entering or leaving the field of view, and tracking errors that may fragment or confuse object identities, all of which can harm the quality of the generated scene.

\mypara{Scan.}
3D scans offer direct structural conditioning.
They capture room geometry and existing objects explicitly, typically as volumetric grids~\cite{avetisyan2019scan2cad} or point clouds~\cite{fisher2015activity,li2020openrooms}.
Generation models can then align CAD objects~\cite{avetisyan2019scan2cad} or add missing elements to complete the scene~\cite{keshavarzi2020scenegen}.
The challenge lies in effectively interpreting noisy or incomplete scan data and integrating it with learned priors to produce coherent, high-quality scenes.

\mypara{Human pose.}
Beyond conditioning directly specifying scene structure or appearance, some works incorporate human-centric signals~\cite{ye2022scene,yi2023mime,nie2022pose2room}.
A sequence of human poses captures how people interact with the scene, providing cues about free space, object placements, and functional arrangements.
Such conditioning emphasizes affordances and usability, guiding generation toward scenes supporting human activities.

\begin{figure*}[t]
  \centering
  \includegraphics[width=\linewidth]{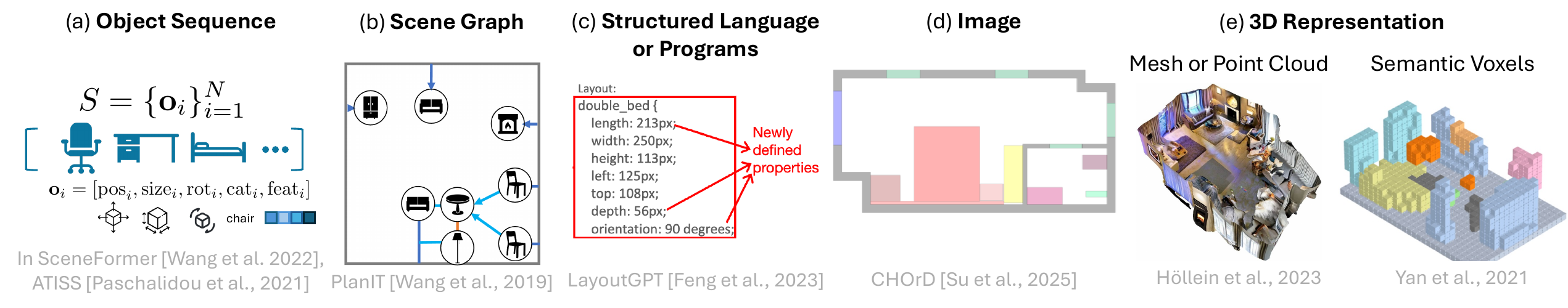}
  \vspace{-4pt}
  \caption{
    \color{black}
    \emph{Scene representations} (\cref{sec:scene-representation}).
    During scene generation, the scene can be represented as a set or sequence of objects with attributes (e.g., object category, position, size, orientation), a graph including objects and relationships between the objects, or structured language or programs.
    For better encoding of appearance and spatial relationships between objects, it is possible to represent the scene as images or 3D representations.
    Monolithic 3D representations such as meshes and point clouds that do not break the scene into objects, need extra steps to extract the objects.
    In contrast, semantic-aware 3D representations can allow for easier extraction of objects.
  }
  \label{fig:blueprint-representation}
\end{figure*}

\begin{figure}[t]
  \centering
    \includegraphics[width=\linewidth]{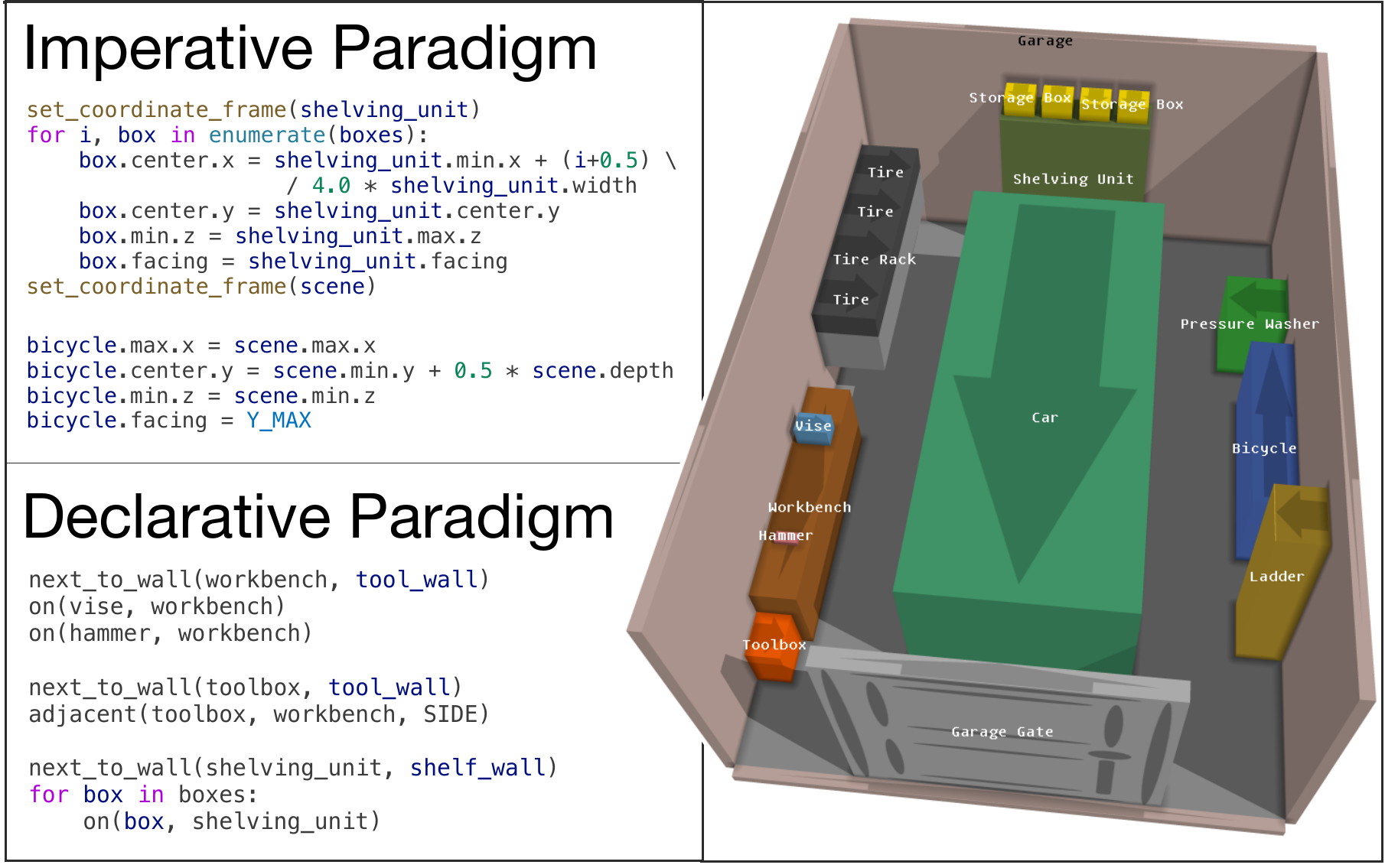}
  \caption{
    \color{black}
    Example of imperative vs declarative programs.
    Declarative programs often require an optimization module to preserve constraints.
    Figure adapted from \citet{gumin2025imperative}.
  }
  \label{fig:programs}
\end{figure}

\begin{figure*}[t]
  \centering
  \includegraphics[width=\linewidth]{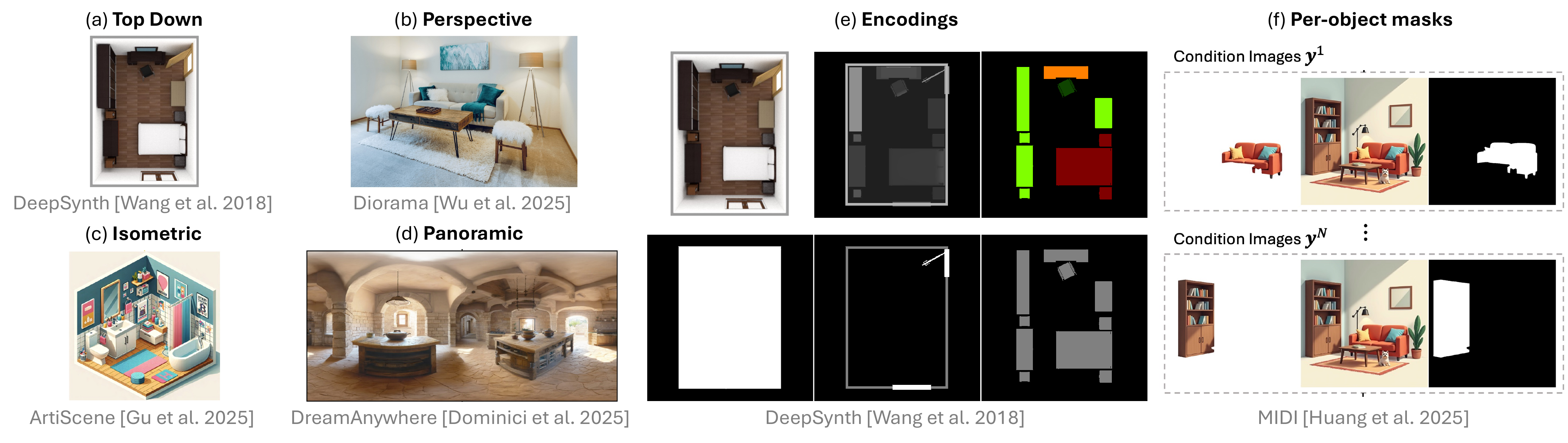}
  \vspace{-6pt}
  \caption{
    \color{black}
    Different ways to use images to represent the scene including: (a) top-down, (b) perspective, (c) isometric, and (d) panoramic.  
    Each option can encode different information (e), or have separate masked images for each object (f).
    Images contain rich information about object appearance and relationship to other objects.
    However, images are a partial specification of the scene (e.g., RGB images do not specify object instances, and a single perspective image can only capture part of the scene).
    Image representations are often augmented with additional information and metadata to form hybrid representations~\cite{wang2019planit,zhang2020deep}.
    Overall, images can serve as a source of both input conditioning and knowledge.
  }
  \label{fig:image-representation}
\end{figure*}

\subsection{Representation}
\label{sec:scene-representation}

Indoor scene synthesis relies fundamentally on how the underlying representation structures the generation process.
A variety of different representations are used to model the scene during the process of generation (see \cref{fig:blueprint-representation}).
This section reviews the principal paradigms of scene representation, outlining their modeling strategies, advantages, and limitations.

\mypara{Object sequences.}
An object sequence representation (\Cref{fig:blueprint-representation} (a)) encodes an indoor scene as a sequence of objects, each represented by a feature vector capturing essential attributes such as the object category label $c_i$.
In early work, the object sequence only contains basic information such as position $(x_i, y_i, z_i)$, size $(w_i, l_i, h_i)$, and orientation $\theta_i$ of the object~\cite{wang2021sceneformer, zhang2020deep, paschalidou2021atiss, leimer2022layoutenhancer}.
More recently, an object shape feature $f_i$ is introduced to better control retrieval or generation of each object~\cite{hu2024mixed,yang2024physcene,sun2025reltriple}.
Formally, a scene $S$ with $N$ objects is represented by $S = \{\mathbf{o}_1, ..., \mathbf{o}_N\}$, where:
\begin{equation*}
    \mathbf{o}_i = [x_i, y_i, z_i, w_i, l_i, h_i, \theta_i, c_i, f_i]
\end{equation*}
This representation is simple and compact, allowing for easy integration with sequential generative models such as Transformers.
However, it inherently lacks explicit spatial relationships, making interactions between objects indirectly modeled.

\mypara{Scene graphs.}
Scene graph-based representations (\Cref{fig:blueprint-representation} (b)) encode indoor scenes as graphs capturing objects and their relationships.
The structure can take various forms, including parse trees~\cite{purkait2020sg}, directed graphs~\cite{luo2020end, wang2019planit,lin2024instructscene,yao2024conditional}, or hierarchies~\cite{qi2018human,li2019grains}.
Objects are represented as nodes, and edges capture spatial or semantic relationships such as support or adjacency.
In hierarchical or tree-based variants, groups of objects are recursively nested to reflect multi-level spatial organization.
This explicit modeling of relationships---whether flat or hierarchical---enables complex spatial reasoning and supports structured scene manipulation.
However, scene graph representations require careful design of the structure and relation types, introduce computational challenges to determine the relationship between objects, and often face challenges with collision management due to implicit geometric constraints.

\mypara{Structured language and programs.}
Structured language representations (\Cref{fig:blueprint-representation} (c)) describe scenes using text or programs, specifying objects and their attributes in a human-readable way.
Approaches vary from language encoded data-structures (e.g., CSS-like descriptors listing object types and placements)~\cite{feng2023layoutgpt} to
declarative programs that provide constraints of how the objects should be placed relative to each other~\cite{sun2024layoutvlm} to
imperative programs that explicitly construct or manipulate scenes step-by-step~\cite{tam2024scenemotifcoder,pun2025hsm} (\cref{fig:programs}).
The choice of language ranges from custom domain-specific languages (DSLs) tailored for scene description to widely used scripting interfaces such as the Blender Python API~\cite{hu2024scenecraft} or general Python-based libraries.
This allows leveraging the expressive power and compositionality of programming languages for scene synthesis.
While such representations benefit from intuitive control and leverage LLMs for open-vocabulary or procedural generation, they heavily depend on parsing and execution accuracy, and often lack explicit geometric grounding, which can lead to unrealistic scene layouts.

\mypara{Images and videos.}
Scenes can also be represented as images (\Cref{fig:blueprint-representation} (d)), with different choices for the viewpoint and encoding (\cref{fig:image-representation}).
Common viewpoints include top-down (or bird's-eye view) which captures well the dominant objects in a room, perspective which offers a more natural view commonly found in photographs, and more recently isometric and panoramic views which offer a wider field of view.
Top-down views can take the form of single-channel semantic maps~\cite{su2025chord}, RGB images~\cite{zhang2020deep}, or multi-channel maps where each channel encodes a different attribute such as object category, orientation, or size~\cite{wang2018deep,ritchie2019fast}.
This format provides explicit pixel-level spatial information in the horizontal plane and allows flexible encoding of scene attributes.
However, top-down images lack vertical detail, can miss small objects due to resolution limits, and often require post-processing to recover object instances.
Perspective~\cite{wang2024architect} and isometric~\cite{dong2025hiscene,gu2025artiscene} views provide richer visual detail but demand more complex reconstruction pipelines.
Recent works extend these approaches by generating short video clips of scenes~\cite{huang2025video}, leveraging video generation models to capture richer priors about object layouts.
Overall, image-based scene representations align naturally with image generation models such as GANs and diffusion models, while video-based representations further benefit from recent progress in generative video modeling.

\mypara{3D representation.}
\textit{Monolithic 3D representations} (\Cref{fig:blueprint-representation} (e)) model the entire scene in a single unstructured representation, without decomposing into individual objects or parts.
Common approaches include implicit neural functions~\cite{lyu2023learning}, dense feature volumes~\cite{jiang2020local}, and neural fields~\cite{mildenhall2021nerf}, each encoding spatial occupancy~\cite{lee2024semcity, lu2024infinicube}, geometry~\cite{meng2025lt3sd}, or appearance~\cite{engstler2025syncity} in a unified latent space.
These methods capture both global spatial structure and local geometric detail in one representation.
This is a straightforward way to support generation of high-fidelity, coherent scenes, but also results in high memory and computational requirements.
Moreover, the lack of explicit object decomposition limits controllability for editing or semantic manipulation tasks.
Some methods include semantic features through \textit{semantic-aware 3D representations} such as semantic voxel grids~\cite{yang2021indoor} or 3D heatmaps encoding functionality~\cite{fisher2015activity}.
Depending on the 3D representation used, there may be high computational or memory costs.
For instance, dense voxel grids can encode detailed 3D information, allowing for direct operations such as voxel overlap for collisions but requiring tradeoffs between resolution and compute.

\begin{figure}[t]
  \centering
  \includegraphics[width=\linewidth]{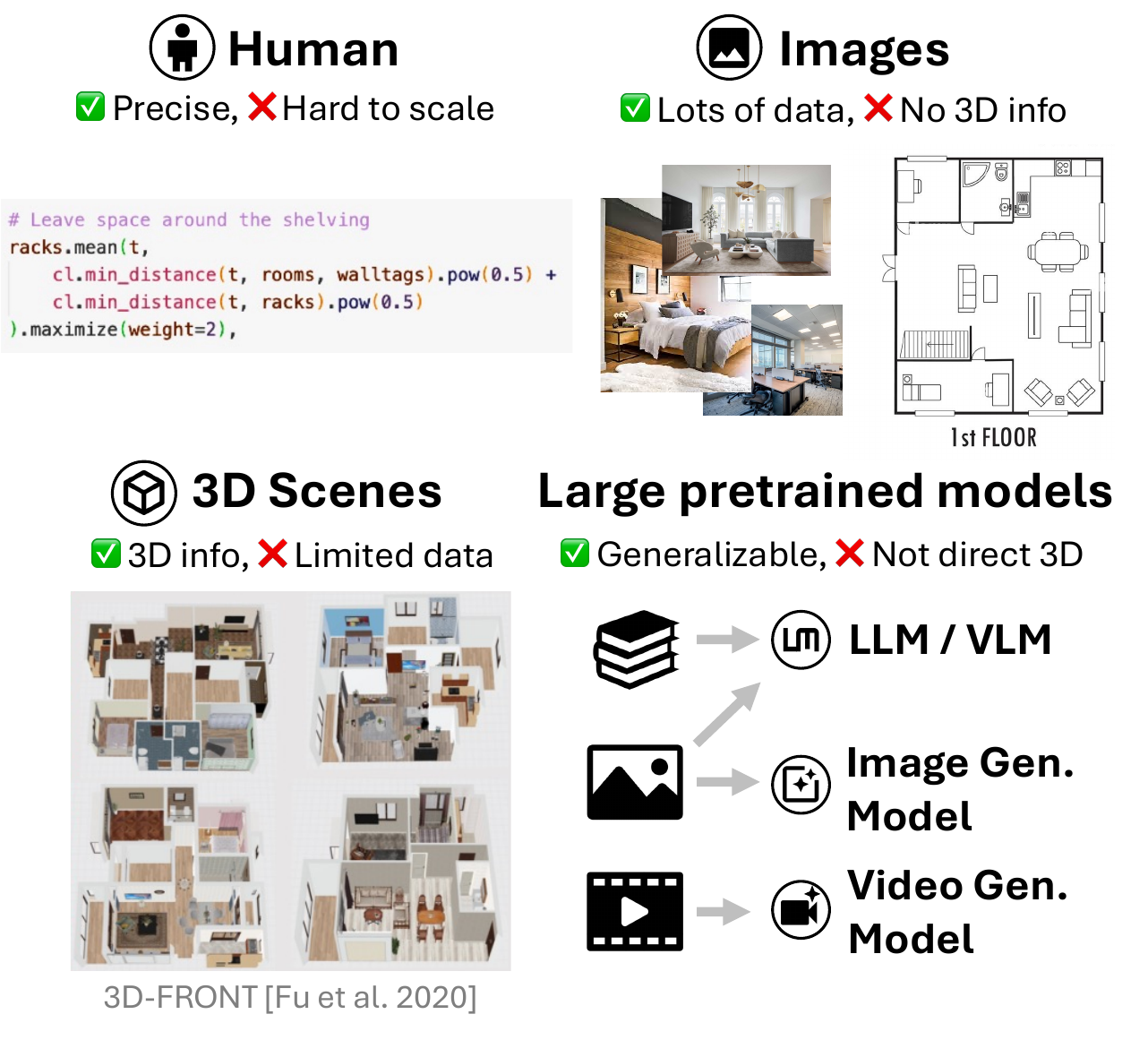}
  \vspace{-4pt}
  \caption{
  \color{black}
  Sources of \emph{knowledge} (\cref{sec:scene-knowledge}): human provided, images, 3D scenes, or large models pretrained on datasets of text / images / videos.
  Human-provided constraints work well for small numbers of scene and object types, but are hard to scale up.
  Depending on the source, the knowledge is high-level semantic priors (e.g., from language) or explicit 3D priors on object placement (e.g., from 3D scenes).
  While there is an abundance of text and image data, there is much less publicly available 3D scene data.
  }
  \label{fig:knowledge}
\end{figure}

\subsection{Knowledge}
\label{sec:scene-knowledge}

In creating real-world scenes, interior designers incorporate principles about the arrangements of furniture or objects based on practical considerations, geometrical principles, social norms, and cultural practices. For instance, most scenes involve symmetries in arrangements and place objects in alignment with other objects or architecture, such as a bed parallel to the wall.
To acquire this knowledge, research in scene generation typically follows one of three approaches (see \cref{fig:knowledge}):
1) procedural generation of scenes based on heuristics (encoding human knowledge of where objects go into procedural rules)~\cite{deitke2022procthor,raistrick2024infinigen};
2) 3D scene generation by learning priors from data~\cite{fisher2012example,wang2018deep,paschalidou2021atiss,tang2024diffuscene}; and
3) leveraging LLMs to extract world knowledge~\cite{fu2024anyhome,yang2024holodeck,aguina2024open}.
Recently, there has been increasing focus on the third line of work (using LLMs for world knowledge) in order to handle more diverse types of scenes, as it is challenging to scale heuristics (limited by human coding effort) and learning priors from 3D data (limited by available data).
For instance, most prior work on 3D scene generation is trained with a single, fairly limited dataset: 3D-FRONT~\cite{fu20213dfront}, which has sparsely populated bedrooms, living rooms, and dining rooms.
Enticingly, the large amount of common sense and world knowledge encoded in LLMs would allow for handling arbitrary scene types with arbitrary types of objects populating the scene.

\mypara{Human-authored heuristics.}
Procedural generation methods often rely on humans to encode knowledge about design principles, such as from interior design and intuitive human preferences, into explicit procedures or algorithms for generating scenes or assets~\cite{zhao2021luminous, deitke2022procthor, raistrick2024infinigen, aria}.
While these methods benefit from interpretability and more guaranteed enforcement of human design principles, they are hard to generalize due to the manual work required to incorporate new knowledge, and limited by the need to balance different design principles.

\mypara{2D images.} 
Some methods leverage 2D image data to learn priors for 3D generation, especially due to the limited quantity of 3D scene data and larger quantity of images of indoor scenes~\cite{poole2022dreamfusion, yu2024wonderworld, yu2024wonderjourney, wang2024architect, ling2025scenethesis, ni2025wonderfree, fu2024anyhome, dong2025hiscene}.
While 2D images lack depth information for accurate 3D localization, they naturally capture the distribution of real scenes and implicit scene design knowledge.
However, 2D views are inherently partial and biased, suffering from occlusions, a restricted field-of-view, and other limitations that make it challenging to translate from 2D to 3D.

\mypara{3D scenes.}
Methods trained on 3D scene datasets attempt to leverage existing 3D scene data to extract design principles~\cite{paschalidou2021atiss, tang2024diffuscene, yang2024physcene, zhai2023commonscenes, lin2024instructscene}.
These scene datasets are typically authored by humans with relevant expertise~\cite{kolve2017ai2, gan2020threedworld,fu20213dfront,khanna2023hssd}.
Compared to 2D images, major advantages of this type of 3D scene data include its compositional nature and more explicit representation of the 3D space and relationships between objects.
However, 3D scene datasets are limited in size as they require significant effort to create, subsequently resulting in limited diversity and complexity in existing datasets.
Furthermore, differences in the conventions and geometry of 3D assets as well as intellectual property issues (see \cref{sec:ethical-legal}) can make it challenging to easily compose new scenes based on existing datasets, despite their prevalent use across various applications.

\mypara{LLMs and VLMs.} 
LLM- and VLM-based approaches extract design principles encoded in text and visual data in order to apply that knowledge to scene generation~\cite{feng2023layoutgpt, fu2024anyhome, yang2024holodeck, ccelen2025design, sun2024layoutvlm, hu2024scenecraft, pun2025hsm}.
Explicit sources of knowledge include descriptions of scenes as well as descriptions of design principles found in books or other documentation sources.
In addition, VLMs can leverage 2D image data of scenes to learn from the visual representations of said scenes and correspond them more directly to textual descriptions.
Thus, pretrained LLMs and VLMs lend themselves to serving as knowledge bases, augmented further by an ability to retrieve information from the web and other data sources.
While benefiting from the vast amount of documentation of design principles in text and image data, VLMs have difficulty translating textual representations of this knowledge to 3D space to produce consistent and plausible scenes~\cite{tam2025sceneeval}.

\begin{figure}[t]
  \centering
  \includegraphics[width=\linewidth]{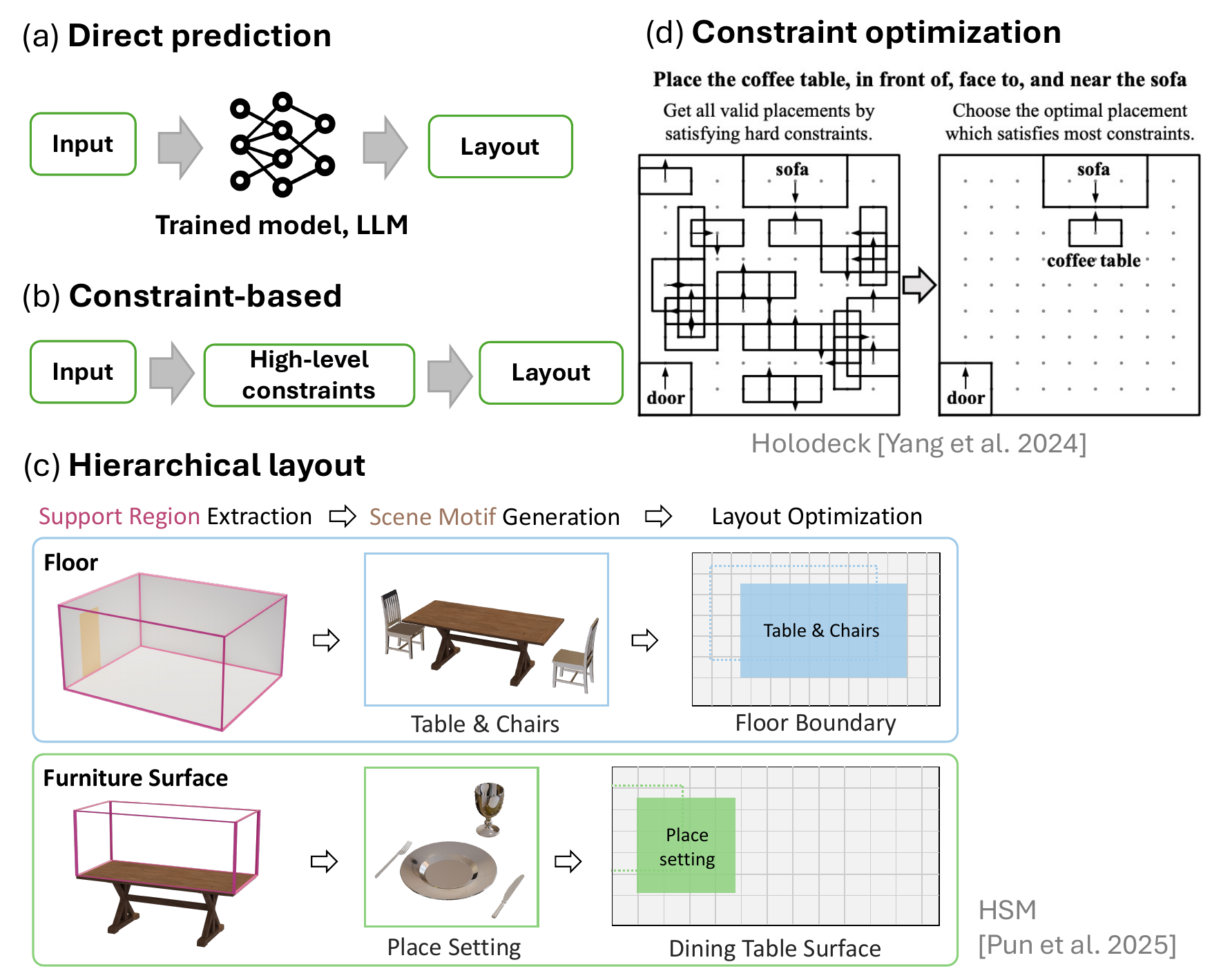}
  \caption{
    \color{black}
    During \emph{layout} (\cref{sec:layout-generation}), object categories (or embeddings) are sampled and a coarse layout placement is determined.
  }
  \label{fig:layout}
\end{figure}

\subsection{Layout Generation}
\label{sec:layout-generation}

Scene generation models leverage the knowledge base and input conditioning to predict 1) what objects should be present in the scene; and 2) how the objects should be arranged (i.e., the scene layout).
The layout should satisfy both the explicit relative spatial constraints between objects in the input as well as implicit human design principles.
To accommodate these, it is useful to break down arrangement of the objects into several phases: a) a high-level specification of the semantic relationship between objects; b) a coarse layout of the objects (or subset of the objects); and c) exact placement of the objects based on object geometry and ensuring physical plausibility (i.e., no collisions, proper support).  
Depending on the input specification and scene generation method, some of these phases are potentially skipped.
For instance, deep-learning based models trained on 3D data typically go directly from the input conditions to output layout specification without necessarily explicitly modeling the three phases.
In this section we will focus on phase a) and b) and defer discussion of c) to \cref{sec:placement-refinement}.
 
In \cref{fig:layout}, we show broad strategies for how layout is achieved: direct prediction, layout via semantic constraints, and hierarchical layout.
In direct prediction, a model generates the layout directly from the input as is common for many deep learning models trained on 3D data.
Some works such as LayoutGPT~\cite{feng2023layoutgpt} prompt an LLM to generate the layout directly.
An alternative approach is to first obtain a set of constraints that specifies the relationships between objects, and then either give the constraints to a learned model to generate the coarse layout, or to solve a constraint optimization problem.
It is also possible to perform the layout problem in a hierarchical manner, where objects are arranged at different scales (small objects arranged on a table, furniture arranged in a room, etc.)~\cite{sun2025hierarchically,pun2025hsm}.
Here, we discuss in more detail how different approaches tackle layout generation.

\mypara{Human-in-the-loop.}
Some methods rely on humans-in-the-loop to layout the scene,
with some asking users to specify all of the required objects~\cite{merrell2011interactive,zhao2021luminous}, and others coordinating with human artists to spatially arrange the objects~\cite{merrell2011interactive, huang2023aladdin} using a graphical interface.
This primarily allows methods to automate and improve other aspects of scene generation and most directly incorporates human design principles into generating good scenes, at the cost of manual effort to generate complete scenes.

\mypara{Procedural rules.}
To intuitively apply interior design principles for placing objects, some methods construct a set of rules for step-by-step generation of scenes~\cite{deitke2022procthor,raistrick2024infinigen,aria}.
These rules can be represented algorithmically as in a decision-based flow~\cite{deitke2022procthor}, or as compact procedural programs based on domain-specific languages~\cite{raistrick2024infinigen,aria}.
Furthermore, these methods often introduce stochasticity into the design process: rather than producing a single deterministic output, they randomly sample choices such as object counts, asset selections, and poses within the ranges permitted by the rules, so that a single rule set can yield many diverse scene variations~\cite{deitke2022procthor,raistrick2024infinigen}.
These methods are interpretable due to their explicit encoding of design principles, but they are hard to generalize either due to the inflexibility of extending complex rule-based flows or due to the manual work required to craft additional procedural routines.

\mypara{Constraints.}
Rather than constructing procedural algorithms, other methods convert human design principles into a set of mathematical constraints or density functions which can subsequently be solved to generate object arrangements.
The constraints can be represented as a mixture of density functions~\cite{merrell2011interactive, jiang2012learning}, or in a hierarchical scene graph format with relative relationships~\cite{yu2011make, chang2014learning, qi2018human, zhao2021luminous}.
To sample scene layouts under the specified constraints, most methods use a Markov Chain Monte Carlo (MCMC) sampler~\cite{merrell2011interactive, yu2011make, yeh2012synthesizing, qi2018human, zhao2021luminous}, and Gibbs sampling where direct sampling is difficult~\cite{jiang2012learning}.
This approach allows direct determination of whether a sampled solution satisfies all of the constraints and thus design principles and scene description.
However, building the set of constraints to define a scene cannot easily generalize to new types of constraints without significant manual effort.
Further, solving a set of constraints can be complex for challenging scene descriptions.

\begin{figure}[t]
  \centering
  \includegraphics[width=\linewidth]{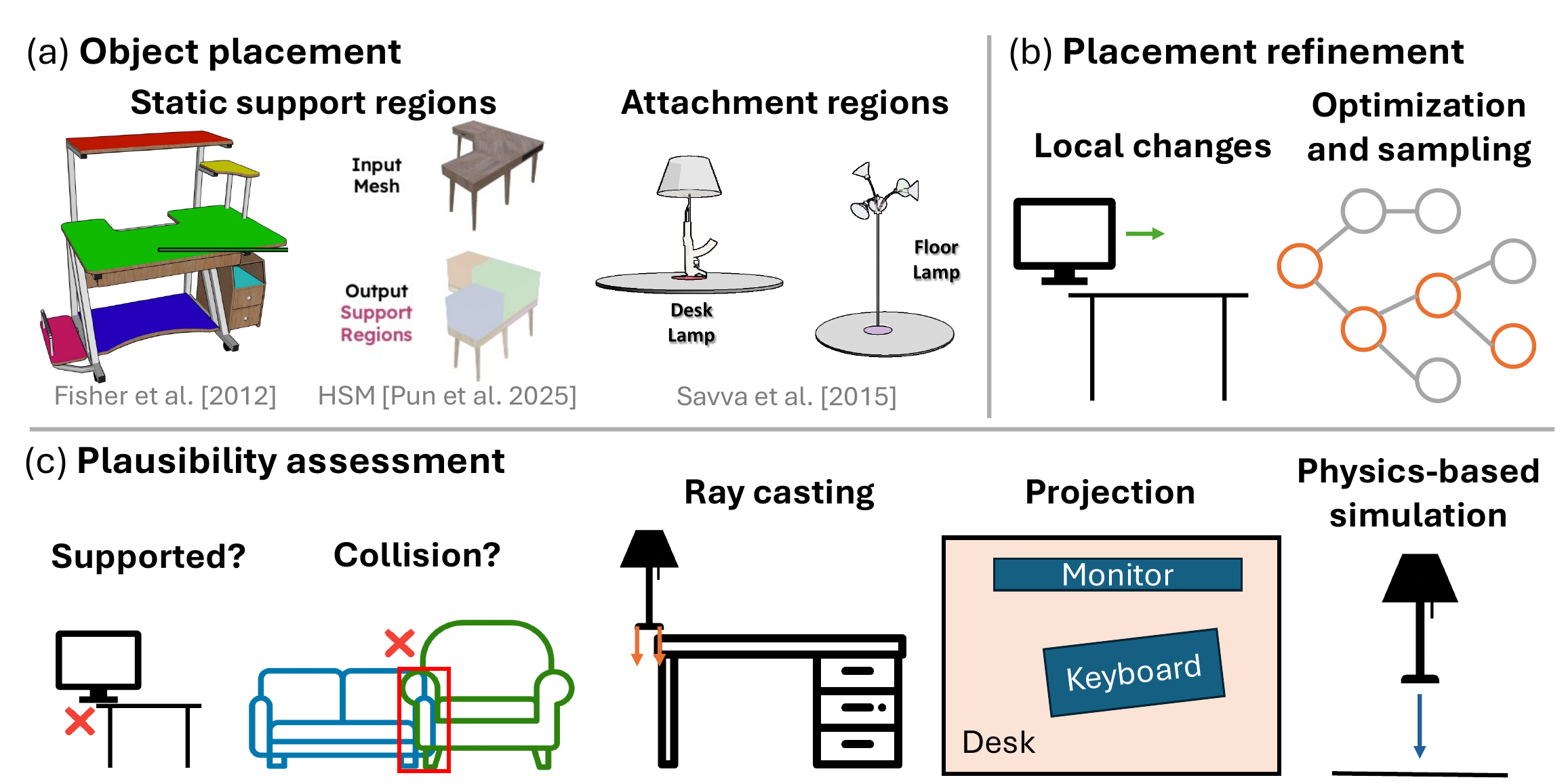}
  \caption{
    \color{black}
    During \emph{object placement and refinement} (\cref{sec:placement-refinement}), 
    the geometry of objects is taken into account to determine physically plausible placements (properly supported and collision free).
    To do this, it is necessary to (a) identify support and attachment regions for objects; (b) perform optimization and sampling to ensure plausible placements; and (c) assess physical plausibility by checking whether objects are properly supported, and detecting and scoring collisions and inter-penetrations.
    Strategies for plausibility assessment include: ray casting, image-based projections and reasoning over images, and physics-based simulation.
  }
  \label{fig:placement}
\end{figure}

\mypara{Statistical learning.}
Statistical models learn from example scenes to capture which objects tend to co-occur and how they are typically arranged.
Some methods represent this knowledge with probabilistic structures such as Bayesian networks and Gaussian mixture models~\cite{fisher2012example}, And-Or graphs with Gibbs distributions~\cite{dema2014relevancy, qi2018human}, or scene graphs with priors on object occurrence, support relations, and relative positions~\cite{chang2014learning, chang2015text}.
Others model co-occurrence using factor graphs combined with k-means-based arrangement models~\cite{kermani2016learning}.
Sampling strategies such as Metropolis-Hastings, simulated annealing, Gibbs sampling, or local search are then used to generate layouts consistent with these learned priors, sometimes in conjunction with explicit constraints.
While these approaches can reproduce common co-occurrence patterns and coarse spatial statistics, they often struggle to enforce exact counts, fine-grained relationships, or adapt to novel constraints, since they inherit strong biases from the particular statistics they encode.
At the same time, they alleviate the need for manually hand-crafting rules or constraints by directly extracting priors from data.

\mypara{Deep learning.}
Learned methods include models that have been specifically trained on 3D scene datasets to sample object types and placements. 
Autoregressive methods rely on iteratively generating and placing each object in the scene, including recursive neural networks~\cite{li2019grains} and transformers~\cite{paschalidou2021atiss}.
Diffusion-based methods, on the other hand, represent the scene layout in matrix form, similar to an image, and leverage a discrete iterative denoising process to map from sampled noise to an internal scene representation of the object classes, sizes, and poses~\cite{zhai2023commonscenes,tang2024diffuscene,lin2024instructscene,yang2024physcene}.
While these methods learn directly from 3D scene datasets, they are limited by the relatively low volume and diversity of 3D data, often being limited to only a few common room types. %

\mypara{LLMs and VLMs.}
LLM- and VLM-based models either leverage encoded knowledge or retrieval to propose object classes and layouts in either a textual or visual representation.
LLMs are typically used to generate lists of objects to place in the scene and propose placements of objects either in a structured representation~\cite{fu2024anyhome, yang2024holodeck, ccelen2025design, pun2025hsm} or code~\cite{feng2023layoutgpt, sun2024layoutvlm, hu2024scenecraft, pun2025hsm}.
VLMs can be used to generate image representations of the scene, which can subsequently be translated to 3D~\cite{wang2024architect}.
Since LLMs are exposed to significant amounts of world knowledge, they can easily generate lists of objects that are semantically relevant for a particular room type or description.
However, language models often lack precision in matching specific input conditions, such as generating the specified number of objects, and fail to translate scene descriptions into a valid layout due to a lack of robust 3D spatial understanding.

\subsection{Object Placement and Refinement}
\label{sec:placement-refinement}

Object placement and refinement aims to address geometric inconsistencies that arise after layout generation, especially with 3D meshes. 
Many methods, particularly deep learning-based, produce layouts with mesh collisions, floating objects, and objects placed out of bounds, mainly because they do not account for physical constraints. 
These conflicts compromise the physical plausibility essential for downstream applications. 
To ensure the plausible placement of objects, there are two common strategies: 1) iterative placement of single objects into a scene while (mostly) ensuring physical plausibility; and 2) optimization and sampling of object placements for plausibility.
In both cases, it is also necessary to consider techniques for assessing the plausibility of a placement.
This section discusses strategies for object placement and refinement of object placements (\cref{fig:placement}).

\mypara{Object placement.}
While long a subproblem in compositional scene generation, the placement of objects has recently been studied on its own~\cite{huang2025fireplace,abdelreheem2025placeit3d}.
For the placement of single objects, it is important to be able to identify regions or surfaces on which other objects can be placed, and to be able to determine whether the object is placed free of collision and with proper support.  
\textbf{\textit{Support region detection}} identifies valid surfaces (e.g., floor, walls, ceilings, furniture) where objects can be stably placed.
Most works treat this as an annotation or pre-processing step~\cite{fisher2012example,chang2014learning, pun2025hsm} on individual objects.
Several datasets~\cite{kolve2017ai2,yenamandra2023homerobot} provide \emph{receptacle} annotations of where other objects can be placed.
Other works algorithmically determine the support surface, either by taking the top-most flat surface~\cite{deitke2022procthor} or using more advanced techniques.
Fisher et al.~\cite{fisher2012example} segment meshes into planar support surfaces using a region growing algorithm.
HSM~\cite{pun2025hsm} extracts planar regions by clustering mesh faces, fitting planes and classifying them as horizontal or vertical with clearance constraints. 
\textbf{\textit{Attachment regions.}} Parallel to identifying support surfaces, it is also important to identify the side or point at which the object should be attached.
It is common to annotate what side of an object attaches to other objects~\cite{deitke2022procthor} or for that to be learned from data~\cite{chang2014learning}.

\mypara{Placement refinement.}
Optimization and sampling can be used to refine the placement of objects by incorporating support and collision terms in the objective function~\cite{fisher2012example}.
\textbf{\textit{Collision detection \& resolution}.} Heuristics can also be used to resolve collisions.
RoboGen~\cite{wang2023robogen} resolves collisions by detecting intersecting objects and pushing their centers of mass apart along collision normals. 
HSM~\cite{pun2025hsm} applies adaptive horizontal displacements based on penetration depth, and preserves each object's support regions (e.g., floor bound, attached on floor, mounted on ceiling).

\mypara{Placement plausibility assessment.}
There are several different strategies for identifying proper support and collision detection. 
\textbf{\textit{Ray casting}}
ensures objects are properly supported from their corresponding surfaces such as floors, walls, ceilings, or object surfaces.
Holodeck~\cite{yang2024holodeck} uses ray casting to initialize small objects on larger surfaces to ensure they are properly supported. 
HSM~\cite{pun2025hsm} refines object placement by ray casting according to each object's support region (e.g., floor, wall, ceiling, furniture).
\textbf{\textit{Projection}} methods~\cite{wang2024chat2layout} project (or render) the profile of the object to be placed onto the support surface.
Then image-based techniques can be used to determine whether there are collisions and sufficient support.
Instead of casting many different rays, this approach leverages faster raster-based rendering, which can work better than ray-casting for more complex shapes.
\textbf{\textit{Physics-based simulation}} is an alternative to projection or ray-tracing.
For instance, objects can be placed on a support surface by dropping an object from above, and letting the physics simulation ensure support contact is tight and free of collisions~\cite{shinya1995laying,xu2002constraint}.
Another approach is to integrate a physics-aware optimization module to enforce stability constraints, which ensures objects rest stably on their parent surfaces to simulate gravity.
One example is Scenethesis~\cite{ling2025scenethesis} which integrates such constraints with signed distance fields. %
Physics-based simulation can be expensive, and often requires the use of shape approximations such as convex decompositions~\cite{lien2007approximate,mamou2016volumetric,wei2022approximate} for faster computation.
Improperly initialized placements can cause simulations to explode (due to initial intersections), and require additional information for each asset (object masses, which objects are fixed).
An advantage of physics-based simulation is that the resulting scenes are readier for use in simulation frameworks for embodied AI and robotics.

\begin{figure}[t]
  \centering
  \includegraphics[width=\linewidth]{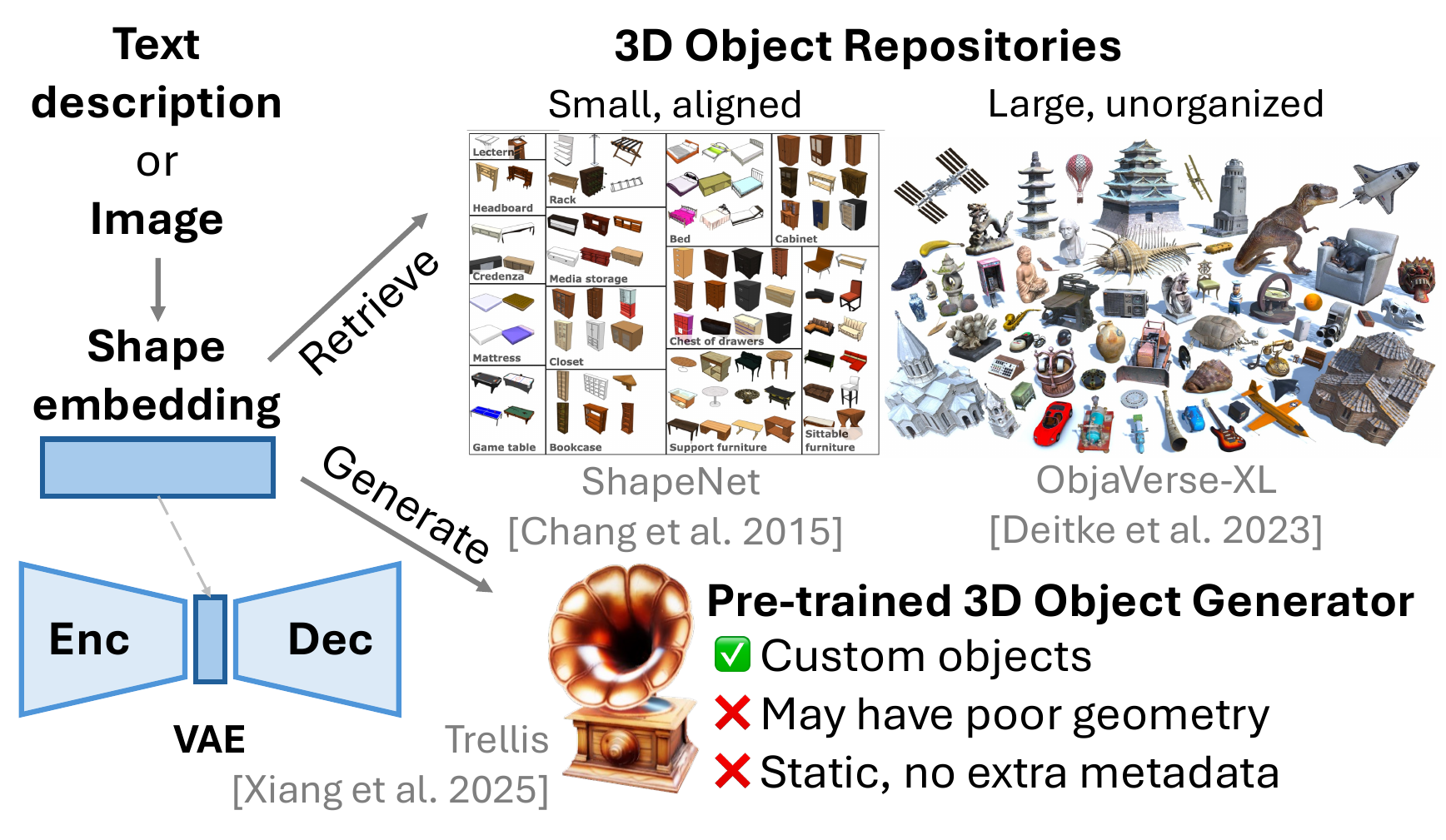}
  \vspace{-5pt}
  \caption{
    \color{black}
    Objects can be retrieved from a repository of 3D shapes, or generated using an object shape generator (\cref{sec:object-shapes}).
    Both retrieval and generation can be done with shape embeddings extracted from a text description (can be as simple as object category) or from an image.
    It is common to train a specialized VAE for shape embeddings and use that for retrieval or generation.
  }
  \label{fig:object_shapes}
\end{figure}

\subsection{Object Shapes}
\label{sec:object-shapes}

To turn a scene layout into a complete 3D scene, the layout must be populated with concrete object shapes.
Broadly, there are two ways to obtain these shapes: retrieving them from an existing dataset or generating them from scratch (see \cref{fig:object_shapes}).

\begin{figure*}[htb]
  \centering
  \includegraphics[trim={0 0 0 3px},clip,width=\linewidth]{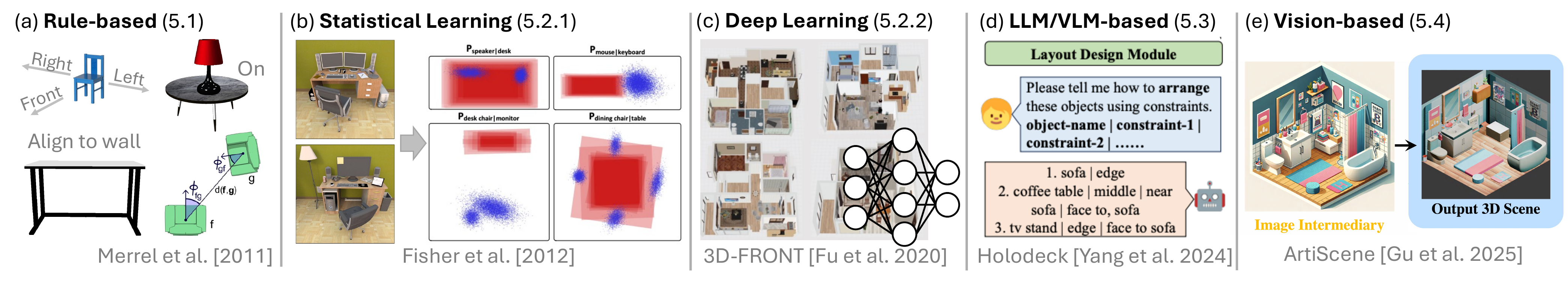}
  \vspace{-5pt}
  \caption{
  \color{black}
  Comparison of method families for scene generation.
  Monolithic methods generate 3D scenes without consideration to individual objects, while our survey focuses on compositional 3D generation.
  Compositional scene generation started with rule-based methods (a, \cref{sec:method-rule-based}) that use heuristics to map between common spatial relations and geometric placements, and rules for encoding common object arrangements.
  Supervised methods (\cref{sec:method-supervised}) learned distributions of objects and their placements based on 3D scene datasets.
  Early data-driven methods used statistical models such as Bayes Nets (b, \cref{sec:statistical-learning-methods}) to learn object co-occurrences and distributions over relative placements, and then iteratively sample and optimize object placements.
  With the development of larger datasets and neural network architectures, deep learning models (c, \cref{sec:deep-learning-methods}) used larger amounts of training data to learn the object arrangement distributions and sample from them.
  More recent methods leverage pretrained models for open-vocabulary scene generation, by prompting LLMs (d, \cref{sec:method-llm-based}) or using image generation models to obtain an initial image and then decomposing the image into individual objects (e, \cref{sec:method-image-based}).
}
  \label{fig:method-comparison}
\end{figure*}

\mypara{Retrieval.}
Retrieval-based approaches assume access to a database of 3D object shapes, from which suitable candidates can be selected to populate a scene~\cite{fisher2012example,wang2018deep,paschalidou2021atiss}.
Several cues can guide retrieval, including object category, object size, and similarity in a learned embedding space.
Category-based retrieval requires both the generated layout and the database shapes to be annotated with object categories, which is common in layout generation pipelines.
Size-based retrieval, typically using bounding box dimensions, is often combined with category information to further narrow down candidate shapes.
More recently, embedding-based retrieval has become popular, using approaches such as CLIP~\cite{radford2021learning} and DuoDuoCLIP~\cite{lee2024duoduo} that align text, images, and sometimes shapes in a shared space.
In this setting, embeddings of database shapes (from text descriptions, rendered images, or directly from 3D data) are precomputed, and suitable objects are retrieved by comparing these to the embedding of a query, which can be text or image-based.
For example, Diorama~\cite{wu2024diorama} adopts a hierarchical retrieval strategy: first narrowing candidates with text embeddings, then ranking them using image similarity.
The retrieved shapes are then placed into the scene according to the layout specification.

\mypara{Generation.}
Object shapes can also be generated directly~\cite{huang2024midi}.
This eliminates the need for retrieval from a database of object shapes, and allows for more flexibility in generating unique shapes that may not exist in a database.
Similar to retrieval, object shapes are typically generated based on object category, text description, image, or embedding.
There are also procedural generation approaches that represent objects as visual programs and generate the object shapes by executing the program~\cite{raistrick2024infinigen}.
These approaches typically only work for objects composed of simple geometric primitives, such as boxes and cylinders, and struggle to model complex shapes.
For a broader review of text-to-shape methods, see \citet{lee2024text}.

\mypara{Challenges.}
Both retrieval and generation face important challenges.
Retrieval relies on databases that are diverse, well-annotated, and normalized in terms of scale and orientation.
Otherwise, additional modules are required to standardize the retrieved shapes.
Generation methods must ensure that outputs are realistic and artifact-free, which remains difficult for complex geometries.
Beyond obtaining objects, laying out into a scene poses its own difficulties.
While placing objects on the floor is straightforward, supporting relations (e.g., books on shelves) require reasoning about 3D geometry and identifying spatial regions on supporting objects that can accommodate placement of the supported object.

\subsection{Architecture}
\label{sec:scene-architecture}

Apart from the objects, the architecture of a scene, including elements such as walls, floors, ceilings, doors, and windows, plays a crucial role in defining its overall structure and functionality.
The floor establishes the valid region for object placement, while openings such as doors and windows influence the layout by constraining movement and sight lines.
Some methods~\cite{savva2016pigraphs,zhai2023commonscenes} omit architectural components entirely, focusing solely on arranging objects within an empty volume.

\mypara{Fixed template.}
A simple strategy is to assume a fixed architectural layout for all scenes.
For example, DiffuScene~\cite{tang2024diffuscene} uses a 6m~$\times$~6m square room as a constant boundary, applied post-hoc to all generated scenes.
Another option is to sample from a set of predefined candidates~\cite{zhao2021luminous}.
This approach simplifies the generation process but limits the diversity of the resulting scenes.

\mypara{User input.}
Many approaches instead rely on architectural information provided as part of the user input~\cite{wang2021sceneformer,paschalidou2021atiss,para2023cofs,yi2023mime,maillard2024debara}.
This information can take several forms, such as room dimensions (e.g., length and width) for rectangular spaces~\cite{feng2023layoutgpt}, or a 2D floor plan that specifies the room boundaries and shape~\cite{paschalidou2021atiss,yi2023mime,gao2023scenehgn}.
Elements like doors and windows may also be included to constrain object placement~\cite{sun2025semlayoutdiff}.
This way, the architectural layout serves as a strong geometric prior that anchors the generation process.

\mypara{Automatic generation.}
Architectural elements can also be generated automatically.
The simplest approach is to create a rectangular room after the objects have been placed, enclosing them within a fitted floor plan~\cite{lin2024instructscene}.
More sophisticated methods generate detailed architectural structures, including walls, doors, and windows, either using procedural generation techniques~\cite{deitke2022procthor}, or by prompting LLMs to design plausible layouts~\cite{yang2024holodeck,fu2024anyhome,pun2025hsm}.
Alternatively, architecture can be synthesized via explicit optimization: \citet{wu2018miqp} formulate interior layouts as a mixed-integer program under constraints such as room size and adjacency, while \citet{feng2016crowd} optimize mid-scale layouts with crowd-simulation objectives that account for mobility and accessibility.
There is also a line of work that focuses specifically on room layout generation~\cite{nauata2021house,shabani2023housediffusion}, producing multi-room floor plans that can then be used for scene generation.

\section{Fundamental Techniques}
\label{sec:techniques}

While specific approaches vary, scene generation methods fundamentally largely solve two core problems: modeling the prior of plausible scene configurations, and performing inference to generate layouts satisfying both input conditions and plausibility constraints.
In this section, we review the foundational tools that have been used to address these problems in the context of compositional 3D scene generation.
We emphasize how each technique is adapted to the specific challenges of compositional 3D scene generation, such as a variable number of objects, a mix of discrete and continuous attributes, and inter-object relationships and constraints.
Readers familiar with these fundamentals may skip ahead to \cref{sec:methods}.

\subsection{Prior Representations}
\label{sec:techniques-priors}

As in \cref{sec:definition}, we refer to a scene $S = \{ O, L, A \}$ as a collection of objects $O$, their layout $L$, and the architectural elements $A$.

\mypara{A probabilistic view of scenes.}
Let $x$ denote conditioning signals (text, images, a partial scene, a room type, etc.; see \cref{sec:scene-conditioning}).
A common abstraction is to model a conditional distribution
\begin{equation}
    p_{\theta}(S \mid x),
\end{equation}
where $\theta$ are learned or hand-specified parameters.
In this view, generation means producing samples of $p_{\theta}(S \mid x)$.
However, directly modeling $p_{\theta}(S \mid x)$ is challenging due to the complexity of indoor scenes, which involve a mix of discrete and continuous variables, hard constraints, and variable object counts.
As such, many methods rely on assumptions or approximations to make modeling tractable.

\begin{figure}[t]
  \centering
  \includegraphics[width=\linewidth]{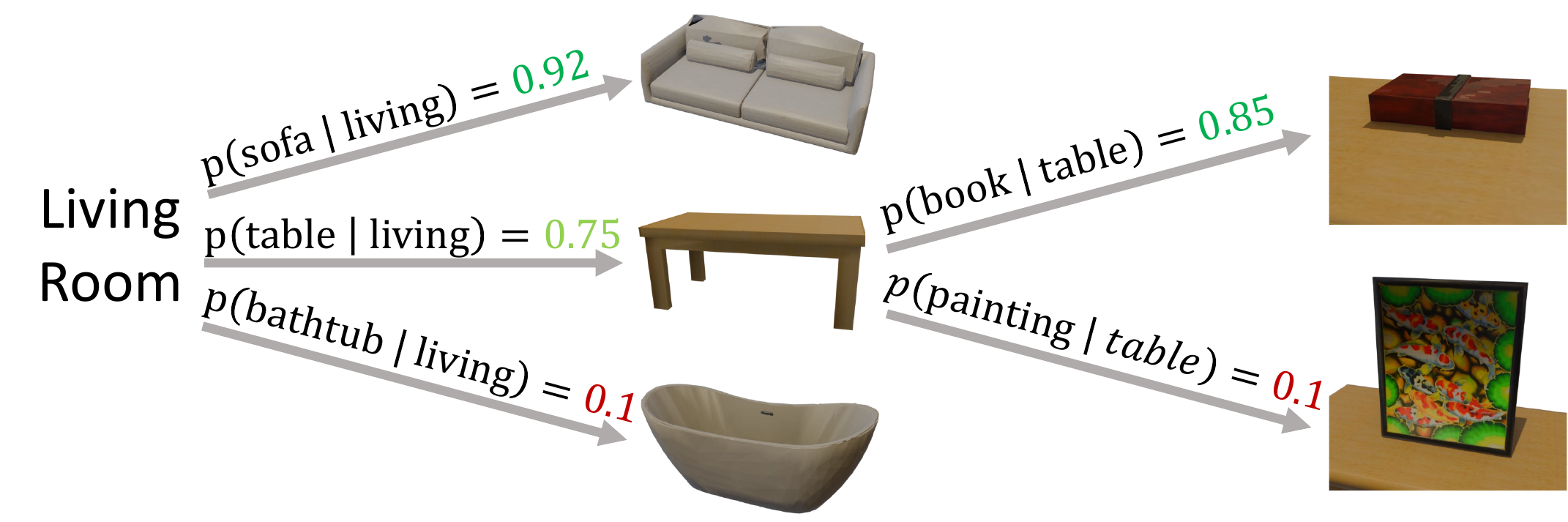}
  \caption{
    \color{black}
    Example Bayesian network prior for scene generation.
    The room type variable (e.g., Living Room) conditions the distribution over object categories (e.g., table), which in turn condition the distribution over supported objects placed on them (e.g., book or painting on a table).
  }
  \label{fig:bayes_net_example}
\end{figure}

\mypara{Graphical and density models as priors.}
Early statistical approaches often build explicit priors over object presence and relationships.
Graphical models represent a joint distribution by factorizing it into simpler local terms~\cite{koller2009probabilistic}.
For example, a Bayesian network factorizes as:
\begin{equation}
	p(S) = \prod_{i} p\big(s_i \mid \mathrm{pa}(s_i)\big),
\end{equation}
where $s_i$ are scene variables and $\mathrm{pa}(\cdot)$ are parents in a directed acyclic graph.
In scene generation, variables typically encode room types, object categories, or support relationships.
As illustrated in \cref{fig:bayes_net_example}, a room type variable conditions the presence of object categories (e.g., sofas or tables in a living room), which in turn condition supported object categories (e.g., cups or paintings placed on a table), capturing hierarchical semantic and functional dependencies.
This factorization encodes co-occurrence structure and conditional dependencies, facilitating object suggestion and sampling.
For continuous relations (e.g., relative distances and orientations), methods frequently fit simple densities like Gaussians and Gaussian mixture models (GMMs)~\cite{bishop2006pattern}, or use nonparametric kernel density estimation (KDE)~\cite{parzen1962estimation} to approximate empirical distributions.
For example, GMMs can model multimodal patterns in relative object placements (e.g., chairs around a table) as:
\begin{equation}
    p(\Delta x) = \sum_{k=1}^{K} \pi_k\,\mathcal{N}(\Delta x \mid \mu_k, \Sigma_k),
\end{equation}
where $\Delta x$ is a relative position vector, and $\{\pi_k, \mu_k, \Sigma_k\}$ are mixture weights, means, and covariances.
Nonparametric Bayesian models such as Dirichlet process mixture models (DPMMs)~\cite{antoniak1974mixtures} extend mixtures to a flexible number of components, supporting motif discovery and long-tail structure.
Factor graphs~\cite{kschischang2001factor} provide an alternative representation of $p(S)$ as a product of local factors, which is often convenient for combining heterogeneous cues---such as semantic relations, geometric relationships, and constraints---within a single model.
There is no single best choice among these representations; rather, the selection depends on the specific relationships to be modeled and the desired inference procedures.

\mypara{Energy-based models and constraints.}
Many systems define a scoring function for candidate layouts rather than a normalized probability.
An energy-based model assigns an energy $E_{\theta}(S\mid x)$ (where lower is better), typically as a weighted sum of interpretable terms:
\begin{equation}
	E_{\theta}(S\mid x) = \sum_{k} w_k\,\phi_k(S, x),
\end{equation}
where $\phi_k$ may measure collisions, distance-to-wall preferences, support consistency, accessibility, or other criteria.
When a probabilistic interpretation is required, a common choice is the Gibbs (or Boltzmann) distribution:
\begin{equation}
	p(S\mid x) \propto \exp\big(-E_{\theta}(S\mid x)\big).
\end{equation}
Hard constraints can be enforced by assigning infinite energy to invalid configurations, whereas soft constraints contribute finite penalties, providing a flexible way to incorporate diverse requirements.

\mypara{Neural parameterizations and learning objectives.}
Modern methods often replace hand-designed priors with neural networks (CNNs, transformers, GNNs) trained on scene datasets, either to predict layouts directly or to parameterize $p_{\theta}(S\mid x)$.
Different architectures provide distinct inductive biases: convolutions for grid-like top-down representations, attention for variable-length sets or sequences, and message passing for graphs.
The core learning objectives vary by model family, as described next.

\mypara{Autoregressive factorization.}
Autoregressive models impose an ordering on the variables, factorizing the joint distribution into a product of conditional distributions:
\begin{equation}
	p(S) = \prod_{t=1}^{T} p\big(s_t \mid s_{<t}\big).
\end{equation}
In scene generation, $s_t$ may represent the attributes of the $t$-th object (e.g., category, pose, size) or a token in a structured representation.
This formulation transforms generation into sequential prediction---common with transformers---and supports conditional editing by fixing specific tokens while sampling others.
Since scenes are naturally unordered sets, many works mitigate order sensitivity by randomizing object order during training or employing set-aware masking strategies.

\mypara{Latent-variable models (VAEs).}
Variational autoencoders (VAEs) introduce a latent code $z$ to capture scene variability in a low-dimensional space.
In compositional indoor scene generation, the scene is often represented as a \emph{scene graph}, where objects are nodes and edges encode predefined relationships.
VAE-based methods encode the graph into $z$ and decode $z$ back to a graph, then use the decoded graph to retrieve object assets and compose the final scene.
Formally, a conditional VAE defines a generative model $p_{\theta}(S\mid z,x)$ with prior $p(z)$, and trains an encoder $q_{\phi}(z\mid S,x)$.
The objective maximizes the Evidence Lower Bound (ELBO) on $\log p_{\theta}(S\mid x)$~\cite{kingma2013auto}:
\begin{equation}
	\log p_{\theta}(S\mid x) \ge
	\mathbb{E}_{q_{\phi}(z\mid S,x)}\big[\log p_{\theta}(S\mid z,x)\big]
	- \mathrm{KL}\big(q_{\phi}(z\mid S,x)\,\|\,p(z)\big).
\end{equation}
In this setting, the reconstruction term encourages recovering the target scene graph structure and object attributes, while the KL term regularizes $z$ to support sampling diverse but valid graph compositions.

\mypara{Adversarial training (GANs).}
Generative Adversarial Networks (GANs) learn to synthesize samples by training a generator against a discriminator~\cite{goodfellow2014generative}.
In compositional indoor scene generation, GAN-based methods often represent a scene as a fixed tensor, such as an object sequence or a semantic voxel grid.
The generator produces this tensor, and a differentiable rendering step composes it into an image, which is used to train the discriminator.
A compact formulation is:
\begin{equation}
	\min_G\max_D\; \mathbb{E}_{S\sim p_{\mathrm{data}}}[\log D(R(S))] + \mathbb{E}_{z\sim p(z)}[\log(1-D(R(G(z))))].
\end{equation}
Here, $G$ maps latent codes $z$ to the scene tensor $S$, and $R(\cdot)$ renders the composed scene to the discriminator space.
The training process encourages $G$ to generate scene tensors that render to realistic images, while $D$ learns to distinguish real from generated compositions.
Because the adversarial signal is computed on rendered images, it mainly rewards visual realism, so physical plausibility typically must be enforced separately~\cite{yang2021indoor}.

\mypara{Diffusion and score-based models.}
Diffusion models define a forward noising process that gradually corrupts data into noise, then learn a reverse denoising process to generate samples~\cite{sohl2015deep,ho2020denoising}.
For a scene representation encoded as a fixed-size tensor (e.g., a padded set of object attribute vectors), a typical Gaussian forward step is given by:
\begin{equation}
	y_t = \sqrt{\alpha_t}\,y_{t-1} + \sqrt{1-\alpha_t}\,\epsilon, \quad \epsilon\sim\mathcal{N}(0,I),
\end{equation}
where $y_0$ is the original data, $t=1,\ldots,T$ indexes time steps, and $\{\alpha_t\}$ controls the noise schedule.
The learned reverse process then predicts the noise (or score) to iteratively denoise the sample.
In the context of scene generation, a common choice is to represent scenes as fixed-size tensors by padding or masking to a maximum object count.
Generation proceeds by starting from pure noise and applying the learned denoising steps conditioned on $x$.
A key challenge in scene generation is modeling both discrete (e.g., category) and continuous (e.g., pose, size) object attributes, for which mixed discrete-continuous diffusion models provide one solution~\cite{hu2024mixed}.

\subsection{Inference and Optimization}
\label{sec:techniques-inference}

\begin{algorithm}[t]
\caption{Metropolis-Hastings for Scene Generation}
\label{alg:mcmc}
\begin{algorithmic}[1]
\Require $S_0$, $p(S\mid x)$, $q(S' \mid S)$
\Ensure $S_T$
\For{$t = 0 \to T-1$}
    \State Propose new scene $S' \sim q(S' \mid S_t)$
    \State Calculate acceptance ratio $\alpha = \min\left(1, \frac{p(S' \mid x) \, q(S_t \mid S')}{p(S_t \mid x) \, q(S' \mid S_t)}\right)$
    \State Sample $u \sim \mathcal{U}(0, 1)$
    \If{$u < \alpha$}
        \State $S_{t+1} \gets S'$ \Comment{Accept proposal}
    \Else
        \State $S_{t+1} \gets S_t$ \Comment{Reject proposal}
    \EndIf
\EndFor\\
\Return $S_T$
\end{algorithmic}
\end{algorithm}

Once a model is defined, generation relies on an inference procedure to produce samples or find optimal configurations.
For many modern deep generative models (such as autoregressive models, VAEs, and GANs), inference is straightforward and computationally efficient, typically involving a direct forward pass or ancestral sampling $s_t \sim p(s_t|s_{<t})$.
In contrast, statistical models defined by unnormalized energy functions, hard constraints, or complex dependencies often require iterative search or optimization to find valid solutions.
Beyond these extremes, sampling can generate a set of candidate scenes that are reranked or filtered by a separate, potentially more expensive, global scorer capturing constraints and aspects absent from the initial generation model, enabling an additional layer of refinement.

\mypara{Iterative sampling for unnormalized distributions.}
When the probability $p(S\mid x)$ is defined only up to a normalization constant (as in energy-based models or factor graphs), direct sampling is generally intractable.
Markov Chain Monte Carlo (MCMC) methods address this by constructing a Markov chain that converges to the target distribution~\cite{gelman1995bayesian}.
The core technique is the Metropolis--Hastings (MH) algorithm, detailed in \cref{alg:mcmc}.
Given a current scene $S_t$, the method proposes a new state $S'$ (Line~2) and accepts it with probability $\alpha$ (Line~3).
This mechanism is particularly effective for complex distributions typically found in scene generation, where the acceptance ratio cancels out the intractable normalization constant.

Variations of MCMC have also been widely used in scene synthesis.
Because scenes vary in object count, \emph{Reversible Jump MCMC (RJMCMC)}~\cite{green1995reversible} extends the proposal step $q(S'\mid S)$ to include trans-dimensional moves, such as adding or deleting objects, while ensuring detailed balance is maintained.
Similarly, \emph{Gibbs sampling}~\cite{geman1984stochastic} can be viewed as a special case where the proposal distribution is the conditional distribution of a single variable $p(s_i\mid s_{\neg i})$; this choice yields an acceptance probability of $\alpha=1$ (Line~6 is always true), making it highly efficient when these conditionals are easy to sample.
While computationally expensive compared to modern neural inference, these iterative methods offer flexibility in handling arbitrary, non-differentiable constraints.

\mypara{Optimization and constraint solving.}
Instead of sampling, many applications frame scene generation as finding the optimal configuration that minimizes an energy function or maximizes a plausibility score.
\emph{Simulated Annealing (SA)}~\cite{kirkpatrick1983optimization} adapts MCMC for this purpose by sampling from $p \propto \exp(-E/T)$. Using a decaying temperature schedule $T$, it transitions from global exploration of discrete layout changes to local refinement, helping to escape local optima in the rugged scene energy landscape.
\emph{Position Based Dynamics (PBD)}~\cite{muller2007position}, adapted from physics simulation, provides a robust iterative solver that adjusts object positions to satisfy valid configurations, enabling efficient enforcement of hard geometric constraints like non-penetration.
Simpler greedy strategies like \emph{Hill Climbing} and \emph{Iterated Local Search (ILS)}~\cite{lourenco2003iterated} are effective for fast local adjustment of object poses, while \emph{Gradient Descent} enables precise optimization of continuous attributes when the scene representation and objectives are differentiable.

The prior representations and inference algorithms discussed here serve as the building blocks for the papers we survey next.
In \cref{sec:methods}, we categorize scene generation approaches by their core methodology, examining how they uniquely combine these techniques to synthesize complex 3D environments.

\section{Scene Generation Methods}
\label{sec:methods}

Scene generation methods can be broadly categorized based on how they handle the generation process, the type of knowledge they leverage, and the representation of the generated scenes (\cref{fig:method-comparison}).
In this section, we review the most common approaches to compositional 3D scene generation.
We start with rule-based methods in \cref{sec:method-rule-based}, which rely on handcrafted rules and heuristics to assemble scenes.
Next, we discuss supervised methods in \cref{sec:method-supervised}, which learn from annotated datasets to generate scenes.
Then, we explore more recent LLM/VLM-based methods in \cref{sec:method-llm-based}, which leverage large language and vision models to guide scene generation.
Finally, we discuss vision-based methods in \cref{sec:method-image-based}.

\begin{figure*}[t]
  \centering
  \includegraphics[width=\linewidth]{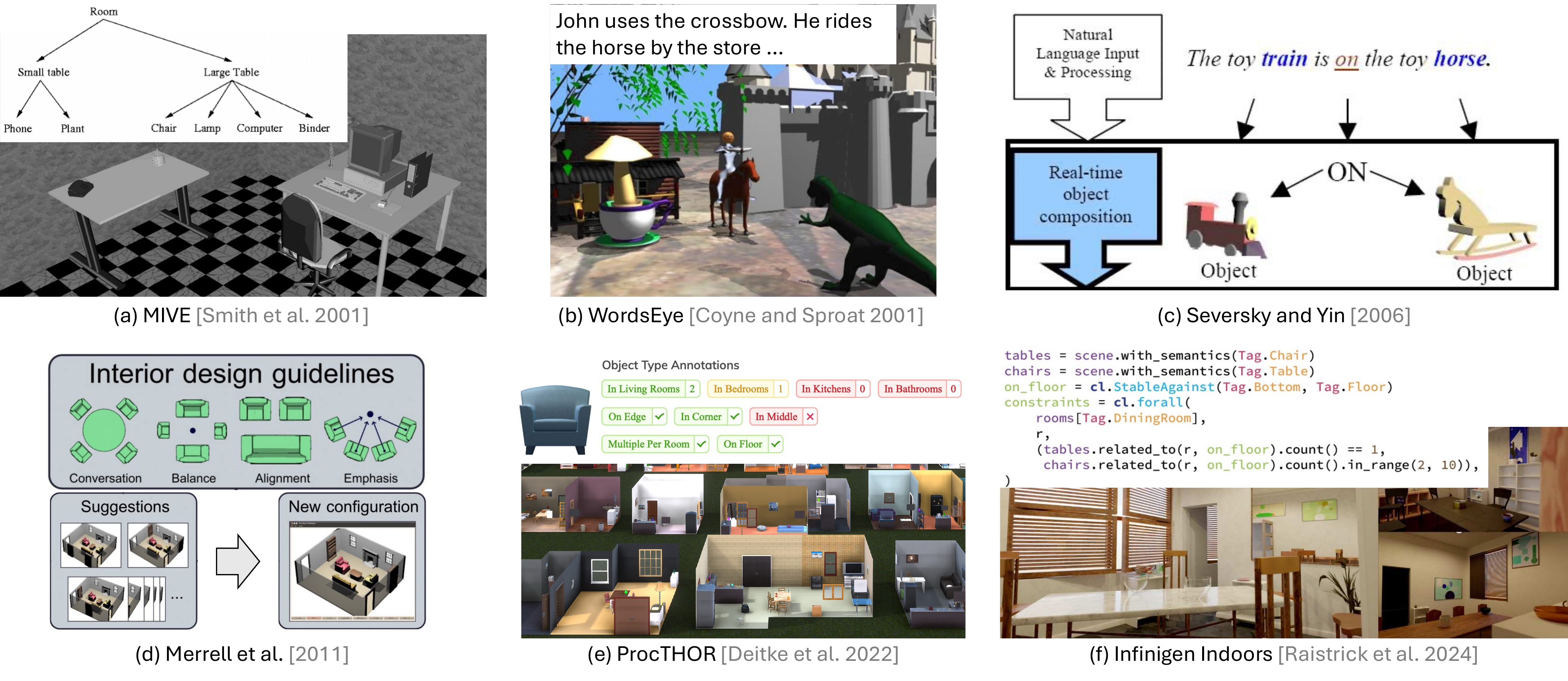}
  \vspace{-6pt}
  \caption{
    \color{black}
    Representative rule-based methods for 3D scene generation (\cref{sec:method-rule-based}).
    Initial scene generation systems were rule-based and allowed for interaction using mouse clicks (a,d), or language (b).
    Objects were placed based on constraints mapping to geometric rules (a-c) with some systems incorporating interior design rules (d).
    More recently, rule-based systems have been used to generate scenes for embodied AI and vision learning (e,f).
    Figures adapted from those in the original papers.
  }
  \label{fig:methods_rules_overall}
\end{figure*}

\subsection{Rule-based}
\label{sec:method-rule-based}

\begin{table*}[th]
\centering
\resizebox{0.85\linewidth}{!}%
{
\begin{tabular}{lIRKLPOQ}

\toprule
& \multicolumn{1}{c}{\cellcolor{inputcolumn}Input} & Representation & Knowledge & Layout & Placement & \multicolumn{2}{c}{\cellcolor{objectshapecolumn}Object} \\
\midrule

Object Associations~\cite{bukowski1995object} & \inputcompletescene{}\inputuserinteraction{} & \representationscenegraph{} & \knowledgehuman{} & \generationhuman{}\generationrules{} & \placementraycast{} &  &  \\
Put~\cite{clay1996put} & \inputcompletescene{}\inputuserinteraction{}\inputtextfixed{} & \representationscenegraph{}\representationthreedscene{} & \knowledgehuman{} & \generationhuman{}\generationrules{} &  &  &  \\
CAPS~\cite{xu2002constraint} & \inputcompletescene{}\inputuserinteraction{}\inputconstraints{} & \representationthreedscene{} & \knowledgehuman{} & \generationhuman{}\generationconstraints{} & \placementphysics{} & \objectretrieval{} &  \\
\citet{merrell2011interactive} & \inputcompletescene{}\inputuserinteraction{} & \representationsequence{} & \knowledgehuman{} & \generationhuman{}\generationconstraints{} &  &  &  \\
MIVE~\cite{smith20013d} & \inputcompletescene{}\inputuserinteraction{}\inputconstraints{} & \representationscenegraph{} & \knowledgehuman{} & \generationhuman{}\generationconstraints{} &  &  &  \\
\citet{shinya1995laying} & \inputcompletescene{}\inputuserinteraction{} & \representationscenegraph{} & \knowledgehuman{} & \generationhuman{}\generationconstraints{}\generationrules{} & \placementphysics{} &  &  \\
\citet{seversky2006real} & \inputtextfree{} & \representationthreedscene{} & \knowledgehuman{} & \generationrules{} & \placementcollision{} & \objectretrieval{} &  \\
WordsEye~\cite{coyne2001wordseye} & \inputtextfree{} & \representationstructuredlang{} & \knowledgehuman{} & \generationrules{} &  & \objectretrieval{} & \retriextracategory{} \\
ProcTHOR~\cite{deitke2022procthor} & \inputroomtype{} & \representationsequence{}\representationimage{} & \knowledgehuman{}\knowledgethreedscenes{} & \generationrules{} & \placementcollision{} & \objectretrieval{} & \retriextrarandomsample{} \\
DPS~\cite{pfefferkorn1975heuristic} & \inputconstraints{}\inputobjectinfo{}\inputfloorshape{} & \representationimage{} & \knowledgehuman{} & \generationconstraints{} &  &  &  \\
\citet{sanchez2003constraint} & \inputconstraints{}\inputobjectinfo{}\inputpartialscene{} & \representationsequence{} & \knowledgehuman{} & \generationconstraints{} &  & \objectretrieval{} &  \\
LARJ-MCMC~\cite{yeh2012synthesizing} & \inputobjectinfo{}\inputfloorshape{}\inputfunctionalzones{} & \representationsequence{} & \knowledgehuman{} & \generationconstraints{} &  &  &  \\
Infinigen Indoors~\cite{raistrick2024infinigen} & \inputconstraints{} & \representationscenegraph{} & \knowledgehuman{} & \generationconstraints{} &  & \objectgeneration{} &  \\
\citet{weiss2018fast} & \inputcompletescene{} & \representationsequence{} & \knowledgehuman{} & \generationconstraints{} &  &  &  \\
\citet{wang2023rearrange} & \inputcompletescene{} & \representationscenegraph{} & \knowledgehuman{}\knowledgethreedscenes{} & \generationconstraints{} &  &  &  \\
\citet{zhao2016relationship} & \inputcompletescene{} & \representationthreedscene{} & \knowledgehuman{}\knowledgethreedscenes{} & \generationconstraints{} &  & \objectretrieval{} & \retriextrageometry{} \\

\bottomrule
\end{tabular}
}

\resizebox{\linewidth}{!}%
{
\setlength{\tabcolsep}{3pt}
\begin{tabular}{llllll}
    {\color{inputcolumndark}\inputcompletescene\ Complete Scene} & {\color{inputcolumndark}\inputobjectinfo\ Object Information} & {\color{representationcolumndark}\representationthreedscene\ 3D Scene} & {\color{knowledgecolumndark}\knowledgethreedscenes\ 3D Scene} & {\color{placementcolumndark}\placementcollision\ Collision Solving} & {\color{objectshapecolumndark}\retriextracategory\ Category} \\
    {\color{inputcolumndark}\inputconstraints\ Constraint} & {\color{inputcolumndark}\inputpartialscene\ Partial Scene} & {\color{representationcolumndark}\representationimage\ Image} & {\color{knowledgecolumndark}\knowledgehuman\ Human} & {\color{placementcolumndark}\placementphysics\ Physics Simulation} & {\color{objectshapecolumndark}\retriextrageometry\ Geometry} \\
    {\color{inputcolumndark}\inputfloorshape\ Floor Shape} & {\color{inputcolumndark}\inputroomtype\ Room Type} & {\color{representationcolumndark}\representationscenegraph\ Scene Graph} & {\color{layoutcolumndark}\generationconstraints\ Constraint} & {\color{placementcolumndark}\placementraycast\ Ray Casting} & {\color{objectshapecolumndark}\retriextrarandomsample\ Random Sample} \\
    {\color{inputcolumndark}\inputtextfree\ Free-form Text} & {\color{inputcolumndark}\inputtextfixed\ Templated Text} & {\color{representationcolumndark}\representationsequence\ Sequence} & {\color{layoutcolumndark}\generationhuman\ Human} & {\color{objectshapecolumndark}\objectgeneration\ Generation} &  \\
    {\color{inputcolumndark}\inputfunctionalzones\ Functional Zone} & {\color{inputcolumndark}\inputuserinteraction\ User Interaction} & {\color{representationcolumndark}\representationstructuredlang\ Structured Language} & {\color{layoutcolumndark}\generationrules\ Rule} & {\color{objectshapecolumndark}\objectretrieval\ Retrieval} &  \\
\end{tabular}

}

\caption{
\color{black}
Table comparing rule-based methods for compositional 3D scene generation (see \cref{sec:method-rule-based}).
\textbf{Input} denotes the type of conditioning the method takes.
\textbf{Representation} denotes how the methods structure the scene information.
\textbf{Knowledge} denotes the data source leveraged for learning scene priors, while \textbf{Layout} indicates how the layout is specified.
\textbf{Placement} indicates the approach used for placing objects in the scene, and \textbf{Object} indicates how the object shapes are obtained.
See legend at bottom for details.
Empty cells indicate components that are not applicable or insufficiently described in the original paper.
All methods rely on human knowledge as the source of rules or constraints that govern layout generation, and many are implemented as interactive systems accepting user input.
}
\label{tab:rule-based-methods}
\vspace{-20pt}
\end{table*}

To generate compositional 3D scenes---where each object is an entity that can be arranged independently---it is crucial to capture the principles that govern plausible arrangements.
Just as humans do not place objects in everyday environments at random but instead follow implicit rules and conventions, rule-based approaches to scene generation seek to formalize these principles into explicit rules or constraints.
One of the earliest such systems is the Design Problem Solver~\cite{pfefferkorn1975heuristic}, which frames object arrangement as a constraint satisfaction problem with 2D polygons specifying object footprints and access regions that must remain unobstructed.
A depth-first search algorithm is employed to find an arrangement that satisfies the constraints.
Subsequent work extended this formulation from 2D to full 3D scene generation, enabling richer spatial reasoning and object interactions.
We categorize rule-based approaches into four main groups, based on how their rules are specified and applied: interactive interfaces, handcrafted rules, interior design guidelines, and robotics applications.
See \cref{fig:methods_rules_overall} for representatives and \cref{tab:rule-based-methods} for a categorized summary.

\mypara{Interactive interfaces.}
Early work on 3D scene generation focused on developing interactive interfaces that assist users in manually placing objects within a 3D environment.
Object Associations~\cite{bukowski1995object} assigns rules to objects (e.g., ``obey pseudo-gravity'', ``fit against walls'') and uses them to automatically adjust placements as users manipulate them in the scene.
\citet{shinya1995laying} extends this idea with collision detection and simple physics simulation, while \citet{smith20013d} represent constraints in a directed acyclic graph to preserve spatial relationships between objects during manipulation.
These systems constrain the degrees of freedom in object placement, making it easier for users to construct plausible scenes, but they still rely heavily on manual input.
As such, they function as design aids rather than fully automated scene generators, laying the groundwork for later methods that seek to automate the placement process.

\mypara{Handcrafted rules.}
The first attempts to automate scene generation define constraints for object placement manually, encoding spatial relationships that guide how objects can be arranged.
Put~\cite{clay1996put}, FurnIt~\cite{kjolaas2000automatic}, and WordsEye~\cite{coyne2001wordseye} are early examples.
Put provides a text-based interactive interface with a predefined set of spatial operators for placing objects in a 3D scene.
For instance, it can move an object to a specified location given input such as ``put \textit{cup} on \textit{table}''.
FurnIt populates scenes using handcrafted arrangement templates and resolves conflicts recursively.
WordsEye generates 3D scenes from simple natural language descriptions by semantically analyzing the input text.
Objects in its database are annotated with spatial tags that denote semantically meaningful regions. %
The analyzed text is then used to retrieve objects and arrange them in the scene using the annotations.
Subsequent work follows a similar vein, varying in the constraints used (e.g., class- and tag-based spatial relations~\cite{xu2002constraint,tutenel2009rule}, surface-support matching~\cite{seversky2006real}, constraint logic programs~\cite{calderon2003new}, and domain-specific patterns~\cite{zhang2023automatic}) and the optimization strategy (e.g., genetic algorithms~\cite{sanchez2003constraint}, MCMC over factor-graph objectives~\cite{yeh2012synthesizing}, and position-based dynamics~\cite{weiss2018fast}).
Zhang et al.~\cite{zhang2021joint} rely on manually defined rules of human movement and task logic to drive agent-based simulations, optimizing workspace layouts based on explicit efficiency constraints.
These methods depend on users to devise the rules, yet specifying what makes a scene desirable is not a straightforward task.
Without expertise, it is difficult to articulate higher-level principles of scene quality needed to generate coherent and functional scenes.

\mypara{Interior design guidelines.}
An alternative to handcrafted rules is to derive constraints from established interior design guidelines.
\citet{merrell2011interactive} first followed this approach, incorporating functional criteria (e.g., circulation space in a room, seating proximity for conversation) and visual criteria (e.g., visual balance, furniture alignment, presence of a focal point) into an optimization framework.
Optimization used a parallelized Metropolis-Hastings algorithm to search for layouts that satisfy the criteria.
\citet{kan2017automated,kan2018automatic} similarly adapt interior design guidelines as constraints, using a genetic algorithm and greedy cost minimization.
By grounding constraints on professional design principles, these methods cover a broader range of considerations and better align with human preferences.

\mypara{Robotics applications.}
Rule-based methods have recently seen a resurgence in the robotics community, where there is a need to generate diverse and plausible 3D scenes at scale for training and evaluating embodied AI agents.
LUMINOUS~\cite{zhao2021luminous} takes as input a user-defined room specification with required objects and relationships, and augments it with heuristic rules (e.g., ``a bed is usually placed against a wall'').
It first samples an architectural layout from predefined templates, and then sequentially places objects in the order of large furniture, small items, and decorations.
ProcTHOR~\cite{deitke2022procthor} adopts a procedural generation approach, using handcrafted rules and object annotations to iteratively create rooms and populate them with objects, demonstrating the ability to generate 10{,}000 diverse indoor scenes that yield state-of-the-art performance on various embodied AI tasks.
\citet{wang2023rearrange} propose a rearrangement framework that balances human preference rules with robot preference rules, optimizing layouts for human--robot co-activity using adaptive simulated annealing.
Most recently, Infinigen Indoors~\cite{raistrick2024infinigen} provides a unified procedural generation system that produces both scene layouts and the objects within them, with a constraint specification API that allows users to define desirable constraints as Python expressions.

\mypara{Limitations and challenges.}  
Rule-based methods provide fine-grained control over generated scenes and allow explicit specification of user preferences, but they face several limitations.
First, rules are difficult to specify, since object placements are often context-dependent and hard to formalize.
Second, the reliance on handcrafted or predefined rules makes it difficult to capture the diversity of real-world environments.
Third, although some approaches incorporate higher-level design guidelines, most rules remain focused on low-level spatial relationships, leaving global scene coherence largely unaddressed.
Finally, optimization with large numbers of objects and complex constraints can be computationally intensive, limiting scalability.

\begin{figure*}[t]
  \centering
  \includegraphics[width=\linewidth]{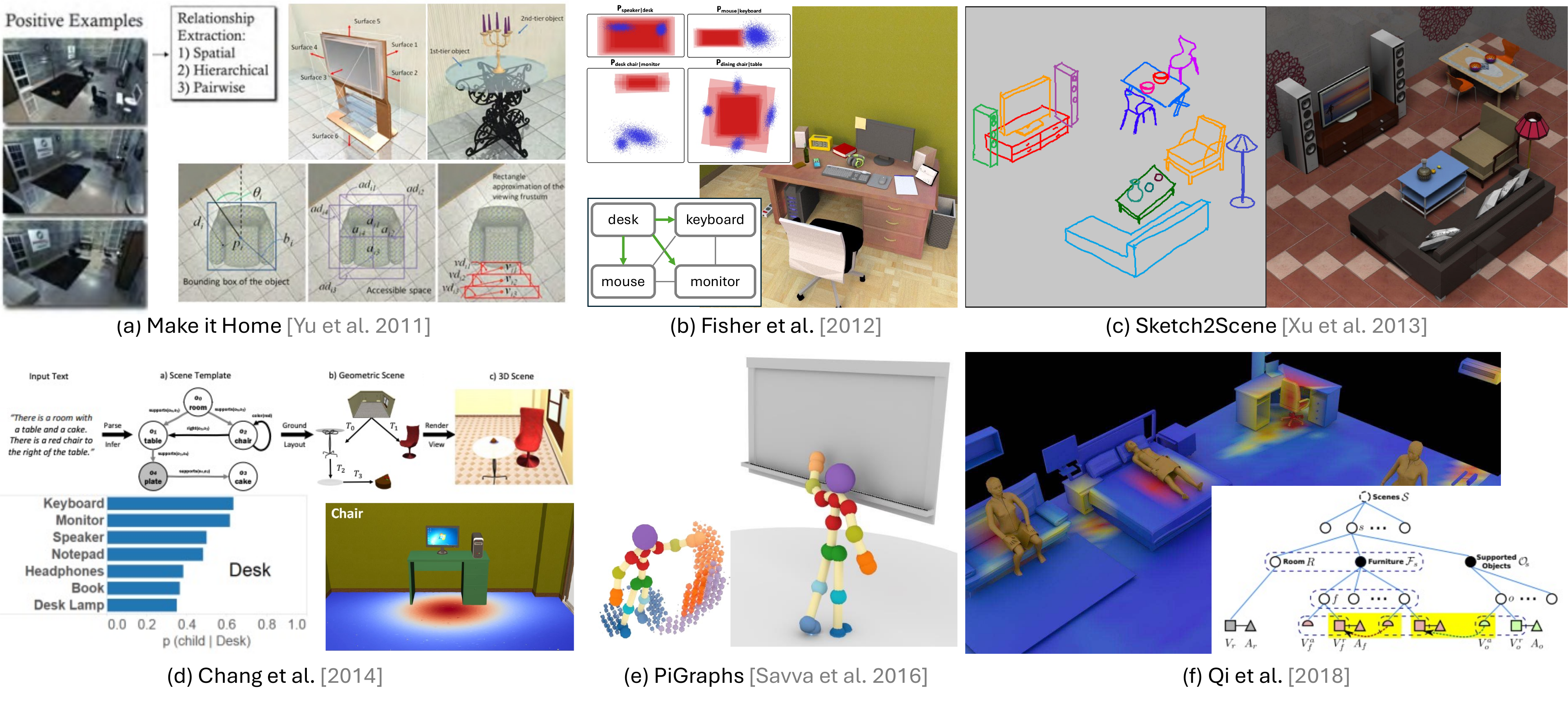}
  \vspace{-6pt}
  \caption{
    \color{black}
    Representative statistical methods for 3D scene generation (\cref{sec:statistical-learning-methods}).
    With a small number of example scenes, statistical-based scene generation was able to learn co-occurrence and support patterns of objects, and probability distributions for object placements.  
    These methods typically work by starting with an initial placement of objects and then iteratively sampling local updates to arrive at the final optimized scene.
    We show representative methods that can generate scenes similar to a given set of inputs (a,b), or by conditioning on sketch (c) or text (d).
    As indoor scenes are designed for human use, some works took a human-centric approach (e,f).
  }
  \label{fig:methods_stats_overall}
\end{figure*}

\subsection{Supervised Methods}
\label{sec:method-supervised}

\begin{table*}[th]
\centering
\resizebox{0.85\linewidth}{!}%
{
\begin{tabular}{lIRKLMMPOQ}

\toprule
& \multicolumn{1}{c}{\cellcolor{inputcolumn}Input} & Representation & Knowledge & \multicolumn{3}{c}{\cellcolor{layoutcolumn}Layout} & Placement & \multicolumn{2}{c}{\cellcolor{objectshapecolumn}Object} \\
&&&&& Prior Representation & Inference &&& \\
\midrule

\citet{fu2017adaptive} & \inputobjectinfo{}\inputfloorshape{}\inputwindowsdoors{} & \representationscenegraph{}\representationimage{} & \knowledgethreedscenes{}\knowledgehuman{} & \generationstatistics{}\generationconstraints{} &  & \genextraheuristicsearch{} &  & \objectretrieval{} & \retriextracategory{}, \retriextradimensions{} \\
Make it Home~\cite{yu2011make} & \inputcompletescene{} & \representationsequence{} & \knowledgethreedscenes{}\knowledgehuman{} & \generationconstraints{} &  & \genextrasimulatedannealing{} &  &  &  \\
\citet{qi2018human} & \inputroomtype{} & \representationscenegraph{} & \knowledgethreedscenes{}\knowledgehuman{} & \generationstatistics{}\generationconstraints{} & \genextragibbs{} & \genextrasimulatedannealing{} &  & \objectretrieval{} &  \\
Clutterpalette~\cite{yu2015clutterpalette} & \inputpartialscene{}\inputroomtype{}\inputuserinteraction{} & \representationthreedscene{} & \knowledgeimages{} & \generationstatistics{} & \genextrabayesian{} &  &  & \objectretrieval{} & \retriextracategory{}, \retriextrarandomsample{} \\
\citet{fisher2015activity} & \inputscan{} & \representationthreedscene{} & \knowledgethreedscenes{}\knowledgehuman{} & \generationstatistics{}\generationconstraints{} & \genextrabayesian{} & \genextragreedy{} &  & \objectretrieval{} & \retriextracategory{}, \retriextrarandomsample{} \\
\citet{ma2018language} & \inputpartialscene{}\inputtextfree{} & \representationscenegraph{} & \knowledgethreedscenes{}\knowledgehuman{} & \generationstatistics{}\generationconstraints{} & \genextragaussmixture{} & \genextrahillclimbing{} &  & \objectretrieval{} &  \\
Sketch2Scene~\cite{xu2013sketch2scene} & \inputsketch{} & \representationscenegraph{} & \knowledgethreedscenes{}\knowledgehuman{} & \generationstatistics{}\generationconstraints{} & \genextragaussmixture{} & \genextrabeamsearch{}, \genextragradientoptimization{} & \placementsupport{}\placementcollision{}\placementimagecorrespondence{} & \objectretrieval{} & \retriextrasketch{} \\
\citet{jiang2012learning} & \inputpartialscene{}\inputfloorshape{} & \representationsequence{} & \knowledgethreedscenes{} & \generationstatistics{} & \genextradpmm{}, \genextragaussian{}, \genextravonmises{} &  & \placementcollision{} & \objectretrieval{} &  \\
\citet{henderson2017automatic} & \inputpartialscene{}\inputfloorshape{}\inputroomtype{}\inputwindowsdoors{} & \representationthreedscene{} & \knowledgethreedscenes{}\knowledgehuman{} & \generationstatistics{}\generationconstraints{} & \genextradpmm{}, \genextramarkovchain{} & \genextrasampling{}, \genextrarejectionsampling{} &  & \objectretrieval{} & \retriextracategory{} \\
\citet{kermani2016learning} & \inputpartialscene{}\inputobjectinfo{}\inputfloorshape{}\inputroomtype{} & \representationscenegraph{} & \knowledgeimages{}\knowledgehuman{} & \generationstatistics{}\generationconstraints{} & \genextrakmean{} & \genextranmcmc{} &  & \objectretrieval{} &  \\
\citet{chang2014interactive} & \inputtextfree{} & \representationscenegraph{} & \knowledgethreedscenes{} & \generationstatistics{} &  & \genextrasampling{}, \genextrahillclimbing{} &  & \objectretrieval{} & \retriextracategory{} \\
\citet{chang2014learning} & \inputtextfree{} & \representationscenegraph{} & \knowledgethreedscenes{} & \generationstatistics{} &  & \genextrasampling{}, \genextrahillclimbing{} &  & \objectretrieval{} & \retriextracategory{} \\
SceneGen~\cite{keshavarzi2020scenegen} & \inputpartialscene{}\inputobjectinfo{} & \representationscenegraph{} & \knowledgethreedscenes{} & \generationstatistics{} & \genextrakerneldensity{} & \genextrasampling{} &  &  &  \\
PiGraphs~\cite{savva2016pigraphs} & \inputtextfixed{} & \representationscenegraph{} & \knowledgethreedscenes{}\knowledgehuman{} & \generationstatistics{}\generationconstraints{} & \genextragaussian{}, \genextravonmises{}, \genextrahistogram{} & \genextrasampling{} & \placementsupport{} & \objectretrieval{} & \retriextracategory{} \\
\citet{fisher2012example} & \inputcompletescene{} & \representationscenegraph{} & \knowledgethreedscenes{}\knowledgehuman{} & \generationstatistics{}\generationconstraints{} & \genextrabayesian{}, \genextragaussmixture{}, \genextrakerneldensity{} & \genextrasampling{}, \genextrahillclimbing{} & \placementsupport{} & \objectretrieval{} & \retriextracategory{}, \retriextrarandomsample{} \\

\bottomrule
\end{tabular}
}

\resizebox{\linewidth}{!}%
{
\setlength{\tabcolsep}{3pt}
\begin{tabular}{llllll}
    {\color{inputcolumndark}\inputcompletescene\ Complete Scene} & {\color{inputcolumndark}\inputtextfixed\ Templated Text} & {\color{knowledgecolumndark}\knowledgehuman\ Human} & {\color{layoutcolumndark}\genextragaussmixture\ Gaussian Mixture Model} & {\color{layoutcolumndark}\genextrakerneldensity\ Kernel Density Estimation} & {\color{placementcolumndark}\placementimagecorrespondence\ Image Correspondence} \\
    {\color{inputcolumndark}\inputfloorshape\ Floor Shape} & {\color{inputcolumndark}\inputuserinteraction\ User Interaction} & {\color{knowledgecolumndark}\knowledgeimages\ Image} & {\color{layoutcolumndark}\genextragibbs\ Gibbs Distribution} & {\color{layoutcolumndark}\genextramarkovchain\ Markov Chain} & {\color{placementcolumndark}\placementsupport\ Support Region Extraction} \\
    {\color{inputcolumndark}\inputtextfree\ Free-form Text} & {\color{inputcolumndark}\inputwindowsdoors\ Window/Door Location} & {\color{layoutcolumndark}\generationconstraints\ Constraint} & {\color{layoutcolumndark}\genextragradientoptimization\ Gradient Optimization} & {\color{layoutcolumndark}\genextranmcmc\ Markov Chain Monte Carlo} & {\color{objectshapecolumndark}\objectretrieval\ Retrieval} \\
    {\color{inputcolumndark}\inputobjectinfo\ Object Information} & {\color{representationcolumndark}\representationthreedscene\ 3D Scene} & {\color{layoutcolumndark}\generationstatistics\ Statistics} & {\color{layoutcolumndark}\genextragreedy\ Greedy Algorithm} & {\color{layoutcolumndark}\genextrarejectionsampling\ Rejection Sampling} & {\color{objectshapecolumndark}\retriextracategory\ Category} \\
    {\color{inputcolumndark}\inputpartialscene\ Partial Scene} & {\color{representationcolumndark}\representationimage\ Image} & {\color{layoutcolumndark}\genextrabayesian\ Bayesian Network} & {\color{layoutcolumndark}\genextraheuristicsearch\ Heuristic Search} & {\color{layoutcolumndark}\genextrasampling\ Sampling} & {\color{objectshapecolumndark}\retriextradimensions\ Dimensions} \\
    {\color{inputcolumndark}\inputroomtype\ Room Type} & {\color{representationcolumndark}\representationscenegraph\ Scene Graph} & {\color{layoutcolumndark}\genextrabeamsearch\ Beam Search} & {\color{layoutcolumndark}\genextrahillclimbing\ Hill Climbing} & {\color{layoutcolumndark}\genextrasimulatedannealing\ Simulated Annealing} & {\color{objectshapecolumndark}\retriextrarandomsample\ Random Sample} \\
    {\color{inputcolumndark}\inputscan\ Scan} & {\color{representationcolumndark}\representationsequence\ Sequence} & {\color{layoutcolumndark}\genextradpmm\ Dirichlet Process Mixture Model} & {\color{layoutcolumndark}\genextrahistogram\ Histogram} & {\color{layoutcolumndark}\genextravonmises\ Von Mises Distribution} & {\color{objectshapecolumndark}\retriextrasketch\ Sketch} \\
    {\color{inputcolumndark}\inputsketch\ Sketch} & {\color{knowledgecolumndark}\knowledgethreedscenes\ 3D Scene} & {\color{layoutcolumndark}\genextragaussian\ Gaussian Distribution} & {\color{layoutcolumndark}\genextrakmean\ K-Means Clustering} & {\color{placementcolumndark}\placementcollision\ Collision Solving} &  \\
\end{tabular}

}

\caption{
\color{black}
Table comparing statistical learning methods for compositional 3D scene generation (\cref{sec:statistical-learning-methods}).
These methods learn statistical priors from 3D scenes or 2D images, and generate new scenes by sampling from these priors.
Human-authored constraints are often incorporated to enforce explicit conditions such as preventing object collisions.
Empty cells indicate components that are not applicable or insufficiently described in the original paper.
}
\label{tab:stats-based-methods}
\vspace{-20pt}
\end{table*}

Supervised methods alleviate the need for manually designing rules or constraints by directly learning how to generate scenes from data.
Given a collection of example scenes, ranging from small curated sets to large-scale datasets, these methods aim to synthesize new scenes that are similar to the examples while adhering to input conditions, such as room type or object relationships.
The development of supervised approaches for indoor scene synthesis progressed in two main stages.
Early work used statistical learning to capture patterns of object co-occurrence and spatial relationships from the examples, which can then be sampled to generate new scenes.
With the advent of large-scale datasets such as SUNCG~\cite{song2017semantic} and 3D-FRONT~\cite{fu20213dfront}, deep learning methods became feasible, training neural networks to learn complex distributions of objects and their placements.
Recent methods span a wide range of paradigms, including variational autoencoders (VAEs), generative adversarial networks (GANs), autoregressive models, and diffusion models, each offering distinct ways of learning distributions and synthesizing scenes.
The following subsections review these two categories of supervised methods.

\subsubsection{Statistical Learning Methods}
\label{sec:statistical-learning-methods}

Statistical learning methods model indoor scenes by learning priors from existing layouts and reusing them for synthesis.
These priors describe how objects tend to co-occur, how they are spatially arranged relative to one another and to the room, and how they interact with human activities.
Compared to later deep generative models, these approaches typically adopt tractable prior representations (e.g., graphical models, mixture densities, energies; \cref{sec:techniques-priors}) and rely on iterative sampling or optimization for inference (e.g., Gibbs sampling or simulated annealing; \cref{sec:techniques-inference}).
Representative examples are summarized in \cref{fig:methods_stats_overall} and \cref{tab:stats-based-methods}.

\mypara{Object occurrence priors.}
Objects in indoor scenes follow predictable co-occurrence patterns rather than appearing independently.
Room type and the presence of existing objects provide strong cues for which additional categories should be added to a scene.
The simplest approach is to model category frequencies conditioned on room type or neighboring objects and sample new objects accordingly~\cite{chang2014learning,chang2015text}.
To capture richer structure such as support hierarchies (e.g., a table supporting a lamp) and mutual exclusivity (e.g., a laptop or a desktop but rarely both), prior work uses directed graphical models like Bayesian networks~\cite{fisher2012example,fisher2015activity,yu2015clutterpalette} and And-Or graphs~\cite{dema2014relevancy,qi2018human,jiang2018configurable}.
Undirected scene-graph models further represent multi-way dependencies (e.g., bed-nightstand-lamp groupings) and can retrieve similar scenes for data-driven augmentation~\cite{kermani2016learning,ma2018language}.
Some methods refine co-occurrence patterns by filtering statistically insignificant relationships using complete spatial randomness tests~\cite{zhang2020fast,zhang2021fast}.
Beyond pairwise relations, motifs can be discovered as recurring multi-object arrangements, such as a dining table surrounded by chairs, which then serve as reusable compositional units during synthesis~\cite{henderson2017automatic}.

\mypara{Spatial priors.}
Once the objects to include are determined, the next step is to decide where they should be placed.
Object arrangement is influenced both by neighboring objects and by room geometry.
Make it Home~\cite{yu2011make} is a classic example that learns distributions of object distances and orientations relative to walls.
Other methods model relationships between object categories directly.
SceneNet~\cite{handa2016scenenet} captures simple pairwise distances, while \citet{chang2014learning,chang2015text} define relative spatial relations (e.g., behind, left of) and learn statistics over parameters such as distance and angle.
Because many placements are multimodal (e.g., a chair may appear on either side of a table), other work adopts more flexible density estimators.
Some approaches use non-parametric models such as k-means clustering~\cite{kermani2016learning} or kernel density estimation~\cite{keshavarzi2020scenegen}, whereas others parameterize spatial relations with Gaussian mixture models to capture multiple modes~\cite{fisher2012example,xu2013sketch2scene,ma2018language}.
Data-driven priors alone are often insufficient to ensure physically plausible placements, so many methods incorporate additional hand-crafted constraints or energy terms, such as collision or accessibility requirements, to guide inference toward valid layouts.

\mypara{Human-centric and functional priors.}
Beyond object occurrence and relations, several methods model scenes through the lens of human activities and interactions.
Jiang et al.~\cite{jiang2012learning} jointly model human poses and object arrangements using a Dirichlet process mixture model, placing objects in relation to human poses to support interactions (e.g., given a sitting pose, place and orient a chair accordingly).
Visibility and interaction distance can also guide object placement, capturing usage patterns as activity maps~\cite{fisher2015activity} or interaction snapshots~\cite{savva2016pigraphs}, which can then be sampled to produce functionally plausible layouts.
Higher-level activity context (e.g., dressing up) and human trajectories provide additional signals that bias object occurrence and placement toward configurations that support human activities.
These signals are often represented as relation graphs~\cite{fu2017adaptive} or And-Or graphs~\cite{qi2018human,jiang2018configurable}, enabling activity-driven generation of scenes aligned with specific human tasks.
Together, these models capture how people use and move through spaces, helping ensure that synthesized scenes remain consistent with realistic human behavior.

\mypara{Interactive systems.}
Statistical priors have also been integrated into interactive tools that assist users during scene design or editing.
ClutterPalette~\cite{yu2015clutterpalette}, SceneSeer~\cite{chang2017sceneseer}, SceneSuggest~\cite{savva2017scenesuggest}, and MageAdd~\cite{zhang2021mageadd} use learned co-occurrence and spatial priors to propose plausible objects in response to language or context-based queries, enabling incremental scene construction.
Similarity-based techniques, such as graph-kernel retrieval~\cite{fisher2011characterizing} or density-based relation modeling~\cite{keshavarzi2020scenegen}, provide data-driven suggestions during editing and reduce manual effort in placement decisions.
Learned object groupings can further support coordinated manipulation of multiple objects, as in SceneDirector~\cite{zhang2023scenedirector}, which infers clusters of objects that tend to move together during editing.
User interaction can also refine the priors themselves: for example, \citet{zhang2019active} incorporates user-specified placement preferences into the model to guide subsequent generation.
Together, these systems demonstrate how statistical priors can support practical, data-driven interaction for scene creation and refinement.

\mypara{Limitations and challenges.}
Statistical learning methods were the first to leverage data for indoor scene synthesis, significantly reducing the manual effort required to design rules and constraints.
However, to model the complex distributions of real-world scenes, these methods often rely on strong assumptions and simplifications, such as limiting relationships to pairwise statistics or predefined spatial relations.
The placement distributions are also typically simple (e.g., Gaussian or von Mises models, kernel density estimates), which may not capture the full complexity of real-world layouts.
Learning reliable priors from limited data remains difficult.
As a result, many systems augment learned priors with hand-crafted constraints to enforce physical plausibility, requiring careful tuning to balance competing objectives.
These design choices directly affect inference: exact sampling is often intractable, so generation relies on approximate procedures such as simulated annealing or greedy local search, which can become computationally expensive as scene complexity increases.

\begin{figure*}
  \centering
  \includegraphics[width=\linewidth]{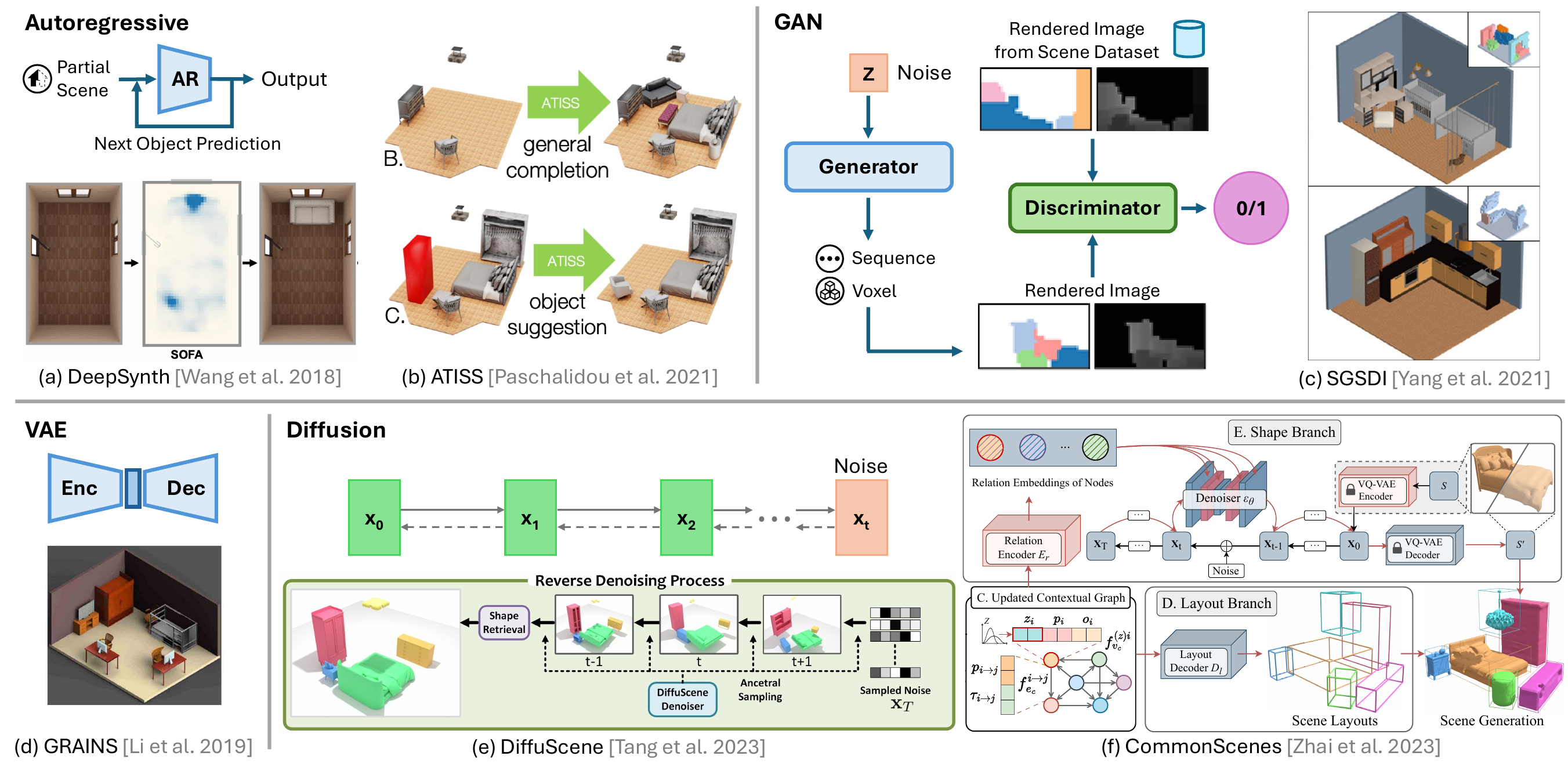}
  \vspace{-4pt}
  \caption{
    \color{black}
    Representative deep learning-based methods for 3D scene generation (\cref{sec:deep-learning-methods}).
    \citet{wang2018deep} (a) was the first to use deep learning for scene generation, adopting an autoregressive approach that predicted objects and their placement on top-down images.
    ATISS (b) used transformers and modeled scene generation as an autoregressive token-based sequence generation task, and SGSDI (c) used GANs to predict semantic voxels.
    More recently, graph-based representations are popular, with both VAE (d) and diffusion-based (f) variants, and diffusion models operating on unordered sets of objects have also been explored (e).
    Recent methods also learn to encode object shapes using a VAE, which can then use embeddings to retrieve (e) or generate the corresponding object shape (f).
    Figures reproduced from original papers.
  }
  \label{fig:methods_deep_overall}
\end{figure*}

\subsubsection{Deep Learning Methods}
\label{sec:deep-learning-methods}

\begin{table*}
\centering
\resizebox{0.85\linewidth}{!}%
{
\begin{tabular}{lIRKLMMPOQ}

\toprule
& \multicolumn{1}{c}{\cellcolor{inputcolumn}Input} & Representation & Knowledge & \multicolumn{3}{c}{\cellcolor{layoutcolumn}Layout} & Placement & \multicolumn{2}{c}{\cellcolor{objectshapecolumn}Object} \\
&&&&& Generative Model & Optimization &&& \\
\midrule

\citet{ritchie2019fast} & \inputseparatemodel{}\inputpartialscene{} & \representationimage{} & \knowledgethreedscenes{} & \generationlearned{} & \genextraautoregressive{} &  &  & \objectretrieval{} & \retriextracategory{}, \retriextradimensions{} \\
Pose2Room~\cite{nie2022pose2room} & \inputhumanmotion{} & \representationsequence{} & \knowledgethreedscenes{} & \generationlearned{} & \genextraautoregressive{} &  &  &  &  \\
ATISS~\cite{paschalidou2021atiss} & \inputseparatemodel{}\inputfloorshape{} & \representationsequence{} & \knowledgethreedscenes{} & \generationlearned{} & \genextraautoregressive{} &  &  & \objectretrieval{} & \retriextracategory{}, \retriextradimensions{} \\
MIME~\cite{yi2023mime} & \inputseparatemodel{}\inputfloorshape{}\inputhumanmotion{} & \representationsequence{} & \knowledgethreedscenes{} & \generationlearned{} & \genextraautoregressive{} &  &  & \objectretrieval{} & \retriextracategory{}, \retriextradimensions{} \\
LayoutEnhancer~\cite{leimer2022layoutenhancer} & \inputseparatemodel{}\inputfloorshape{}\inputwindowsdoors{} & \representationsequence{} & \knowledgethreedscenes{} & \generationlearned{} & \genextraautoregressive{} &  &  & \objectretrieval{} & \retriextracategory{}, \retriextradimensions{} \\
SceneFormer~\cite{wang2021sceneformer} & \inputseparatemodel{}\inputfloorshape{}\inputtextfree{}\inputwindowsdoors{} & \representationsequence{} & \knowledgethreedscenes{} & \generationlearned{} & \genextraautoregressive{} &  &  & \objectretrieval{} & \retriextracategory{}, \retriextradimensions{} \\
\citet{wang2018deep} & \inputseparatemodel{}\inputpartialscene{} & \representationimage{} & \knowledgethreedscenes{} & \generationlearned{} & \genextraautoregressive{} &  &  & \objectretrieval{} & \retriextracategory{} \\
GRAINS~\cite{li2019grains} & \inputseparatemodel{} & \representationscenegraph{} & \knowledgethreedscenes{} & \generationlearned{} & \genextraautoregressive{}, \genextravae{} &  &  & \objectretrieval{} & \retriextracategory{}, \retriextradimensions{} \\
PlanIT~\cite{wang2019planit} & \inputseparatemodel{}\inputpartialscene{}\inputscenegraph{} & \representationscenegraph{} & \knowledgethreedscenes{} & \generationlearned{} & \genextraautoregressive{}, \genextravae{} & \genextrabacktracking{} &  & \objectretrieval{} & \retriextracategory{}, \retriextradimensions{} \\
3D-SLN~\cite{luo2020end} & \inputscenegraph{} & \representationscenegraph{} & \knowledgethreedscenes{} & \generationlearned{} & \genextravae{} &  &  & \objectretrieval{} & \retriextracategory{}, \retriextradimensions{} \\
SceneHGN~\cite{gao2023scenehgn} & \inputseparatemodel{}\inputfloorshape{} & \representationscenegraph{} & \knowledgethreedscenes{} & \generationlearned{} & \genextravae{} &  &  & \objectgeneration{} &  \\
\citet{yang2021indoor} & \inputseparatemodel{} & \representationthreedscene{} & \knowledgethreedscenes{} & \generationlearned{} & \genextragan{} &  &  & \objectretrieval{} & \retriextracategory{}, \retriextradimensions{} \\
\citet{zhang2020deep} & \inputseparatemodel{} & \representationsequence{}\representationimage{} & \knowledgethreedscenes{} & \generationlearned{} & \genextragan{} &  &  & \objectretrieval{} & \retriextracategory{}, \retriextradimensions{}, \retriextrashapecode{} \\
LEGO-Net~\cite{wei2023lego} & \inputcompletescene{} & \representationsequence{} & \knowledgethreedscenes{} & \generationlearned{} & \genextradiffusion{} &  &  &  &  \\
DiffuScene~\cite{tang2024diffuscene} & \inputseparatemodel{}\inputtextfree{} & \representationsequence{} & \knowledgethreedscenes{} & \generationlearned{} & \genextradiffusion{} &  &  & \objectretrieval{} & \retriextracategory{}, \retriextradimensions{}, \retriextrashapecode{} \\
RelTriple~\cite{sun2025reltriple} & \inputseparatemodel{}\inputfloorshape{} & \representationsequence{} & \knowledgethreedscenes{} & \generationlearned{} & \genextradiffusion{} &  &  & \objectretrieval{} & \retriextracategory{}, \retriextradimensions{} \\
PhyScene~\cite{yang2024physcene} & \inputseparatemodel{}\inputfloorshape{} & \representationsequence{} & \knowledgethreedscenes{}\knowledgehuman{} & \generationlearned{} & \genextradiffusion{} &  &  & \objectretrieval{} & \retriextracategory{}, \retriextradimensions{}, \retriextrashapecode{} \\
\citet{fang2025text} & \inputseparatemodel{}\inputfloorshape{}\inputtextfree{}\inputpartialscene{} & \representationscenegraph{} & \knowledgethreedscenes{}\knowledgellm{} & \generationlearned{} & \genextradiffusion{} &  &  & \objectretrieval{} & \retriextracategory{}, \retriextradimensions{}, \retriextrashapecode{} \\
SemLayoutDiff~\cite{sun2025semlayoutdiff} & \inputfloorshape{}\inputwindowsdoors{}\inputroomtype{} & \representationimage{} & \knowledgethreedscenes{} & \generationlearned{} & \genextradiffusion{} &  &  & \objectretrieval{} & \retriextracategory{}, \retriextradimensions{} \\
CommonScenes~\cite{zhai2023commonscenes} & \inputscenegraph{} & \representationscenegraph{} & \knowledgethreedscenes{} & \generationlearned{} & \genextradiffusion{}, \genextravae{} &  &  & \objectgeneration{} &  \\
InstructScene~\cite{lin2024instructscene} & \inputseparatemodel{}\inputtextfree{} & \representationscenegraph{} & \knowledgethreedscenes{} & \generationlearned{} & \genextradiffusion{}, \genextravae{} &  &  & \objectretrieval{} & \retriextracategory{}, \retriextrashapecode{} \\
\citet{pfaff2025steerable} & \inputseparatemodel{} & \representationsequence{} & \knowledgethreedscenes{} & \generationlearned{} & \genextradiffusion{} & \genextrarl{}, \genextramcts{} & \placementcollision{}\placementphysics{} & \objectretrieval{} &  \\
Haisor~\cite{sun2024haisor} & \inputcompletescene{} & \representationscenegraph{} & \knowledgethreedscenes{}\knowledgehuman{} & \generationlearned{} &  & \genextrarl{}, \genextramcts{} &  &  &  \\

\bottomrule
\end{tabular}
}

\resizebox{\linewidth}{!}%
{
\setlength{\tabcolsep}{3pt}
\begin{tabular}{llllll}
    {\color{inputcolumndark}\inputcompletescene\ Complete Scene} & {\color{inputcolumndark}\inputscenegraph\ Scene Graph} & {\color{representationcolumndark}\representationsequence\ Sequence} & {\color{layoutcolumndark}\genextrabacktracking\ Backtracking} & {\color{placementcolumndark}\placementcollision\ Collision Solving} & {\color{objectshapecolumndark}\retriextrashapecode\ Shape Code} \\
    {\color{inputcolumndark}\inputfloorshape\ Floor Shape} & {\color{inputcolumndark}\inputseparatemodel\ Separate Model} & {\color{knowledgecolumndark}\knowledgethreedscenes\ 3D Scene} & {\color{layoutcolumndark}\genextradiffusion\ Diffusion} & {\color{placementcolumndark}\placementphysics\ Physics Simulation} &  \\
    {\color{inputcolumndark}\inputtextfree\ Free-form Text} & {\color{inputcolumndark}\inputwindowsdoors\ Window/Door Location} & {\color{knowledgecolumndark}\knowledgehuman\ Human} & {\color{layoutcolumndark}\genextragan\ Generative Adversarial Network} & {\color{objectshapecolumndark}\objectgeneration\ Generation} &  \\
    {\color{inputcolumndark}\inputhumanmotion\ Human Motion} & {\color{representationcolumndark}\representationthreedscene\ 3D Scene} & {\color{knowledgecolumndark}\knowledgellm\ LLM/VLM} & {\color{layoutcolumndark}\genextramcts\ Monte Carlo Tree Search} & {\color{objectshapecolumndark}\objectretrieval\ Retrieval} &  \\
    {\color{inputcolumndark}\inputpartialscene\ Partial Scene} & {\color{representationcolumndark}\representationimage\ Image} & {\color{layoutcolumndark}\generationlearned\ Learned} & {\color{layoutcolumndark}\genextrarl\ Reinforcement Learning} & {\color{objectshapecolumndark}\retriextracategory\ Category} &  \\
    {\color{inputcolumndark}\inputroomtype\ Room Type} & {\color{representationcolumndark}\representationscenegraph\ Scene Graph} & {\color{layoutcolumndark}\genextraautoregressive\ Autoregressive} & {\color{layoutcolumndark}\genextravae\ Variational Autoencoder} & {\color{objectshapecolumndark}\retriextradimensions\ Dimensions} &  \\
\end{tabular}

}

\caption{
\color{black}
Comparison of deep learning-based methods (\Cref{sec:deep-learning-methods}).
All methods use a collection of 3D scenes as their knowledge base.
Sequence and scene graph representations are most common due to their compatibility with deep learning architectures.
Empty cells indicate components that are not applicable or insufficiently described in the original paper.
}
\label{tab:deep-learning-methods}

\end{table*}

With the advent of deep learning, researchers investigated how generative models with neural networks can be used for 3D indoor scene generation.
One of the first works, \citet{wang2018deep} used an autoregressive approach that iteratively fed a top-down image-based representation of the scene to a CNN to predict what is the next object, and where it should be placed.  
Following this work, researchers investigated approaches with different types of generative models and representations (see \cref{fig:methods_deep_overall} and \cref{tab:deep-learning-methods}).
Here, we group the works by the generative model used to learn the distribution of objects and their placements. %

\mypara{Autoregressive methods} generate indoor scenes object by object, with each placement conditioned on the current state of the scene, making the assumption that the joint distribution of all objects can be factorized into a product of conditional distributions.
Early approaches used image-based representations (\cite{wang2018deep,ritchie2019fast}), predicting each object's attribute channels (location, category, size, etc.) sequentially for one object at a time in a top-down layout.
Later, PlanIT~\cite{wang2019planit} explored graph representations, adding new nodes and edges one by one based on the current graph state.
Recent work~\cite{wang2021sceneformer, paschalidou2021atiss, leimer2022layoutenhancer} has shifted to using transformers architectures.
Transformers predict the next token given previous ones.
A natural representation that fits this is an object sequence, with each object represented as a vector of attributes (e.g., category, size, position, orientation). %
ATISS~\cite{paschalidou2021atiss} introduced a training strategy that randomly permutes the order of objects during training, alleviating the issue of order-dependence in autoregressive models.
By flattening hierarchical structures into sequences, autoregressive methods can also handle generation of tree-structured scenes, a notable example being Forest2Seq~\cite{sun2024forest2seq}.
More recently, LaviGen~\cite{feng2026repurposing} repurposes pretrained 3D generative models for autoregressive layout generation, leveraging learned geometric priors to improve spatial consistency.

\mypara{VAE-based methods} encode scenes as scene graphs~\cite{luo2020end}, trees~\cite{purkait2020sg}, or hierarchical structures~\cite{li2019grains}, where objects and their relationships are represented explicitly.
The variational autoencoder framework learns a compact latent space from these structured scene representations and decodes samples from this space back into complete layouts.
This approach enables interpolation and random sampling of plausible scenes, while the structured encoding helps maintain spatial relationships and hierarchy.
CommonScenes~\cite{zhai2023commonscenes} extends this idea by incorporating shape features into the latent space and generating both the layout and geometry simultaneously using two decoders.
However, modeling dependencies between objects remains challenging, and fine-grained spatial details may be lost in the compressed latent representation.

\mypara{GAN-based methods} for indoor scene synthesis train a generator and a discriminator to produce realistic scenes.
Hybrid-GAN~\cite{zhang2020deep} uses hybrid representations, combining object sequences with rendered images to leverage both structural and visual information during training.
SGSDI~\cite{yang2021indoor} adopts voxel-based representations, generating scenes as volumetric grids to capture 3D geometry directly.
While GANs can produce visually realistic layouts, training remains challenging and often struggles with diversity and stability, especially for complex 3D scenes.

\mypara{Diffusion-based methods} use an iterative denoising process, gradually transforming random noise into structured scene layouts.
DiffuScene~\cite{tang2024diffuscene} first applied this approach by encoding scenes as object sets, each object represented by a vector of attributes, and modeling the scene as a tensor of fixed dimensions, which fits well with the diffusion process, establishing a foundation for subsequent diffusion-based methods ~\cite{hu2024mixed, yang2024physcene,sun2025reltriple}.
InstructScene~\cite{lin2024instructscene} adopted diffusion with a graph representation, enabling controllable generation from text instructions.
Other recent work leveraged diffusion models for generating top-down semantic images of scenes~\cite{su2025chord}.

\mypara{Limitations and challenges.}
Deep learning methods alleviate the need for manual rule design and statistical assumptions, learning complex distributions directly from data.
In theory, they can model arbitrarily complex relationships and distributions given sufficient data and model capacity.
However, they often require large-scale datasets to train effectively --- a significant challenge in this domain, as 3D indoor scene datasets are still relatively small compared to other domains such as 2D image datasets, and their quality and diversity can vary widely.
Some methods~\cite{nie2023learning} attempt to learn from 2D images, but this introduces other challenges such as accurate object detection and pose estimation to extract 3D information from 2D images.
A lot of works train a separate model for each room type, which further limits the amount of data available for training each model.
The cost of training can also be high.
Lastly, similar to statistical methods, the scenes they can generate are limited by what is seen in the training data.

\begin{table*}
\centering
\resizebox{0.85\linewidth}{!}%
{
\begin{tabular}{lIRKLPOQ}

\toprule
& \multicolumn{1}{c}{\cellcolor{inputcolumn}Input} & Representation & Knowledge & Layout & Placement & \multicolumn{2}{c}{\cellcolor{objectshapecolumn}Object} \\
\midrule

AnyHome~\cite{fu2024anyhome} & \inputtextfree{}\inputpartialscene{}\inputcompletescene{} & \representationscenegraph{} & \knowledgellm{}\knowledgehuman{} & \generationconstraints{} & \placementsds{} & \objectretrieval{} & \retriextrashapecode{}, \retriextradescription{} \\
Holodeck~\cite{yang2024holodeck} & \inputtextfree{} & \representationscenegraph{} & \knowledgellm{}\knowledgehuman{} & \generationconstraints{} & \placementraycast{} & \objectretrieval{} & \retriextracategory{}, \retriextrashapecode{}, \retriextradimensions{} \\
\citet{aguina2024open} & \inputtextfree{}\inputfloorshape{} & \representationstructuredlang{} & \knowledgellm{}\knowledgehuman{} & \generationconstraints{} &  & \objectretrieval{} & \retriextracategory{}, \retriextrashapecode{}, \retriextradimensions{} \\
SceneCraft~\cite{hu2024scenecraft} & \inputtextfree{} & \representationstructuredlang{}\representationscenegraph{} & \knowledgellm{}\knowledgehuman{} & \generationconstraints{} &  & \objectretrieval{} & \retriextrashapecode{}, \retriextradescription{} \\
FlairGPT~\cite{littlefair2025flairgpt} & \inputtextfree{}\inputfloorshape{}\inputwindowsdoors{} & \representationstructuredlang{} & \knowledgellm{}\knowledgehuman{} & \generationconstraints{} &  & \objectretrieval{} & \retriextracategory{}, \retriextradescription{} \\
SceneLCM~\cite{lin2025scenelcm} & \inputtextfree{} & \representationstructuredlang{} & \knowledgellm{} & \generationllm{} & \placementphysics{} & \objectgeneration{} &  \\
LayoutGPT~\cite{feng2023layoutgpt} & \inputtextfree{}\inputpartialscene{} & \representationstructuredlang{} & \knowledgellm{}\knowledgethreedscenes{} & \generationllm{} &  & \objectretrieval{} & \retriextracategory{}, \retriextradimensions{} \\
OptiScene~\cite{yang2025llm} & \inputtextfree{}\inputpartialscene{}\inputcompletescene{} & \representationstructuredlang{} & \knowledgellm{}\knowledgethreedscenes{} & \generationllm{} &  & \objectretrieval{} & \retriextracategory{}, \retriextradimensions{} \\
Chat2Layout~\cite{wang2024chat2layout} & \inputtextfree{}\inputpartialscene{}\inputcompletescene{} & \representationstructuredlang{} & \knowledgevlm{}\knowledgethreedscenes{} & \generationvlm{} & \placementcollision{}\placementprojection{} & \objectgeneration{} &  \\
RoboGen~\cite{wang2023robogen} & \inputtextfree{} & \representationstructuredlang{} & \knowledgellm{}\knowledgehuman{} & \generationllm{} & \placementcollision{} & \objectretrieval{}\objectgeneration{} & \retriextrashapecode{}, \retriextradescription{}, \retriextravlm{} \\
EchoLadder~\cite{hou2025echoladder} & \inputtextfree{}\inputimage{}\inputobjectinfo{}\inputuserinteraction{} & \representationstructuredlang{}\representationsequence{} & \knowledgevlm{}\knowledgehuman{} & \generationvlm{} &  & \objectretrieval{} & \retriextracategory{}, \retriextrashapecode{}, \retriextradescription{} \\
SceneMotifCoder~\cite{tam2024scenemotifcoder} & \inputtextfree{} & \representationstructuredlang{} & \knowledgellm{}\knowledgehuman{}\knowledgethreedscenes{} & \generationllm{} & \placementcollision{}\placementraycast{} & \objectretrieval{} & \retriextracategory{}, \retriextradimensions{} \\
ReSpace~\cite{bucher2025respace} & \inputtextfree{}\inputpartialscene{}\inputcompletescene{} & \representationstructuredlang{} & \knowledgellm{} & \generationllm{}\generationlearned{} &  & \objectretrieval{} & \retriextradimensions{}, \retriextradescription{}, \retriextraembeddings{} \\
FreeScene~\cite{bai2025freescene} & \inputtextfree{}\inputimage{}\inputsketch{} & \representationscenegraph{} & \knowledgevlm{} & \generationvlm{}\generationlearned{} &  & \objectretrieval{} & \retriextracategory{}, \retriextrashapecode{} \\
I-Design~\cite{ccelen2025design} & \inputtextfree{}\inputfloorshape{} & \representationscenegraph{} & \knowledgellm{} & \generationllm{}\generationconstraints{} &  & \objectretrieval{} & \retriextrashapecode{}, \retriextradimensions{}, \retriextradescription{} \\
FirePlace~\cite{huang2025fireplace} & \inputtextfree{}\inputpartialscene{}\inputobjectinfo{} & \representationstructuredlang{} & \knowledgevlm{}\knowledgehuman{} & \generationvlm{}\generationconstraints{} &  &  &  \\
LayoutVLM~\cite{sun2024layoutvlm} & \inputtextfree{}\inputpartialscene{}\inputfloorshape{} & \representationstructuredlang{} & \knowledgevlm{}\knowledgehuman{} & \generationvlm{}\generationconstraints{} &  & \objectretrieval{} & \retriextracategory{}, \retriextrashapecode{} \\
HSM~\cite{pun2025hsm} & \inputtextfree{}\inputfloorshape{}\inputwindowsdoors{} & \representationstructuredlang{}\representationscenegraph{} & \knowledgevlm{}\knowledgehuman{}\knowledgethreedscenes{} & \generationvlm{}\generationconstraints{} & \placementcollision{}\placementraycast{}\placementsupport{} & \objectretrieval{} & \retriextracategory{}, \retriextrashapecode{}, \retriextradimensions{}, \retriextradescription{} \\

\bottomrule
\end{tabular}
}

\resizebox{\linewidth}{!}%
{
\setlength{\tabcolsep}{3pt}
\begin{tabular}{llllll}
    {\color{inputcolumndark}\inputcompletescene\ Complete Scene} & {\color{inputcolumndark}\inputsketch\ Sketch} & {\color{knowledgecolumndark}\knowledgethreedscenes\ 3D Scene} & {\color{placementcolumndark}\placementcollision\ Collision Solving} & {\color{objectshapecolumndark}\objectgeneration\ Generation} & {\color{objectshapecolumndark}\retriextrashapecode\ Shape Code} \\
    {\color{inputcolumndark}\inputfloorshape\ Floor Shape} & {\color{inputcolumndark}\inputuserinteraction\ User Interaction} & {\color{knowledgecolumndark}\knowledgehuman\ Human} & {\color{placementcolumndark}\placementphysics\ Physics Simulation} & {\color{objectshapecolumndark}\objectretrieval\ Retrieval} & {\color{objectshapecolumndark}\retriextravlm\ Vision-Language Model} \\
    {\color{inputcolumndark}\inputtextfree\ Free-form Text} & {\color{inputcolumndark}\inputwindowsdoors\ Window/Door Location} & {\color{knowledgecolumndark}\knowledgellm\ LLM/VLM} & {\color{placementcolumndark}\placementprojection\ Projection} & {\color{objectshapecolumndark}\retriextracategory\ Category} &  \\
    {\color{inputcolumndark}\inputimage\ Image} & {\color{representationcolumndark}\representationscenegraph\ Scene Graph} & {\color{layoutcolumndark}\generationconstraints\ Constraint} & {\color{placementcolumndark}\placementraycast\ Ray Casting} & {\color{objectshapecolumndark}\retriextradescription\ Description} &  \\
    {\color{inputcolumndark}\inputobjectinfo\ Object Information} & {\color{representationcolumndark}\representationsequence\ Sequence} & {\color{layoutcolumndark}\generationlearned\ Learned} & {\color{placementcolumndark}\placementsds\ Score Distillation Sampling} & {\color{objectshapecolumndark}\retriextradimensions\ Dimensions} &  \\
    {\color{inputcolumndark}\inputpartialscene\ Partial Scene} & {\color{representationcolumndark}\representationstructuredlang\ Structured Language} & {\color{layoutcolumndark}\generationllm\ LLM/VLM} & {\color{placementcolumndark}\placementsupport\ Support Region Extraction} & {\color{objectshapecolumndark}\retriextraembeddings\ Embeddings} &  \\
\end{tabular}

}

\caption{
Table comparing LLM/VLM-based methods for compositional 3D scene generation (\cref{sec:method-llm-based}).
All methods rely on an LLM or VLM as a central component and knowledge base, accepting free-form text as input and typically representing scenes using structured language or scene graphs.
Empty cells indicate components that are not applicable or insufficiently described in the original paper.
}
\label{tab:LM-based-methods}
\vspace{-20pt}
\end{table*}

\begin{figure}
  \centering
  \includegraphics[width=\linewidth]{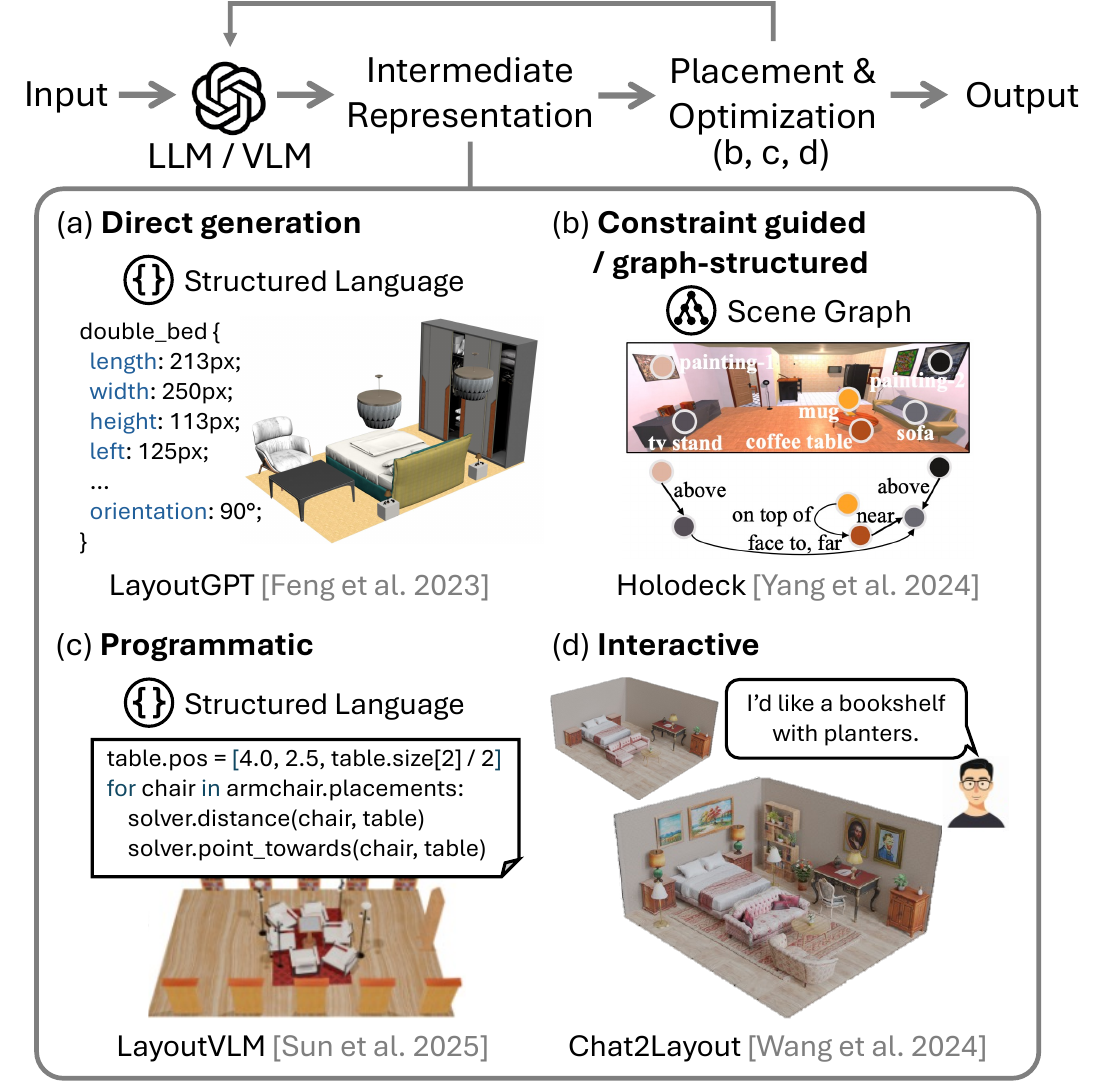}
  \caption{
    \color{black}
    Representative LLM/VLM-based methods for 3D scene generation (\cref{sec:method-llm-based}).
    We show examples that use direct generation (a), constraint-guided and graph-structured intermediates (b), programs (c), and interactive systems (d).
  }
  \label{fig:methods_llm_overall}
\end{figure}

\subsection{LLM/VLM-based Scene Generation}
\label{sec:method-llm-based}

Instead of learning from 3D scene data directly, a recent trend is to leverage large language models (LLMs) and vision-language models (VLMs) as knowledge sources for 3D scene generation, bringing in common sense and semantic understanding learned from large-scale multimodal data and alleviating the data bottleneck of supervised methods.
The central idea is to use language as a high-level interface, and to convert user intent into \emph{structured} scene representations such as object lists, relations, constraints, graphs, or executable programs.
We categorize these methods based on the role the LLMs/VLMs play: as generators that directly output layouts, as planners that produce intermediate structures for downstream solvers, or as modules for human-in-the-loop systems.
LLMs and VLMs are typically used as components in larger systems, with guardrails to post-process and iteratively check and correct their outputs.
When multiple LLM/VLM modules are used, often the system is called a multi-agent one.
See \cref{fig:methods_llm_overall} for representative methods and \cref{tab:LM-based-methods} for categorization.

\mypara{Direct generation.}
This line of work~\cite{feng2023layoutgpt,ocal2024sceneteller,ran2025direct,yang2024llplace, bucher2025respace,wang2023robogen} explored whether semantic knowledge and common sense reasoning from LLMs is sufficient to produce complete layouts without additional processing.
LayoutGPT~\cite{feng2023layoutgpt} initiated this direction by generating CSS-like coordinates to position objects for indoor scenes with in-context examples from 3D-FRONT~\cite{fu20213dfront}.
However, scenes often suffered from overlapping objects or furniture placed outside room boundaries. 
These methods motivated future approaches that split responsibilities across different modules, where LLM/VLM modules provide semantic structure and specialized solvers or optimizers enforce geometric validity.

\mypara{Constraint-guided systems} such as Holodeck~\cite{yang2024holodeck}, FlairGPT~\cite{littlefair2025flairgpt}, and Fireplace~\cite{huang2025fireplace} instead use an LLM to generate spatial rules or relationships.
Holodeck leverages LLM common-sense knowledge to decompose input descriptions into object lists and infer missing elements based on typical room functionality.
It then produces spatial constraints between objects that are optimized with a DFS solver into layouts.
FirePlace combines multimodal reasoning with fine-grained 3D geometric constraints to propose precise object placements given a scene.
These methods highlight LLMs' strength in common sense reasoning, but also the need for specialized modules to ensure geometric validity.

\mypara{Graph-structured systems} use LLMs to create a scene graph or hierarchical tree as a blueprint for layout generation.
Some methods solve for object placements directly from the generated graph~\cite{fu2024anyhome,ccelen2025design,pun2025hsm,liu2025agentic,deng2025global,nguyen2025furnimas,chen2025graph2scene}.
For instance, AnyHome~\cite{fu2024anyhome} converts natural language descriptions into structured scene graphs capturing object semantics and spatial relationships,
which are then converted into a concrete arrangement.
I-Design~\cite{ccelen2025design} uses a multi-agent system to generate a relative scene graph, which a backtracking algorithm uses to solve for the layout.
R$^3$L~\cite{gu2026r} breaks long relation chains into shorter sub-chains to mitigate error accumulation in multi-hop reasoning.
Similarly, MesaTask~\cite{hao2025mesatask} constructs tabletop scene graphs from manipulation task descriptions to guide the generation of realistic 3D scenes.
Also targeting tabletop scenes, PhyScene3D~\cite{chen2026physcene3d} uses a VLM to place objects sequentially from a scene graph and embeds a differentiable physics engine in training to produce collision-free layouts.
Alternatively, other systems treat the generated graph as a conditioning signal for a learned generator that predicts the final layout~\cite{bai2025freescene,sun2025hierarchically,wei2024planner3d}.
For example, FreeScene~\cite{bai2025freescene} conditions a graph diffusion model on the scene graph to produce the final layout, injecting high-level priors from the LLM while deferring precise geometric attributes to a model trained on 3D scene data.

\mypara{Programmatic systems}
use LLMs to synthesize executable scene programs (often in domain-specific languages) that specify object arrangements and spatial relations.
At a high level, they fall into \emph{declarative} programs, which express constraints/objectives for downstream solvers, and \emph{imperative} programs, which encode executable generation steps.
Declarative methods rely on optimization or constraint solving to realize a consistent layout~\cite{sun2024layoutvlm,aguina2024open,hu2024scenecraft,zhou2025roomcraft,gupta2026interioragent}.
For example, LayoutVLM~\cite{sun2024layoutvlm} and \citet{aguina2024open} initialize object placements and relations with an LLM/VLM, then refine placements to satisfy the generated constraints via differentiable optimization.
Imperative methods directly execute program steps to construct or edit scenes~\cite{xia2024scenegenagent,liu2025worldcraft,lin2025scenelcm,kim2025programmable,wang2024chat2layout,gumin2025procedural}.
For instance, 3D-Generalist~\cite{sun20253d} iteratively generates scene-editing code based on the current scene state.
Edit-As-Act~\cite{noh2026edit} instead frames scene editing as goal-regressive planning, predicting a sequence of edit actions by reasoning backward from the desired scene state specified by the instruction.

A recent line of work expands this paradigm into an \emph{agentic} setting, where multiple LLM/VLM agents orchestrate multi-stage scene generation pipelines by iteratively invoking specialized tools and refining intermediate results based on feedback~\cite{yang2025sceneweaver,xie2026filmscenedesigner,xia2026sage,scenesmith2026}.
For example, SceneWeaver~\cite{yang2025sceneweaver} employs a reflective planner to chain tool executions, while SceneSmith~\cite{scenesmith2026} coordinates specialized agents to iteratively design, critique, and refine simulation-ready indoor scenes.
However, repeated LLM calls incur higher latency and token costs, which SceneOrchestra~\cite{he2026sceneorchestra} attempts to mitigate by predicting the entire tool-use trajectory in a single pass.

Programs can also be learned to capture reusable structure:
SceneMotifCoder~\cite{tam2024scenemotifcoder} learns a library of reusable arrangement programs that represent common patterns; HSM~\cite{pun2025hsm} extends this idea to full scenes via hierarchical reasoning; and FactoredScenes~\cite{hsu2025from} incorporates a neural model for refining pose prediction.
Overall, programs provide a flexible and interpretable scaffold for scene generation.

\mypara{Human-in-the-loop systems} focus on iterative and collaborative scene creation.
Most enable user control via multi-turn refinement, allowing users to repeatedly issue instructions to modify the scene within the same session~\cite{fu2024anyhome,wang2024chat2layout,liu2025agentic,yang2024llplace,kim2025programmable,bucher2025respace,yang2025llm}.
For example, Chat2Layout~\cite{wang2024chat2layout} uses multiple LLM agents with visual context to allow users to create and refine indoor scenes.
A complementary direction emphasizes \emph{in situ} multimodal interaction during generation.
EchoLadder~\cite{hou2025echoladder} and VRCopilot~\cite{zhang2024vrcopilot} integrate LLM-based generation in virtual reality by interpreting spoken commands, pointing gestures, and sketch-based wireframes to support both automatic generation and direct manipulation.

\begin{figure*}
  \centering
  \includegraphics[width=\linewidth]{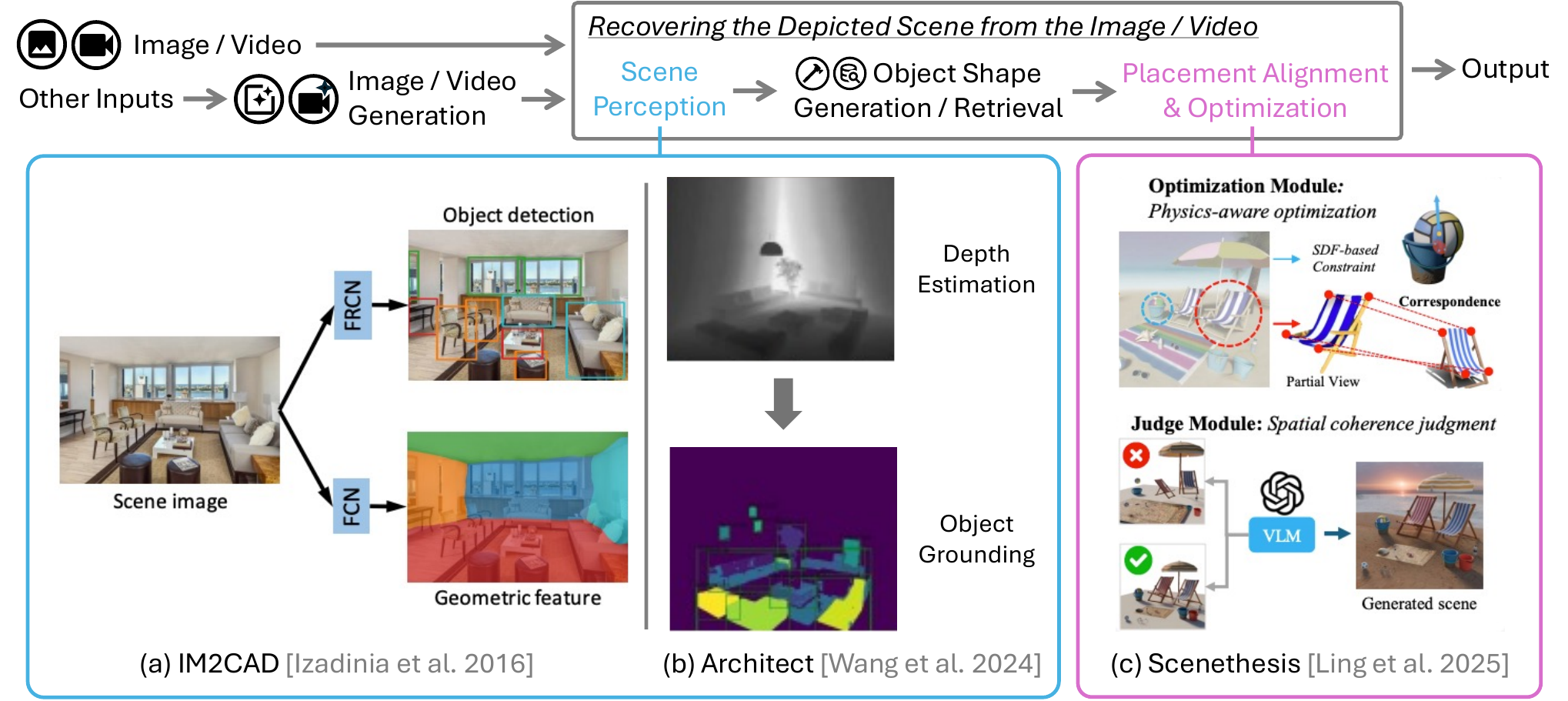}
  \vspace{-1.5em}
  \caption{
    \color{black}
    Representative vision-based methods for 3D scene generation (\cref{sec:method-image-based}).
    Visuals provide rich information about objects in the scene and how they are arranged.
    In general, these methods follow a common pipeline consisting of three key steps:
    (1) Scene perception, where an input visual is processed to detect and identify objects (e.g., (a) detects objects and extract geometric features from the input image, whereas (b) grounds objects via depth estimation and back-project to 3D);
    (2) Object shape generation or retrieval, where 3D shapes are generated or retrieved to match the identified objects; and
    (3) Placement alignment and optimization, where the 3D objects are placed and their poses optimized to match the input visual. (e.g., (c) performs physics-aware optimization to align object poses with the input image and uses a VLM to judge the generated scenes.)
    More recent methods also consider generating a video from a text or image condition, and construct a scene based on the video.
    Figures adapted from original papers.
  }
  \label{fig:methods_image_overall}
\end{figure*}

\begin{table*}
\centering
\resizebox{0.85\linewidth}{!}%
{
\begin{tabular}{lIRKLPOQ}

\toprule
& \multicolumn{1}{c}{\cellcolor{inputcolumn}Input} & Representation & Knowledge & Layout & Placement & \multicolumn{2}{c}{\cellcolor{objectshapecolumn}Object} \\
\midrule

VIPScene~\cite{huang2025video} & \inputimage{}\inputtextfree{} & \representationpointcloud{} & \knowledgevideogen{} & \generationreconstruction{} & \placementcollision{} & \objectretrieval{} & \retriextracategory{}, \retriextradimensions{}, \retriextrashapecode{} \\
Gen3DSR~\cite{dogaru2024generalizable} & \inputimage{} & \representationimage{} & \knowledgeimages{} & \generationreconstruction{} &  & \objectgeneration{} &  \\
DeepPriorAssembly~\cite{zhou2024zero} & \inputimage{} & \representationimage{} & \knowledgeimages{} & \generationreconstruction{} &  & \objectgeneration{} &  \\
ACDC~\cite{dai2024acdc} & \inputimage{} & \representationimage{}\representationsequence{} & \knowledgeimages{}\knowledgellm{} & \generationreconstruction{} & \placementphysics{} & \objectgeneration{}\objectretrieval{} & \retriextraembeddings{}, \retriextracategory{} \\
Diorama~\cite{wu2024diorama} & \inputimage{} & \representationimage{}\representationscenegraph{} & \knowledgeimages{}\knowledgevlm{} & \generationreconstruction{} & \placementcollision{}\placementraycast{}\placementsupport{} & \objectretrieval{} & \retriextraembeddings{}, \retriextracategory{}, \retriextradescription{} \\
Scenethesis~\cite{ling2025scenethesis} & \inputtextfree{} & \representationimage{}\representationscenegraph{} & \knowledgeimagegen{}\knowledgevlm{} & \generationreconstruction{} & \placementphysics{}\placementimagecorrespondence{} & \objectretrieval{} & \retriextracategory{}, \retriextradimensions{}, \retriextrashapecode{} \\
ArtiScene~\cite{gu2025artiscene} & \inputimage{}\inputtextfree{} & \representationimage{} & \knowledgeimagegen{}\knowledgevlm{} & \generationreconstruction{} & \placementcollision{}\placementraycast{} & \objectgeneration{} &  \\
\citet{chabal2025online} & \inputvideo{} & \representationvideo{} & \knowledgevideo{}\knowledgethreedobject{} & \generationreconstruction{} &  & \objectgeneration{}\objectretrieval{} & \retriextraembeddings{}, \retriextracategory{} \\
FastCAD~\cite{langer2024fastcad} & \inputvideo{}\inputscan{} & \representationpointcloud{} & \knowledgethreedscenes{} & \generationreconstruction{}\generationlearned{} &  & \objectretrieval{} & \retriextraembeddings{} \\
Mask2CAD~\cite{kuo2020mask2cad} & \inputimage{} & \representationimage{} & \knowledgeimages{} & \generationreconstruction{}\generationlearned{} &  & \objectretrieval{} & \retriextraembeddings{} \\
LiteReality~\cite{huang2025literealitygraphicsready3dscene} & \inputimage{}\inputscan{} & \representationimage{}\representationscenegraph{} & \knowledgeimages{}\knowledgevlm{}\knowledgehuman{} & \generationreconstruction{}\generationconstraints{} & \placementcollision{}\placementphysics{} & \objectgeneration{}\objectretrieval{} & \retriextraembeddings{}, \retriextracategory{}, \retriextradimensions{} \\
CAST~\cite{yao2025cast} & \inputimage{} & \representationimage{}\representationscenegraph{} & \knowledgeimages{}\knowledgevlm{}\knowledgehuman{} & \generationreconstruction{}\generationconstraints{}\generationlearned{} &  & \objectgeneration{} &  \\
Vid2CAD~\cite{maninis2022vid2cad} & \inputvideo{} & \representationsequence{} & \knowledgevideo{} & \generationreconstruction{}\generationconstraints{}\generationlearned{} &  & \objectretrieval{} & \retriextraembeddings{} \\
SceneGen~\cite{meng2025scenegen} & \inputpartialscene{}\inputscan{} & \representationscenegraph{} & \knowledgehuman{}\knowledgethreedscenes{} & \generationreconstruction{}\generationconstraints{}\generationlearned{} &  & \objectgeneration{} &  \\
Architect~\cite{wang2024architect} & \inputpartialscene{}\inputtextfree{}\inputfloorshape{} & \representationimage{} & \knowledgellm{}\knowledgehuman{}\knowledgeimagegen{} & \generationreconstruction{}\generationconstraints{}\generationimagegen{}\generationllm{} &  & \objectgeneration{}\objectretrieval{} & \retriextradimensions{}, \retriextradescription{}, \retriextrashapecode{} \\

\bottomrule
\end{tabular}
}

\resizebox{\linewidth}{!}%
{
\setlength{\tabcolsep}{3pt}
\begin{tabular}{llllll}
    {\color{inputcolumndark}\inputfloorshape\ Floor Shape} & {\color{representationcolumndark}\representationimage\ Image} & {\color{knowledgecolumndark}\knowledgethreedscenes\ 3D Scene} & {\color{knowledgecolumndark}\knowledgevideogen\ Video Generation Model} & {\color{placementcolumndark}\placementcollision\ Collision Solving} & {\color{objectshapecolumndark}\objectretrieval\ Retrieval} \\
    {\color{inputcolumndark}\inputtextfree\ Free-form Text} & {\color{representationcolumndark}\representationpointcloud\ Point Cloud} & {\color{knowledgecolumndark}\knowledgehuman\ Human} & {\color{layoutcolumndark}\generationconstraints\ Constraint} & {\color{placementcolumndark}\placementimagecorrespondence\ Image Correspondence} & {\color{objectshapecolumndark}\retriextracategory\ Category} \\
    {\color{inputcolumndark}\inputimage\ Image} & {\color{representationcolumndark}\representationscenegraph\ Scene Graph} & {\color{knowledgecolumndark}\knowledgeimages\ Image} & {\color{layoutcolumndark}\generationimagegen\ Image Generation Model} & {\color{placementcolumndark}\placementphysics\ Physics Simulation} & {\color{objectshapecolumndark}\retriextradescription\ Description} \\
    {\color{inputcolumndark}\inputpartialscene\ Partial Scene} & {\color{representationcolumndark}\representationsequence\ Sequence} & {\color{knowledgecolumndark}\knowledgeimagegen\ Image Generation Model} & {\color{layoutcolumndark}\generationlearned\ Learned} & {\color{placementcolumndark}\placementraycast\ Ray Casting} & {\color{objectshapecolumndark}\retriextradimensions\ Dimensions} \\
    {\color{inputcolumndark}\inputscan\ Scan} & {\color{representationcolumndark}\representationvideo\ Video} & {\color{knowledgecolumndark}\knowledgellm\ LLM/VLM} & {\color{layoutcolumndark}\generationllm\ LLM/VLM} & {\color{placementcolumndark}\placementsupport\ Support Region Extraction} & {\color{objectshapecolumndark}\retriextraembeddings\ Embeddings} \\
    {\color{inputcolumndark}\inputvideo\ Video} & {\color{knowledgecolumndark}\knowledgethreedobject\ 3D Object} & {\color{knowledgecolumndark}\knowledgevideo\ Video} & {\color{layoutcolumndark}\generationreconstruction\ Reconstruction} & {\color{objectshapecolumndark}\objectgeneration\ Generation} & {\color{objectshapecolumndark}\retriextrashapecode\ Shape Code} \\
\end{tabular}

}

\caption{
Comparison of vision-based compositional scene generation methods (see \Cref{sec:method-image-based}).
These methods reconstruct scenes directly from visual information---such as images or videos provided as input, or outputs from image or video generation models---and employ predominantly visual representations (e.g., images, videos, or point clouds).
Empty cells indicate components that are not applicable or insufficiently described in the original paper.
}
\label{tab:image-based-methods}

\end{table*}

\mypara{Limitations and challenges.}
Despite enabling open-vocabulary specifications, many LLM/VLM-based scene generation pipelines remain expensive and slow at inference time.
They often require multiple rounds of prompting, planning, tool invocation, and verification, leading to high latency and substantial token cost compared to feed-forward learning-based or procedural methods.
Moreover, a significant portion of recent progress relies on closed-source, large-scale foundation models, which complicates reproducibility, ablations, and fair comparison across systems, and limits deployment on local or resource-constrained platforms.
The open-ended nature of LLM/VLM-based methods is also a challenge in evaluation, as there are no standardized benchmarks, leaving the definition of a ``good'' scene ambiguous.

\subsection{Vision-based Scene Generation}
\label{sec:method-image-based}

Here, we discuss methods that leverage images and videos for compositional 3D scene generation (see \cref{fig:methods_image_overall} and \cref{tab:image-based-methods}).
In this setting, the visual observation dictates the spatial arrangement of objects, and the focus shifts to recovering the underlying 3D scene---estimating object geometries, appearances, and placements consistent with the depicted view.
The following subsections outline the typical pipeline of this approach, covering how visual inputs serve as layout cues, how objects are detected and reconstructed, how their appearances are modeled, and how the resulting objects are finally positioned to form a coherent 3D scene.

\mypara{Visual as layout cue.}
Visuals provide information about the spatial arrangement of a 3D scene---what objects are present, where they are located, and how they appear.
This stands in contrast to text-based descriptions, which are sparse and ambiguous.
Visual inputs can take various forms, including single images, panoramic images, multi-view images, or videos.
They may come from \emph{user-provided} sources, where users supply photographs or videos of environments they wish to recreate in 3D, or be \emph{model-generated} during the scene synthesis process.
In the latter case, an auxiliary modality such as text is first used to condition an image or video generation model (e.g., SDXL~\cite{podell2024sdxl}, Cosmos~\cite{agarwal2025cosmos}).
For example, Scenethesis~\cite{ling2025scenethesis} and MesaTask~\cite{hao2025mesatask} use an LLM to infer object relations from the user's text, then generate relation-conditioned images that act as visual cues for subsequent scene generation.
In both cases, the visual cue serves as a pseudo-ground truth for the 3D scene to be reconstructed, defining a layout that guides subsequent geometry, appearance, and placement estimation.

\mypara{Visual input understanding.}
The first step in using visual inputs for 3D scene generation is to detect and extract the constituent objects depicted in the visual.
This involves identifying the objects present in the scene, their locations, and their extents.
Many works build upon advances in 2D perception networks, using off-the-shelf or fine-tuned architectures for object detection and depth estimation~\cite{izadinia2017im2cad,nie2020total3dunderstanding,zhang2021holistic,liu2022towards,zhang2021deeppanocontext}.
The detected objects are then cropped from the visual to serve as input for subsequent stages of the pipeline.
Earlier approaches typically classified detected objects into a fixed set of categories, limiting their ability to generalize beyond the set of categories.
More recent works~\cite{zhou2024zero,dai2024acdc,wu2024diorama} have expanded this step to an open-vocabulary setting by incorporating vision-language foundation models such as GPT-4o~\cite{hurst2024gpt}, enabling recognition of novel object categories beyond the training data.

\mypara{Object-centric geometry modeling.}
With the objects detected, the next task is to model the geometry of each object.
Early works on single-view scene reconstruction generate compositional 3D scenes from perspective or panoramic images by applying object-level reconstruction to each detected instance~\cite{nie2020total3dunderstanding,zhang2021holistic,liu2022towards,chen2024single,zhang2021deeppanocontext,dong2024panocontext}.
Due to the limited availability of real-world data, these methods are typically trained on synthetic 3D assets in an end-to-end manner, leading to limitations such as over-smoothed and incomplete meshes, loss of fine-grained scene structure, and real to synthetic domain gaps.

Another line of works~\cite{izadinia2017im2cad,kuo2020mask2cad,kuo2021patch2cad,gumeli2022roca,gao2023diffcad,dai2024acdc,wu2024diorama,huang2025literealitygraphicsready3dscene,huang2025video,zhu2025imaginarium} formulates geometry modeling as a retrieval problem, selecting suitable CAD assets from a curated 3D library based on visual similarity.
Compared to reconstruction-based approaches, retrieval-based methods yield complete and compact 3D object representations that are interaction friendly and directly editable in modern graphics pipeline software.
Early efforts typically require curated data of image-CAD pair annotations to train the model in an end-to-end manner, limiting generalization.
Recently, several zero-shot methods~\cite{zook2024grs,dai2024acdc,wu2024diorama} mitigate the problem of scene data scarcity by leveraging LLMs and VLMs.
For example, ACDC~\cite{dai2024acdc} ranks 3D object candidates using DINOv2~\cite{oquab2023dinov2} features on multi-view renderings and asks GPT-4o to pick the top-K best matching ones, while Diorama~\cite{wu2024diorama} proposes a hierarchical retrieval strategy where both text and visual modalities are used for better retrieval results using DuoDuoCLIP~\cite{lee2024duoduo}.

A key limitation of retrieval-based methods is their limited control over the geometry for the matched objects.
Using a vision-conditioned generative model allows the object geometry to be generated, without requiring 3D training supervision.
A representative line of work generates each object individually in a normalized space and aligned to the view space using the scene layout guides from the depth map~\cite{dogaru2024generalizable,zhou2024zero,wang2024architect,yao2025cast,gu2025artiscene,meng2025scenegen,dong2025hiscene}.
In particular, these methods usually incorporate a diffusion-based image generation model for inpainting occluded parts of objects.
Beyond off-the-shelf 3D object generative models, CAST~\cite{yao2025cast} designs a latent diffusion-based generative model to produce high-fidelity object meshes conditioned on partial image segments and optional point clouds.
3D-Fixer~\cite{yin20263d} instead performs in-place object completion from partial point clouds to preserve scene layout without explicit pose alignment, while I-Scene~\cite{ling2026scene} demonstrates that a pre-trained image-to-3D object generator can be adapted for scene generation.

\mypara{Appearance recovery.}
Most research has focused on geometric reconstruction, and few works address the complementary problem of modeling surface appearance.
IM2CAD~\cite{izadinia2017im2cad} simply finds the median value of each color channel separately, and assigns the closest color appearing within the mask to the retrieved object.
SSR~\cite{chen2024single} reconstructs both shape and texture from single-view images by employing neural implicit functions and radiance fields. 
PSDR-Room~\cite{yan2023psdr} instead chooses either a homogeneous material or a procedural node graph from a database for each material part, and uses differentiable rendering to jointly optimize the materials and lighting.
Following the trend of using generative models for geometry modeling, CAST~\cite{yao2025cast} leverages a texture generation model to predict UV mappings for each object.
More recently, HoloScene~\cite{xia2025holoscene} adopts a Gaussians-on-Mesh representation to achieve high-quality appearance reconstruction without sacrificing interactability.

\mypara{Object placement.}
After individual objects are reconstructed or retrieved, they must be positioned in the scene according to the spatial relationships depicted in the visual input.
A common approach is to fit each object into its predicted 3D bounding box~\cite{avetisyan2019scan2cad,nie2020total3dunderstanding,zhang2021holistic,liu2022towards,zhang2021deeppanocontext,dong2024panocontext} or to estimate its pose~\cite{kuo2020mask2cad,kuo2021patch2cad,gumeli2022roca,gao2023diffcad}.
These learning-based pose estimation methods are usually category-specific, limiting their generalization to unseen objects.
To overcome such limitations, recent works have introduced more flexible and data-efficient strategies.
ACDC~\cite{dai2024acdc} queries VLMs about the orientation of objects using rendered views.
DPA~\cite{zhou2024zero} proposes an iterative method to optimize the location, orientation and size for each 3D object by matching it with the estimated segmentation mask and the estimated depth.
Diorama~\cite{wu2024diorama} instead builds open-world 2D-3D correspondence between observed objects and CAD renderings using foundation models (DINOv2~\cite{oquab2023dinov2}).
CAST~\cite{yao2025cast} uses an alignment generative model that produces a transformed partial point cloud, aligning with the complete geometry implicitly represented in the latent space.
3D-RE-GEN~\cite{sautter20263d} constrains ground-based objects to an estimated floor plane, improving spatial alignment and physical plausibility.
To further ensure physical plausibility, PAT3D~\cite{lin2026pat3d} incorporates physics-based simulation to refine object poses and placements, using differentiable rigid-body dynamics and simulation-in-the-loop optimization to ensure stable, intersection-free scenes.

\mypara{Limitations and challenges.}
A key challenge for vision-based scene generation lies in achieving robustness and consistency under unconstrained real-world settings.
Most existing methods are designed for monocular inputs, leading to scale ambiguity and view inconsistency when applied to videos or sparse multi-view data.
Videos bring more challenges such as objects moving in and out of view, occlusions, motion blur, and in the case of video generation models the need to select camera trajectories that provide sufficient scene coverage.
Some approaches reformulate video-based reconstruction as a single-view or scan-based problem, but these conversions are typically inefficient and error-prone.
Recent systems such as SimRecon~\cite{xia2026simrecon} begin to bridge this gap by incorporating active viewpoint optimization and scene graph reasoning.
At the same time, current 3D localization and pose estimation techniques, whether based on object detection or CAD-conditioned fitting, have limited generalization to novel object categories not seen during training.
Both issues stem from data scarcity and the difficulty of capturing diverse real-world configurations, demanding research into developing more generalizable models that can reconstruct view-consistent scenes from multi-view or video inputs, while remaining robust to occlusions, clutter, and noise through the combined use of real and synthetic data during training.

\section{Evaluation}
\label{sec:evaluation}

\begin{figure}
  \centering
  \includegraphics[width=\linewidth]{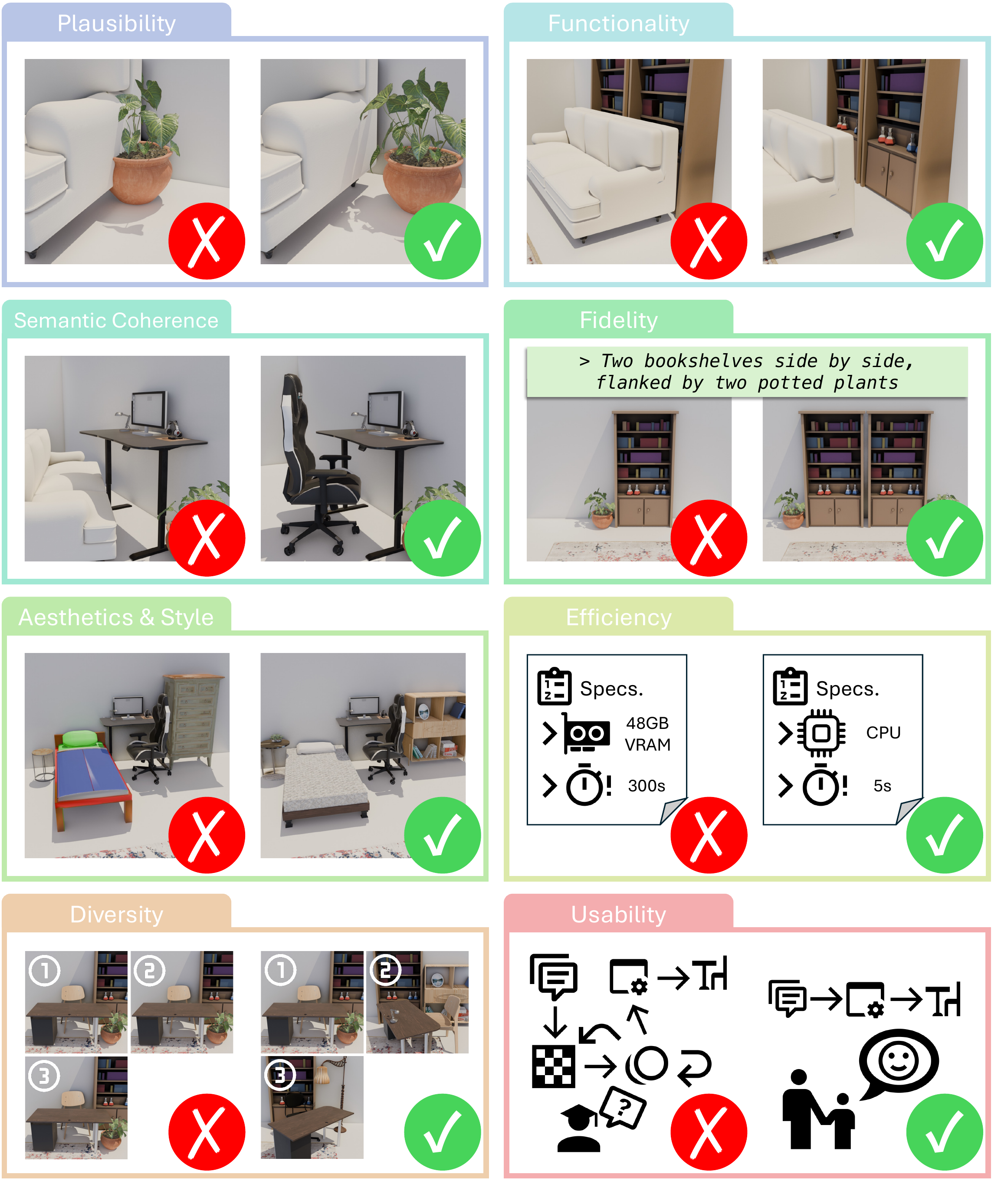}
  \vspace{-10pt}
  \caption{
    \color{black}
    Compositional 3D scene generation can be evaluated along several complementary axes.
    The examples show a `good' and `bad' pair to illustrate each axis.
  }
  \label{fig:evaluation_overview}
  \vspace{-8pt}
\end{figure}

\begin{table*}[t]
\centering
\small
\resizebox{\linewidth}{!}
{

\begin{tabular}{EFlp{12cm}}
\toprule
Eval. Axis & Approach & Metric & Adoption \\
\midrule

&& Match object category & *SceneGraphNet~\cite{zhou2019scenegraphnet}, \citet{fang2025text},  \\
&& Match position & *\citet{jiang2012learning}, SG-VAE~\cite{purkait2020sg}, SceneGen~\cite{keshavarzi2020scenegen}, \citet{fang2025text} \\
&& Match orientation & *SG-VAE~\cite{purkait2020sg}, SceneGen~\cite{keshavarzi2020scenegen}, \citet{fang2025text} \\
& \multirow{-4}{*}{\makecell[l]{Comparison to\\reference scene}} & Match size & *SceneGraphNet~\cite{zhou2019scenegraphnet} \\

\cmidrule{3-4}

&& Fréchet Inception Distance (FID)~\cite{heusel2017gans} & *ATISS~\cite{paschalidou2021atiss}, DiffuScene~\cite{tang2024diffuscene}, LayoutGPT~\cite{feng2023layoutgpt}, SemLayoutDiff~\cite{sun2025semlayoutdiff} \\
&& CLIP-based FID (CLIP-FID)~\cite{kynkaanniemi2023role} & *CLIP-Layout~\cite{liu2023clip}, InstructScene~\cite{lin2024instructscene}, EchoScene~\cite{zhai2024echoscene}, FreeScene~\cite{bai2025freescene} \\
& \multirow{-3}{*}{\makecell[l]{Distributional\\distance}} & Kernel Inception Distance (KID)~\cite{bińkowski2018demystifying} & *DiffuScene~\cite{tang2024diffuscene}, CommonScenes~\cite{zhai2023commonscenes}, InstructScene~\cite{lin2024instructscene}, MiDiffusion~\cite{hu2024mixed}\\

\cmidrule{3-4}

\multirow{-8}{5em}{\cellcolor{evaluationfirsttwocolumns}\makecell{Realism\\(\Cref{sec:evaluation_metrics_realism})}}
& Real vs fake & Classification Accuracy (SCA) & *\citet{qi2018human}, \citet{ritchie2019fast} ATISS~\cite{paschalidou2021atiss}, PhyScene~\cite{yang2024physcene} \\

\midrule %

&& Collision with human mesh & *\citet{ye2022scene} \\
&& Ground free space obstruction & *MIME~\cite{yi2023mime}, \citet{hong2024human} \\
& \multirow{-3}{*}{\makecell[l]{Human motion\\alignment}} & Contact region alignment & *MIME~\cite{yi2023mime}, \citet{hong2024human} \\

\cmidrule{3-4}

&& CLIPScore~\cite{hessel2021clipscore} & *AnyHome~\cite{fu2024anyhome}, Holodeck~\cite{yang2024holodeck}, HSM~\cite{pun2025hsm}, VIPScene~\cite{huang2025video} \\
&& BLIPScore~\cite{li2023blip} & *RoboGen~\cite{wang2023robogen}, Architect~\cite{wang2024architect}, HSM~\cite{pun2025hsm}, Scenethesis~\cite{ling2025scenethesis} \\
& \multirow{-3}{*}{\makecell[l]{Text-image\\alignment}} & VQAScore~\cite{lin2024evaluating} & *Architect~\cite{wang2024architect}, HSM~\cite{pun2025hsm}, Scenethesis~\cite{ling2025scenethesis}, VIPScene~\cite{huang2025video} \\

\cmidrule{3-4}

&& Scene graph consistency & *\citet{luo2020end}, Graph-to-3D~\cite{dhamo2021graph}, CommonScenes~\cite{zhai2023commonscenes}, EchoScene~\cite{zhai2024echoscene} \\
&& iRecall~\cite{lin2024instructscene} & *InstructScene~\cite{lin2024instructscene}, \citet{fang2025text}, FreeScene~\cite{bai2025freescene} \\
\multirow{-9}{5em}{\makecell{Fidelity\\(\Cref{sec:evaluation_metrics_fidelity})}}
& \multirow{-3}{*}{\makecell[l]{Scene graph and\\relation-based}}
& SceneEval~\cite{tam2025sceneeval} & *HSM~\cite{pun2025hsm} \\

\midrule %

&& Object collision rate & *RoomDesigner~\cite{zhao2024roomdesigner}, AnyHome~\cite{fu2024anyhome}, PhyScene~\cite{yang2024physcene}, LayoutVLM~\cite{sun2024layoutvlm}, CasaGPT~\cite{feng2025casagpt} \\
&& Valid support & *Scenethesis~\cite{ling2025scenethesis} \\
& \multirow{-3}{*}{\makecell[l]{Low-level\\measures}} & Out-of-bound rate (OOB) & *LayoutGPT~\cite{feng2023layoutgpt}, AnyHome~\cite{fu2024anyhome}, I-Design~\cite{ccelen2025design}, SemLayoutDiff~\cite{sun2025semlayoutdiff} \\

\cmidrule{3-4}

&& Navigability & *HAISOR~\cite{sun2024haisor}, PhyScene~\cite{yang2024physcene}, Scenethesis~\cite{ling2025scenethesis}, SemLayoutDiff~\cite{sun2025semlayoutdiff} \\
&& Object accessibility & *RoomCraft~\cite{zhou2025roomcraft} \\
\multirow{-6}{5em}{\makecell{Plausibility\\\&\\Functionality\\(\Cref{sec:evaluation_metrics_plausibility})}}
& \multirow{-3}{*}{\makecell[l]{Scene-level\\measures}} & Robotic task success rate & *LUMINOUS~\cite{zhao2021luminous}, ProcTHOR~\cite{deitke2022procthor}, ClutterGen~\cite{jia2024cluttergen}, HAISOR~\cite{sun2024haisor} \\

\midrule %

& \multirow{1}{*}{Relative measure}
& CLIP-based relative score & *InstructScene~\cite{lin2024instructscene} \\

\cmidrule{3-4}

&& LAION aesthetic predictor~\cite{schuhmann2022laion} & *\citet{zhang2024style} \\
\multirow{-3}{5em}{\makecell{Aesthetics\\(\Cref{sec:evaluation_metrics_aesthetics})}}
& \multirow{-2}{*}{\makecell[l]{Predictors}} & ImageReward~\cite{xu2023imagereward} & *HiScene~\cite{dong2025hiscene} \\

\midrule %

&& Generation time & \citet{ritchie2019fast}, SceneFormer~\cite{wang2021sceneformer}, ATISS~\cite{paschalidou2021atiss}, FuncScene~\cite{min2024funcscene} \\
&& Resource usage & \citet{sanchez2003constraint}, \cite{seversky2006real}, \cite{merrell2011interactive}, SceneFormer~\cite{wang2021sceneformer} \\
&& Model size & ATISS~\cite{paschalidou2021atiss}, \citet{yao2024conditional}, DeBaRa~\cite{maillard2024debara}, CasaGPT~\cite{feng2025casagpt}\\
& \multirow{-4}{*}{Efficiency} & Convergence rate & \citet{weiss2018fast} \\

\cmidrule{3-4}

&& Standard deviation of object pose and dimensions & *\citet{luo2020end}, Graph-to-3D~\cite{dhamo2021graph}, \citet{xu2023scene}, MiDiffusion~\cite{hu2024mixed} \\
& \multirow{-2}{*}{Diversity} & Distance to nearest neighbor & *\citet{wang2018deep}, \citet{ritchie2019fast}, PlanIT~\cite{wang2019planit}, \citet{yang2021indoor} \\

\cmidrule{3-4}

&& NASA TLX~\cite{hart1988development} & *Chat2Layout~\cite{wang2024chat2layout}, EchoLadder~\cite{hou2025echoladder} \\
\multirow{-8}{5em}{\makecell{System-level\\Properties\\(\Cref{sec:evaluation_metrics_system})}}
& \multirow{-2}{*}{Usability} & Task completion time & \citet{smith20013d}, SceneSuggest~\cite{savva2017scenesuggest}, \citet{zhang2019active} \\

\bottomrule
\end{tabular}
}
\caption{
Summary of commonly used evaluation metrics, organized by evaluation axis and general approach.
The * symbol denotes work that introduced or first adopted the metric for scene generation.
Note that the list of works is not intended to be exhaustive.
}
\vspace{-1em}
\label{tab:metrics}
\end{table*}

Robust evaluation of generated 3D scenes is crucial for advancing research in scene generation.
Without consistent evaluation protocols, it is difficult to compare methods fairly, identify strengths and weaknesses, or understand where progress is being made.
In this section, we outline key axes for evaluation of 3D scene generation (\cref{sec:evaluation_aspects}).
We then review commonly used approaches and metrics along with their limitations (\cref{sec:evaluation_approaches_metrics}).

\subsection{Axes of Evaluation}
\label{sec:evaluation_aspects}

Evaluating the quality of generated 3D scenes requires first clarifying what makes a scene ``good''.
While there is no universal definition, below we describe several desiderata (also see \Cref{fig:evaluation_overview}).

\mypara{Physical plausibility.}
Objects in a scene should respect physical constraints: no interpenetration, and stable static support (e.g., not floating in mid-air).

\mypara{Functionality.}
Objects positioned so they can be used for their intended purposes, with functional sides accessible and the layout supporting natural movement and interaction.
Doors and windows are unobstructed.

\mypara{Semantic coherence.}
Objects should appear in semantically meaningful relationships: chairs typically surround tables, and sofas often face televisions.

\mypara{Aesthetics and style consistency.}
Harmonious object styles, materials, and color schemes contribute to overall quality, while poor aesthetics can make a scene feel messy and unappealing.

The above contribute to the perceived scene realism.
In addition, scenes should faithfully reflect the user's input conditions.

\mypara{Fidelity.}
The generated scene should closely match the user's specifications.
This includes ensuring the presence of requested objects, their specified attributes (e.g., size, color), their spatial relationships with one another and with architectural elements, or higher-level constraints such as room type or style.

Beyond scene-level qualities, system-level properties also affect the practicality of scene generation methods.

\mypara{Efficiency.}
The time taken to generate a scene and the computational resources required are important practical considerations.

\mypara{Diversity.}
A system should be able to generate a wide variety of scenes while still adhering to the desired quality criteria.

\mypara{Usability.}
What input modalities are supported (e.g., text, sketches, example images), how intuitive the interface is, and how much user effort is required to achieve desired results all impact practicality.

The above scene-level qualities and system-level properties provide a multifaceted basis for evaluating 3D scene generation methods.
Next, we discuss commonly used evaluation approaches and metrics along with their limitations.

\subsection{Evaluation Approaches and Metrics}
\label{sec:evaluation_approaches_metrics}

Various approaches and metrics have been proposed for evaluating generated 3D scenes. %
We summarize the approaches, and categorize metrics in the following sections and in \Cref{tab:metrics}.

\mypara{Demonstration and qualitative comparison.}
Early works on 3D scene generation rarely included quantitative evaluation, relying instead on demonstrations and qualitative comparisons to show system capabilities~\cite{pfefferkorn1975heuristic,clay1996put,coyne2001wordseye,sanchez2003constraint,chang2014learning}.

\mypara{Human as judge.}
Humans are often treated as the gold standard for judging physical plausibility, functionality, semantic coherence, aesthetics, and fidelity to user intent.
As such, a large body of work relies on human judgment to evaluate scene quality~\cite{zhao2016relationship,wang2024chat2layout,tam2024scenemotifcoder,xia2024scenegenagent,yu2011make,xu2013sketch2scene,chang2015text,fisher2015activity,savva2016pigraphs,kermani2016learning,wang2018deep,li2019grains,wang2019planit,wang2021sceneformer,paschalidou2021atiss,zhai2023commonscenes,aguina2024open,raistrick2024infinigen,pun2025hsm,sun2025semlayoutdiff}.
The simplest form is \emph{manual verification}, where authors or other verifiers visually inspect generated scenes for plausibility, collisions, or adherence to constraints~\cite{zhao2016relationship,wang2024chat2layout,tam2024scenemotifcoder,xia2024scenegenagent}.
While easy to conduct, this approach is limited in scope and introduces potential bias.
A more systematic variant is the \emph{user study}, where participants are recruited to provide subjective assessments of scene quality.
Common designs include: 1) rating scenes on Likert scales~\cite{fisher2012example,chang2015text,fisher2015activity,liang2019learning,littlefair2025flairgpt}; 2) ranking outputs from different methods~\cite{gao2023scenehgn,sun2024layoutvlm,sun2024haisor,bai2025freescene}; and 3) pairwise comparisons via two-alternative forced choice (2AFC)~\cite{ritchie2019fast,wang2019planit,zhai2023commonscenes,vuong2024language}.
Less common approaches involve matching tasks (e.g., aligning scenes to input conditions)~\cite{majerowicz2013filling} or testing interactive systems, where measures such as task time~\cite{smith20013d,savva2017scenesuggest} or subjective workload (e.g., NASA TLX~\cite{hart1988development,wang2024chat2layout}) are collected.
Some studies also involve domain experts such as interior designers to provide more informed assessments~\cite{merrell2011interactive,kan2018automatic}.
Human-in-the-loop evaluation provides direct judgments of quality, but it is costly, slow, and difficult to standardize.
Small sample sizes, participant variation, and limited 3D visualization can bias results, and neither manual verification nor user studies scale well to large evaluations.
Nonetheless, human judgment is widely used, especially for subjective qualities that are difficult to capture with automated metrics.

\mypara{LLM/VLM as judge.}
Recent works have begun using LLMs and VLMs as automated judges.
They can be prompted to describe a scene, identify inconsistencies, or rate quality along multiple dimensions.
Reported criteria include layout realism~\cite{fu2024anyhome,ccelen2025design,yang2024llplace,ling2025scenethesis,gu2025artiscene,nguyen2025furnimas}, functionality~\cite{ccelen2025design,yang2024llplace,liu2025worldcraft,liu2025agentic}, aesthetics~\cite{ccelen2025design,yang2024llplace,liu2025worldcraft}, plausibility and attributes of objects~\cite{fu2024anyhome,tam2024scenemotifcoder,huang2025fireplace}, color and style consistency~\cite{ccelen2025design,nguyen2025furnimas}, positional and rotational coherence~\cite{sun2024layoutvlm,ling2025scenethesis,ran2025direct}, and overall quality scores~\cite{fu2024anyhome,wang2024architect,ling2025scenethesis,gu2025artiscene}.
Compared to human studies, LLM/VLM-based evaluations are faster, and scale to large numbers of scenes.
In this sense, they serve as an automated analogue of user studies.
However, results are sensitive to the choice of model, prompts, rendering setup, and evaluation parameters.
Models can also hallucinate or misinterpret content, and they remain weak at fine-grained spatial reasoning or physical plausibility~\cite{stogiannidis2025mind,rodionov2025planqa}.
Thus, while promising and increasingly popular, LLM/VLM judges are best seen as complementary to human evaluation and other automated metrics, rather than a replacement.

Below, we review commonly used metrics that aim to automate evaluation, often complementing or replacing human judgment or LLM/VLM-based evaluation.
We categorize them into several groups based on their evaluation focus.

\subsubsection{Realism}
\label{sec:evaluation_metrics_realism}

Realism metrics aim to provide a high-level measure of how ``realistic'' or ``natural'' a generated scene appears, often by comparing it to a reference dataset of real scenes.

\mypara{Comparison to reference scenes.}
Some works introduce metrics that compare generated scenes against reference scenes.
A common setup is to remove one or more objects from a scene, generate replacements, and then measure how closely the generated objects match the originals in category~\cite{zhou2019scenegraphnet,fang2025text}, position~\cite{jiang2012learning,purkait2020sg,keshavarzi2020scenegen,keshavarzi2021contextual,fang2025text}, orientation~\cite{purkait2020sg,keshavarzi2020scenegen,fang2025text}, or size~\cite{zhou2019scenegraphnet}.
Early works reported simple statistics such as the percentage of correctly predicted object categories or mean position/orientation errors.
Later studies adopted metrics like precision, recall, and F1 score~\cite{liu2023clip,ocal2024sceneteller,chang2025learning}.
For methods that generate objects from scratch, metrics that measure point cloud distance (e.g., Chamfer Distance~\cite{zhao2024roomdesigner,vuong2024language,liu2025agentic}, Earth Mover's Distance~\cite{vuong2024language}) are also used to measure geometric similarity.
While these provide objective measures, they depend heavily on the reference dataset and capture realism only in aggregate, without considering the constituent aspects that make a scene plausible, functional, or coherent.
They also overlook the fact that multiple valid configurations may exist in indoor environments.

\mypara{Distributional distance.}
Distances between distributions of generated and reference scenes can be used to assess realism.
Borrowed from image generation, metrics such as Fréchet Inception Distance (FID)~\cite{heusel2017gans}, its CLIP-based variant (CLIP-FID)~\cite{kynkaanniemi2023role}, and Kernel Inception Distance (KID)~\cite{bińkowski2018demystifying} have been adapted for 3D scenes~\cite{paschalidou2021atiss,para2023cofs,tang2024diffuscene,feng2023layoutgpt,zhai2023commonscenes,lin2024instructscene,hu2024mixed,yang2024physcene,sun2024forest2seq,ye2024relscene,zhai2024echoscene,pfaff2025steerable,bucher2025respace,sun2025semlayoutdiff}.
Other measures include Categorical Kullback-Leibler (CKL) divergence, which compares the distribution of object categories, and object co-occurrence statistics, which check whether pairs of objects appear with similar frequencies as in real scenes~\cite{li2019grains,ritchie2019fast,yang2021indoor,paschalidou2021atiss,para2023cofs,yi2023mime,tang2024diffuscene,feng2023layoutgpt,hu2024mixed,sun2025reltriple,feng2025casagpt,sun2025semlayoutdiff}.
These metrics either operate directly on object-level distributions (CKL, co-occurrence) or on image features extracted from renderings with pretrained encoders (e.g., InceptionV3~\cite{szegedy2016rethinking}, CLIP~\cite{radford2021learning}).
They provide a single summary score for realism, convenient for comparing methods.
However, they have notable limitations:
1) reliance on 2D renderings makes results sensitive to rendering choices;
2) they miss inherently 3D or functional aspects such as plausibility and usability;
3) they do not capture alignment with user inputs, limiting their use for conditional generation;
and 4) their dependence on a reference dataset restricts applicability to open-ended scenarios.
As such, while useful, they provide only a partial picture of scene quality, and are often used in conjunction with other metrics.

\mypara{`Real vs fake' classifiers.}
Given a set of generated scenes and a reference dataset, a binary classifier can be trained on scene renderings to distinguish real from generated examples~\cite{qi2018human,ritchie2019fast,wang2019planit,purkait2020sg,paschalidou2021atiss,para2023cofs,tang2024diffuscene,lin2024instructscene,hu2024mixed,sun2024forest2seq,yang2024physcene,sun2025reltriple,pfaff2025steerable,sun2025semlayoutdiff}.
The classifier's accuracy on a held-out test set is then interpreted as a measure of realism, with low accuracy indicating that generated scenes are difficult to distinguish from real ones.
This approach shares many limitations with distributional metrics, including reliance on 2D renderings, lack of sensitivity to specific scene qualities, and dependence on a reference dataset.
In addition, results may vary with the choice of classifier, the training setup, and the rendering style, all of which can affect consistency across studies.

\subsubsection{Fidelity}
\label{sec:evaluation_metrics_fidelity}

Fidelity metrics assess how well a scene matches user input conditions, which may include text descriptions, sketches, example images, scene graphs, or human motion data.
Overall, they aim to quantify controllability. %

\mypara{Human motion alignment measures.}
When human motion is provided as input, fidelity requires that the generated scene affords the intended activities.
One approach checks whether the human mesh intersects any surrounding objects during the motion~\cite{ye2022scene}.
Another approach treats the trajectory as a representation of required free space on the ground plane and measures how much of it is blocked by objects in the generated scene~\cite{yi2023mime,hong2024human}.
Other methods evaluate whether the layout supports specific activities inferred from the motion, such as sitting, lying down, or reaching, by verifying that expected contact regions align with actual object surfaces~\cite{yi2023mime,hong2024human}.

\mypara{Text-image alignment measures.}
To evaluate how closely a generated scene reflects a text description, metrics adapted from text-to-image generation are often used, most commonly CLIPScore~\cite{hessel2021clipscore}, BLIPScore~\cite{li2023blip}, and VQAScore~\cite{lin2024evaluating}.
These approaches compare renderings of the generated scene with the input text using pretrained models.
CLIPScore measures similarity between CLIP image and text embeddings, serving as a proxy for text-image alignment for scene renderings~\cite{fu2024anyhome,zhang2024style,hu2024scenecraft,yang2024holodeck,wang2024chat2layout,wang2024architect,liu2025worldcraft,pun2025hsm,dong2025hiscene,gu2025artiscene,huang2025video,zhou2025roomcraft}.
BLIPScore applies the same principle but leverages BLIP's embedding space instead of CLIP's~\cite{wang2023robogen,wang2024architect,pun2025hsm,ling2025scenethesis,huang2025video}.
VQAScore frames the task as visual question answering: the input text is reformulated into a yes/no question about whether the rendered scene contains the described content, and the probability of a ``yes'' response is taken as the alignment score~\cite{wang2024architect,pun2025hsm,ling2025scenethesis,huang2025video}.
These metrics are straightforward to compute and scale efficiently, but they also have limitations: they capture alignment only at a coarse semantic level, miss fine-grained spatial or relational details, provide scores that are difficult to interpret, and are sensitive to the rendering setup.

\mypara{Scene graph and relation-based measures.}
To more explicitly assess spatial and relational fidelity, many methods extract pairwise relationships between objects in the generated scene using geometric heuristics and compare them to the input specifications.
For methods conditioned on scene graphs, a corresponding graph can be reconstructed from the generated scene using a trained relation prediction model and compared against the input graph.
This measure, often termed scene graph consistency~\cite{luo2020end,dhamo2021graph,xu2023scene,zhai2023commonscenes,zhai2024echoscene,wei2024planner3d}, evaluates whether both the objects and their relationships are faithfully preserved.
For text-conditioned generation, evaluation typically relies on annotated object relationships derived from textual descriptions. %
A representative metric is iRecall, introduced in InstructScene~\cite{lin2024instructscene} and later adopted by others~\cite{fang2025text,bai2025freescene}, which measures whether pairwise spatial relations are correctly realized in the generated scene.
A key limitation of these approaches is their reliance on knowing the target set of relationships for a given input, which is hard for free-form or loosely specified inputs.
Moreover, inconsistencies in input formats and annotation standards across studies make direct comparison difficult.
To address this, SceneEval~\cite{tam2025sceneeval} recently introduced a dataset of 500 text descriptions of scenes annotated with expected spatial and relational properties, along with a suite of metrics for standardized evaluation.

\subsubsection{Plausibility and Functionality}
\label{sec:evaluation_metrics_plausibility}

Plausibility and functionality metrics assess whether a generated scene is physically valid and supports natural use of the space.
A scene can have high fidelity to input conditions yet still be implausible or non-functional if objects intersect, float, or block access to one another.
We categorize these metrics into low-level geometric measures and higher-level scene-level measures.

\mypara{Low-level geometric measures.}
A straightforward way to assess plausibility is to check for geometric violations in the generated scene.
Common metrics include counting the number of object collisions, using either bounding box intersection tests or more precise mesh-based methods, and measuring the ratio of interpenetrating objects~\cite{zhao2024roomdesigner,fu2024anyhome,yang2024physcene,yan2024frankenstein,sun2024layoutvlm,feng2025casagpt,ling2025scenethesis,pfaff2025steerable,bucher2025respace,sun2025semlayoutdiff}.
Another basic check is whether objects are properly supported by valid surfaces rather than floating in mid-air~\cite{ling2025scenethesis}.
Similarly, objects should remain within the boundaries of the room; placing them partially or entirely outside indicates an implausible layout~\cite{feng2023layoutgpt,fu2024anyhome,ccelen2025design,yang2024physcene,wang2024chat2layout,sun2025hierarchically,sun2025reltriple,ran2025direct,zhou2025roomcraft,bucher2025respace,sun2025semlayoutdiff}.
These metrics are easy to compute automatically and directly capture violations of physical plausibility.
However, they remain low-level: they ensure that objects do not intersect, float, or extend beyond the room, but they do not capture whether the scene is functionally usable or semantically meaningful as a whole.

\mypara{Scene-level measures.}
Beyond geometric validity, plausibility and functionality also depend on whether the layout supports natural use of the space.
\emph{Navigability} metrics assess whether all free space in a scene is connected and accessible. This is often tested by simulating a virtual agent navigating through the environment or by performing 2D connected component analysis on the object occupancy map~\cite{sun2024haisor,yang2024physcene,ling2025scenethesis,sun2025semlayoutdiff}.
\emph{Object accessibility} measures whether objects can be reached and serve their intended functions, for example by checking that functional sides are unobstructed~\cite{zhou2025roomcraft}.
A more task-oriented proxy is the \emph{success rate of downstream robotic tasks}, where scenes are assessed based on whether embodied agents can complete activities such as navigation or object interaction~\cite{zhao2021luminous,deitke2022procthor,jia2024cluttergen,sun2024haisor}.
Together, these measures provide a higher-level view of plausibility and functionality, complementing low-level geometric checks.

\subsubsection{Aesthetics}
\label{sec:evaluation_metrics_aesthetics}

Aesthetics is an important dimension of scene quality but is also subjective and difficult to quantify.
There are few established automated metrics for aesthetics in 3D scenes.
Some works adapt CLIP-based approaches, for example by subtracting the similarity of a scene rendering to a description without style information from the similarity to a style description, thereby providing a relative measure of style consistency~\cite{lin2024instructscene}.
Others use pretrained aesthetic predictors developed for 2D images, such as the LAION aesthetic predictor~\cite{schuhmann2022laion} or ImageReward~\cite{xu2023imagereward}, applying them to renderings of the generated scenes to obtain a score for overall aesthetics~\cite{zhang2024style,dong2025hiscene}.
However, these metrics are often entangled with general realism and other aspects of the images, making it difficult to isolate aesthetics specifically.

\subsubsection{System-level Properties}
\label{sec:evaluation_metrics_system}

In addition to scene-level quality, practical evaluation also considers system-level properties that affect usability and deployment.
\emph{Efficiency} measures the cost of training and inference.
It can be quantified in various ways, for example by measuring generation time~\cite{ritchie2019fast,wang2021sceneformer,paschalidou2021atiss,min2024funcscene,kim2025programmable}, computational resource usage (e.g., memory), model parameter size, or convergence rate during training.
\emph{Diversity} captures whether a system can generate varied outputs rather than repeating similar layouts.
This is often quantified by computing the standard deviation of object categories, locations, orientations, and dimensions~\cite{luo2020end,dhamo2021graph,xu2023scene,hu2024mixed}, or by measuring the distance to the nearest neighbor in a reference dataset~\cite{zhang2020deep,wang2018deep,ritchie2019fast,wang2019planit,yang2021indoor}.
\emph{Usability} refers to a system's ease of use and the effort required from users.
It is difficult to quantify, and few works report on it directly.
Reported metrics include subjective workload scores from user studies (e.g., NASA TLX~\cite{hart1988development,wang2024chat2layout,hou2025echoladder}) or the time taken to complete tasks as a proxy for user effort~\cite{smith20013d,savva2017scenesuggest,zhang2019active}.
These properties do not measure scene quality directly, but they are crucial for assessing the practicality of scene generation systems in real-world applications.

\section{Discussion}
\label{sec:discussion}

While previous sections reviewed existing methods and evaluations, the broader question is: where do we go from here?
Here, we
identify major challenges that limit current methods (\cref{sec:challenges}), and sketch out directions for future research (\cref{sec:future,sec:questions}).

\subsection{Main Challenges}
\label{sec:challenges}

Depending on the application, different attributes of generated scenes are important: realism, diversity, functionality, or controllability.
However, current approaches face limitations that prevent scenes from fully meeting these requirements.

\mypara{Large-scale scenes.}
While some methods can generate multi-room scenes~\cite{raistrick2024infinigen,fu2024anyhome,yang2024holodeck} or large-scale scenes~\cite{infinigen2023infinite,lee2025nuiscene}, research into generating functional, cohesive indoor scenes remains a challenge. While these methods generate arrangements which may make sense locally, the scenes do not necessarily obey reasonable conventions in terms of internal structural layout (such as plumbing or wiring), room arrangement, and visibility across rooms. For instance, it is typically suboptimal to place a key furniture, such as a bed, desk, or toilet, in direct view through an open door.
Furthermore, the architectural layout must be taken into account when designing multi-floor scenes.
While some of these principles may be implicitly encoded into data, this requires training on datasets of large-scale scenes, for which most datasets have only hundreds of examples~\cite{chang2017matterport3d, ramakrishnan2021hm3d}. Additionally, evaluation methods thus far have largely only tackled the quality of local arrangements and input fidelity and have not yet evaluated large-scale design principles.

\mypara{Dense, realistic clutter.}
Many methods struggle to generate scenes with dense and realistically distributed small objects.
This gap limits applications such as gaming and embodied AI, where clutter is crucial both for visual realism and for training robust agents that must navigate and interact in complex environments.
Recent work on small object placement~\cite{huang2025fireplace,abdelreheem2025placeit3d,pun2025hsm} has made progress, but their outputs still often lack the density of realistic scenes, and arrangements tend to be overly orderly and homogeneous.
Thus,scaling to diverse object categories while maintaining plausible arrangements remains a significant challenge.

\mypara{Functional, physically-based scenes.}
Generated scenes are often not functional.
Here, functionality refers to the ability of environments to support realistic human activities, for example, flipping a light switch to turn on a lamp or using a stove to heat a pot.
This is particularly important for immersive applications and embodied AI, where environments should respond to user actions in a believable way.
Achieving this also requires physically plausible properties such as weight, friction, and material characteristics. %
Most current methods ignore these aspects, limiting the utility of generated scenes for applications that demand dynamic environments.
Closing this gap will be essential for bridging the divide between static scene geometry and interactive virtual worlds.
These demands are especially important for embodied AI, where scenes train and evaluate agents in simulators such as AI2-THOR~\cite{kolve2017ai2} and Habitat~\cite{savva2019habitat}.
Such scenes must be simulation-ready, diverse enough to avoid overfitting~\cite{deitke2022procthor}, and representative enough to narrow the sim-to-real gap.
Human-object interaction tasks for animation, AR/VR, and robot learning likewise require affordance-aware scenes and consistent joint generation of human motions with the scene~\cite{savva2016pigraphs,nie2022pose2room,yi2023mime}.

\mypara{Evaluation.}
While generation methods continue to advance, evaluation approaches have lagged behind.
As discussed in \cref{sec:evaluation}, existing metrics often emphasize narrow aspects such as fidelity to input prompts or low-level physical plausibility.
Yet, realistic scenes also depend on higher-level qualities: common-sense arrangements (e.g., bookshelves typically placed against walls but sometimes used as room dividers), stylistic consistency (e.g., furniture in a room matching or complementing in design), and functional requirements (e.g., ensuring sufficient clearance for wheelchair accessibility).
These dimensions are difficult to capture with current metrics and still require costly human evaluation.
Developing comprehensive and scalable metrics for such semantic, stylistic, and functional qualities can enable better assessment of the true performance of current methods, but this remains an open challenge.

\subsection{Future Outlook}
\label{sec:future}

Several promising directions can address the challenges outlined above and advance the field of compositional 3D scene generation.

\mypara{3D foundation models.}
Following the success of generative image and video models, recent works have explored training 3D foundation models for large-scale 3D generation and understanding \citep{xiang2024structured, xiang2025trellis2, zhao2025hunyuan3d}. While these methods have achieved moderate success at generating single assets, more data and research is required to make this approach feasible for generating large-scale scenes. These methods will become more feasible as the volume of 3D data continues to increase.

\mypara{Scenes with articulated objects.}
Most current methods utilize or generate static 3D assets.
This fails to capture the articulated nature of common household items such as cabinet doors, drawers, or chairs.
Ignoring articulation limits both realism and functionality, especially for robotics and embodied AI, where interaction with movable parts is essential.
For instance, an agent cannot learn to open a cabinet if the door is modeled as fixed.
Recent efforts such as PhyScene~\cite{yang2024physcene} take initial steps toward incorporating articulated objects, but progress is constrained by the limited availability of articulated models and the added complexity of ensuring plausible clearance and interactions.
Expanding datasets with articulated assets and integrating clearance-aware placement are key steps toward functional, movable scenes.

\mypara{From monolithic to compositional.}
A parallel line of work to compositional scene generation is monolithic scene generation, where the output is a fused geometry representation without explicit instance separation.
We categorize these methods into two groups: those relying on image-based priors and those using explicit 3D supervision.

\textit{Image-based outpainting} methods typically follow a two-stage process involving text-to-image diffusion and monocular depth estimation.
Starting with an initial image, depth is estimated to lift the scene to 3D.
The camera viewpoint is then shifted, and a text-to-image model inpaints or outpaints missing regions, which are then lifted and fused into the 3D representation, with care taken to align new content with existing geometry.
This process repeats to continuously expand the 3D scene.
Earlier works used explicit representations like mesh~\cite{fridman2024scenescape, hollein2023text2room} or point cloud~\cite{yu2024wonderjourney}, while recent methods use gaussian splatting~\cite{chung2023luciddreamer, shriram2024realmdreamer, yu2024wonderworld} for higher quality.
Despite their visual fidelity, these methods suffer from long-range consistency issues and geometric artifacts due to depth estimation inaccuracies, which works like WonderFree~\cite{ni2025wonderfree} attempt to mitigate via fine-tuning video diffusion models.
However, the modality gap between 2D and 3D and high computational cost of repeated inference remain significant hurdles.

\textit{3D-based outpainting} methods in contrast operate directly on compressed 3D representations using latent diffusion models (LDMs)~\cite{rombach2021highresolution}.
These approaches encode spatial chunks into compact latent spaces---using representations such as triplanes~\cite{lee2024semcity,wu2024blockfusion}, sparse voxels~\cite{ren2024xcube,lu2024infinicube}, or feature grids~\cite{meng2025lt3sd}---and generate new regions by resampling and denoising neighboring chunks, analogous to 2D image inpainting~\cite{lugmayr2022repaint}.
This framework has been applied to various domains, including driving scenes~\cite{lee2024semcity,lu2024infinicube,liu2024pyramid}, city-scale environments~\cite{xie2024citydreamer,lin2023infinicity,xie2025generative,hua2025sat2city}, outdoor scenes~\cite{lee2025nuiscene,engstler2025syncity,zheng2025constructing}, and indoor scenes~\cite{wu2024blockfusion,meng2025lt3sd}.
For indoor scenes specifically, methods like BlockFusion~\cite{wu2024blockfusion} and LT3SD~\cite{meng2025lt3sd} leverage triplanes and feature grids respectively to generate multi-room environments.

While the primary limitation of monolithic methods is their fused output---which hinders interactivity and object manipulation---we observe a converging trend where these methods are moving toward compositionality.
InfiniCube~\cite{lu2024infinicube}, for example, segments out dynamic objects (e.g., cars) from generated driving scenes to enable simulation.
More recently, WorldGen~\cite{wang2025worldgen} adopts a top-down approach, first using LLMs to generate a coarse monolithic layout, applying a depth-to-image model to create reference images, reconstructing the scene from these images into a single mesh, and finally employing object part generation techniques~\cite{tang2025efficient, chen2025autopartgen} to decompose the scene into fine-grained, individual elements.
Developing hybrid frameworks that unify the global coherence of monolithic generation with the interactive flexibility of compositional representations stands out as a promising direction for future research.

\mypara{Interactive generation.}
Most current systems generate entire scenes in a single forward pass, offering little opportunity for user control or iterative refinement.
Some methods provide the ability to edit existing scenes~\citep{zhang2023scenedirector, ocal2024sceneteller, yang2024llplace, bucher2025respace}, but most such methods still largely involve one-shot predictions of the user intent.
In contrast, human artists and designers rarely create a complete scene all at once---they iteratively sketch, adjust, and refine until the result satisfies aesthetic and functional goals. Such iterative input can come in the form of text input or a variety of visual cues.
Similarly, rather than fixing an incorrect scene only after generation, intermediate user input during the process can guide layouts, object placements, or stylistic choices as the scene evolves.
Such co-creative systems could make scene generation more practical for interior design, education, or entertainment, while also producing outputs that better reflect human preferences and creativity.
Developing methods that balance automation with interactive steering remains an open and promising direction.

\mypara{Efficient generation.}
Recent methods that incorporate large language and vision-language models have shown promise for guiding compositional scene generation, but they also introduce new efficiency challenges.
Unlike trained generative models, which can produce scenes relatively quickly at inference time, LLM- or VLM-based pipelines often require repeated model calls, leading to significant computational cost and latency.
This becomes especially problematic in interactive settings, where users expect rapid feedback when refining or exploring scene variations.
Many of the models used are prohibitively large and resource-intensive, making them difficult to run locally.
Since these models store vast amounts of general information, an alternative direction is to distill them into smaller, more specialized models focused on scene-related knowledge.
In parallel, reducing reliance on repeated calls---through strategies such as caching, reuse of intermediate outputs, or retrieval-augmented generation (RAG) that incorporates external knowledge bases---can further mitigate both time and cost.
Addressing these issues can enable practical, real-time, and cost-effective scene generation workflows.

\subsection{Open Questions}
\label{sec:questions}

Finally, we share several open questions related to compositional scene generation that should be addressed by future research:

\mypara{Is 3D data necessary for training scene generation methods?}
Given the prevalence of image and video data, training models to directly generate 2D views of 3D scenes has become an increasingly common approach~\cite{wang2024architect}. These methods excel particularly at generating dense scenes with human-aesthetic arrangements. However, they struggle more with generating plausibly consistent views of the scene that can then be reconstructed into a cohesive compositional scene. This has led to a debate as to whether further research is necessary to ascertain whether 3D knowledge can be learned solely from 2D data, or whether inherent 3D datasets are necessary to build the knowledge for plausible 3D scenes.

\mypara{Should generation be data-driven, or should it explicitly incorporate knowledge-driven constraints?}
Current generative models often lack the common-sense priors that humans use when arranging objects and designing spaces.
Incorporating human knowledge---whether through curated design rules, constraints learned from human demonstrations, or integration with large language and vision-language models---can guide generation toward more semantically plausible and realistic scenes.
Interior design principles such as focal points and balance have been explored in earlier work~\cite{merrell2011interactive}, but recent methods have largely overlooked these insights, relying instead on learning directly from datasets.
Incorporating explicit human knowledge particularly offers a promising way to bridge the gap in volume between 2D and 3D data, moving toward more functional and human-centered scene generation.
A recent shift toward using foundation models for scene generation also highlights an important question of whether future approaches should continue focusing on purely data-driven approaches or whether solutions should try to explicitly incorporate knowledge-driven constraints.

\mypara{Should we aim for interactive scenes, dynamic scenes, or generated video?}
Most existing methods focus on generating static scenes, yet real-world environments are inherently dynamic, with objects and agents constantly moving and interacting.
Generating dynamic scenes that capture temporal changes, object interactions, and human activities is crucial for applications such as gaming, virtual reality, and embodied AI.
This requires not only modeling the geometry, appearance, and articulation of objects but also their behaviors, affordances, and interactions over time.
Physics-based simulation offers one avenue, enabling scenes where objects respond realistically to forces and collisions.
Knowledge distilled from video generation models could also inform plausible object motions and interactions.
Another promising direction is generating scenes populated with virtual agents that interact with objects, making environments feel alive and enabling embodied agents to train in socially and physically realistic settings.
Future approaches should answer the question of whether it is sufficient to generate videos of agents interacting with a rendered scene, or whether it is important to generate interactive 3D scenes.

\subsection{Ethical and Legal Considerations}
\label{sec:ethical-legal}

As compositional 3D indoor scene generation advances, ethical and legal considerations surrounding both training data and downstream use become increasingly central. These concerns span intellectual property (IP), dataset licensing, and broader societal impact.

\mypara{Intellectual property considerations.}
Training generative models on large-scale datasets of 3D assets and layouts raises two primary IP challenges: asset ownership and the status of generated outputs as potential derivative works.
Many datasets aggregate 3D models from diverse sources, some distributed under Creative Commons (CC) licenses and others with unclear provenance.
Researchers must therefore verify that the inclusion of such assets in training sets does not violate the exclusive rights of original creators.
Beyond data collection, legal ambiguity persists regarding whether synthesized scenes constitute derivative works of the training data.
If a model composes scenes containing recognizable or trademarked furniture designs (e.g., specific branded chairs), it raises questions about design patent infringement and the commercial viability of the generated output.

\mypara{Licensing constraints.}
Licensing heterogeneity presents a barrier to reproducible research and real-world deployment.
Several widely used indoor scene datasets, including ScanNet~\cite{dai2017scannet} and Matterport3D~\cite{chang2017matterport3d}, are released under restrictive non-commercial licenses.
While these datasets have driven significant academic progress, their licensing terms limit deployment of models trained on them in commercial applications, such as virtual reality or interior design tools.

\mypara{Implications for downstream applications.}
The ability to synthesize realistic 3D indoor environments has important ethical implications across multiple application domains.
In virtual staging and real estate marketing, there is a clear obligation for transparency: generated scenes must not misrepresent the physical properties of a space, such as by adding windows or altering room dimensions, as this constitutes deceptive advertising.
Privacy considerations are also salient, as many indoor datasets capture private residential spaces.
Even when anonymized, the presence of personal belongings or distinctive layouts may pose privacy risks, and generative models could potentially be misused to reconstruct private spaces from limited observations.

Finally, in robotics and sim-to-real transfer, synthetic indoor scenes are widely used to train embodied agents.
Biases in the underlying data (e.g., an overrepresentation of Western-centric layouts or furniture) can result in agents that perform poorly or unsafely in underrepresented environments, exacerbating inequities in technological access and raising safety concerns.
Addressing these ethical and legal considerations is essential for the responsible advancement of compositional 3D indoor scene generation.

\section{Conclusion}
\label{sec:conclusion}

Compositional 3D scene generation continues to be a vibrant and rapidly evolving area of research, with different paradigms offering unique strengths and challenges.
This survey presented a systematic overview of progress in the field, outlining the key components of a scene generation system and categorizing existing methods by their approaches to each.
By analyzing design choices, trade-offs, and paradigm shifts over time, we highlighted both major advances and persistent open challenges.
We also discussed promising directions for future research, emphasizing opportunities to push the boundaries of what is possible in generating rich, diverse, and functional 3D environments.
We hope this survey serves as a valuable resource for researchers and practitioners, inspiring new ideas toward compositional 3D scene generation that is increasingly realistic, interactive, and impactful across a wide range of applications.

\vspace{20pt}
\mypara{Acknowledgments.}
This work was funded in part by the Sony Research Award Program, a CIFAR AI Chair, a Canada Research Chair, NSERC Discovery Grants, and enabled by support from the \href{https://alliancecan.ca/}{Digital Research Alliance of Canada}.

\renewcommand*{\mkbibnamefamily}[1]{\textsc{#1}}
\renewcommand*{\mkbibnamegiven}[1]{\textsc{#1}}
\printbibliography

\end{document}